\documentclass[a4paper,11pt]{article} 
\usepackage[english]{babel}
\usepackage[a4paper]{geometry}
\usepackage{amsmath}
\usepackage{amsthm}
\usepackage{amssymb}
\usepackage{color}
\usepackage{hyperref} 
\usepackage{enumerate}
\usepackage{bbm}
\usepackage{mathtools}
\usepackage{braket}
\usepackage{hyperref}
\usepackage[capitalise,sort]{cleveref}
\usepackage[style=alphabetic,
  sorting = nyt,
  sortcites=true,
  giveninits=true,
  date=year,
  isbn=false,
  maxbibnames=99,
  maxalphanames=4,
  backend=biber]{biblatex}
  
\def\bR{\mathbb{R}}

\def\bZ{\mathbb{Z}}
\def\cN{\mathcal{N}}
\def\cE{\mathcal{E}}
\def\cK{\mathcal{K}}

\def\eps{\varepsilon}

\def\cV{\mathcal{V}}

\def\cT{\mathcal{T}}

\def\be{\begin{equation*}}
\def\ee{\end{equation*}}

\def\aa{\mathfrak{a}}
\newcommand{\norm}[1]{\lVert #1 \rVert}
\def\la{\langle}
\def\ra{\rangle}

\def\hc{\text{h.c.}\ }

\DeclareMathOperator{\tr}{tr}
\newcommand{\abs}[1]{\left\vert #1 \right\vert}

\DeclareFontFamily{U}{mathx}{}
\DeclareFontShape{U}{mathx}{m}{n}{<-> mathx10}{}
\DeclareSymbolFont{mathx}{U}{mathx}{m}{n}
\DeclareMathAccent{\widehat}{0}{mathx}{"70}
\DeclareMathAccent{\widecheck}{0}{mathx}{"71}

\newtheorem{theorem}{Theorem}

\newtheorem{lemma}[theorem]{Lemma}
\newtheorem{remark}[theorem]{Remark}

\title{Upper Bound for the Free Energy of the Dilute Bose Gas around the Critical Temperature} 

\author{
Morris Brooks\thanks{Institute for Mathematics, University of Zurich, Winterthurerstrasse 190, 8057 Zurich, Switzerland}
\and Jakob Oldenburg\thanks{CNRS \& CEREMADE, Universit\'e Paris--Dauphine, PSL University, 75016 Paris, France}
\and Diane Saint Aubin\footnotemark[1]
}

\begin{document}

\maketitle

\begin{abstract}
   We consider a dilute Bose gas at density $\rho$ and any temperature $T<T_c(\rho)$ where $T_c(\rho)$ is the critical temperature of the ideal gas. Under the assumption that the interaction potential $V$ is non-negative, compactly supported, radial and in $L^1$, we prove a rigorous upper bound for the free energy that extracts the first term originating from the difference between the Bogoliubov dispersion relation and the free one.
\end{abstract}

\tableofcontents

\newpage

\section{Introduction and main result}

We consider a dilute Bose gas at positive temperature. For this system, Bose and Einstein \cite{Bose, Einstein} predicted that in the non-interacting case a phase transition occurs if the gas is cooled down. Below a certain temperature one finds a macroscopic occupation of a single one-particle mode making quantum effects visible at the macroscopic scale; this is Bose-Einstein condensation. This phase transition has been observed experimentally in dilute Alkali gases \cite{CorWie, Ketterle}.
The rigorous understanding of this phase transition in the interacting system remains a major open challenge. Very recently, an AI-generated proof that Bose-Einstein condensation indeed occurs at sufficiently low temperatures has been provided in \cite{chatgpt}.

Here we instead analyze the free energy per unit volume and derive an upper bound capturing a correction term stemming from the change of the relevant dispersion relation due to the presence of a condensate.
We work with the interacting system in the thermodynamic limit at fixed, low density and at temperatures comparable to the transition temperature of the ideal gas.

The precise setup is the following: we consider $N$ bosons in a box $\Lambda_L$ of side length $L$ with periodic boundary conditions. We fix the density $\rho =N/L^3$ to be small.
The particles are interacting via a radial, compactly supported, two-body potential $V$ for which we assume also that $0\leq V \in L^1(\bR^3)$.
The Hamiltonian describing this setup is then
\begin{equation*} 
    H_{N,L} 
    = \sum_{i=1}^N -\Delta_i
    + \sum_{1\leq i < j \leq N} V (x_i-x_j)
\end{equation*}
which is a self-adjoint operator on the space of symmetric wavefunctions $L^2_s (\Lambda_L^N)$. Collecting all of the operators $H_{n,L}$ into a single operator $H_L:=\bigoplus_{n=0}^\infty H_{n,L}$, which acts on the Fock space $\mathcal{F}\! \left(L^2 (\Lambda_L)\right) = \bigoplus_{n=0}^\infty L^2_s (\Lambda_L^n)$, we can write in the language of second quantization
\begin{align*}
    H_L=\sum_{k\in \Lambda^*}|k|^2 a_k^* a_k + \frac{1}{2L^3}\sum_{k,\ell,r\in \Lambda^*}\widehat{V}(r)a_{\ell-r}^* a_{k+r}^* a_{k}a_{\ell},
\end{align*}
where the dual lattice is defined as $\Lambda^* = \frac{2\pi}{L}\bZ^3$.

At sufficiently low density the most relevant correlations between particles are two-particle scattering events that are encoded in the two-particle  scattering solution. For describing this, we consider the zero-energy scattering equation 
\begin{equation}
\label{eq:f_definition}
 \left[  -\Delta + \frac{1}{2} V \right] f = 0
\end{equation}
with $f (x) \to 1$ as $|x| \to \infty$. The \emph{scattering length} $\aa$ is now determined by $f (x) = 1 - \aa/ |x|$ outside the support of $V$ or equivalently via 
\begin{align}
    \label{eq:scatt_length}
    8\pi \aa = \int V(x) f(x) dx,
\end{align}
see \cite[Appendix C]{LSSY}.

At positive temperature $T$ the system is characterized by its free energy, which is given via a minimization over mixed states $\Gamma$ that are positive trace class operators on $L^2_s (\Lambda_L^N)$
$$
F(N,L,\beta) = \inf_{\substack{0\leq \Gamma\leq 1\\
\tr \Gamma = 1}} \tr H_{N,L}\Gamma - 1/\beta\, S(\Gamma),
$$
where we introduced the entropy
$
S(\Gamma) = - \tr \Gamma\log\Gamma
$
and defined the inverse temperature $\beta:=1/T$. It is well-known that the minimizer is the Gibbs state
$$
\Gamma_{N,L,\beta} = \frac{1}{Z_{N,L,\beta}}\exp(-\beta H_{N,L}), \qquad Z_{N,L,\beta} = \tr \exp(-\beta H_{N,L})
$$
with free energy
$$
F(N,L,\beta) =- 1/\beta\, \ln Z_{N,L,\beta}.
$$
From this, we can also define the free energy density in the thermodynamic limit as 
\[
f(\rho,\beta) 
= \lim_{N, L \to \infty , \rho = N / L^3} \frac{F(N, L, \beta)}{L^3}
\]

For any inverse temperature $\beta=1/T$ we denote the critical density of the ideal gas by
\begin{equation*}
  \rho_c(\beta) = \frac{1}{(2\pi)^3} \int dp \frac{1}{e^{\beta p^2}-1} \sim \beta^{-3/2} = T^{3/2}.
\end{equation*}
The integral here arises from an upper bound on the sum of the occupation numbers of the modes that are not the constant function, see e.g. \cite{Seiringer08}. Hence, if the density is higher than this number, all the remaining particles need to be in the condensate mode, and thus, there is condensation.
From this, the critical temperature $T_c(\rho)$ for a given density is the one for which
$
\rho_c(1/T_c(\rho)) = \rho
$
so that $ T_c(\rho) \sim \rho^{2/3}$.
The condensate density is then given by
\begin{equation}\label{eq:rho_0id}
  \rho_0^\mathrm{id} (\beta) = \rho -\rho_c(\beta)>0
\end{equation}
in the case of interest $T < T_c(\rho)$.
We also denote the free energy of the non-interacting gas by
\begin{equation*}
    f_0(\rho,\beta) = \frac{T}{(2\pi)^3}\int dp  \ln\left(1-\exp(-\beta p^2)\right);
\end{equation*}
this is the starting point of the expansion. The first correction to the free gas was obtained by Seiringer, who proved the lower bound in 2008 \cite{Seiringer08}, and Yin, who proved the matching upper bound in 2010 \cite{Yin10}. The latter was recently improved in \cite{BBCD}.
We now give an upper bound including the next correction term.
\begin{theorem}\label{theorem:main}
Assume that the two-body potential $V$ is radial, compactly supported and $0\leq V \in L^1(\bR^3)$. Let $0< h <1/3$. There is a constant $C$ such that for $\rho$ small enough and for any $\beta^{-1} = T < T_c(\rho)$ we can bound the free energy as
  \begin{equation*}
\begin{split}
	f(\rho, \beta) 
    \leq
    f_0(\rho,\beta)
    +4\pi \aa \left(2\rho^2-(\rho_0^\mathrm{id})^2\right)
    -\frac{16\sqrt{\pi} T(\aa\rho_0^\mathrm{id})^{3/2}}{3}
    +C \rho^{7/3-h}.
	\end{split}
\end{equation*}
\end{theorem}

\begin{remark}[Previous results]
    The third order correction we resolve here was also found in a variational approach and after the heuristic replacement $\int V\to 8\pi\aa$ in \cite{NRS_Bogoliubov}.
    Furthermore, in the Gross-Pitaevskii regime, which is a combined thermodynamic and low-density limit, the corresponding upper bound on the free energy at the critical temperature was shown in \cite{BDS, CD}. More is known in the mean-field limit where both upper and lower bound of the analogous expansion (as well as convergence of the Gibbs state) were established in \cite{DNN}.
\end{remark}

\begin{remark}[Zero Temperature]
Many results have been obtained for the energy density in the thermodynamic limit at zero temperature defined as
\[
e(\rho) 
= \lim_{N, L \to \infty , \rho = N / L^3} \frac{E (N, L)}{L^3}
\]
where $E (N,L)$ is the lowest eigenvalue of $H_{N,L}$. The low density asymptotics for $e(\rho)$ has been predicted in the physics literature
\begin{equation*} 
        e(\rho) 
        = 4\pi \mathfrak{a}\rho^2
        \left(
        1+\frac{128}{15\sqrt{\pi}}\sqrt{\rho\mathfrak{a}^3} 
        + 8\left(\frac{4\pi}{3}-\sqrt{3}\right) \rho\mathfrak{a}^3 \log(\rho\mathfrak{a}^3) 
        +\dots
        \right). 
    \end{equation*}
Here, the first order goes back to Lenz \cite{Lenz} and was rigorously proved by Dyson \cite{Dy} in 1957 as an upper bound and Lieb-Yngvason \cite{LY} as a lower bound in 1998. The second order term goes back to Lee-Huang-Yang \cite{LHY} building on the seminal work of Bogoliubov \cite{Bog}. Regarding mathematical results, the upper bound was first obtained by Yau and Yin \cite{YY} for smooth potentials, then by Basti, Cenatiempo, and Schlein \cite{BCS} under an integrability assumption and very recently by Basti, Brooks, Cenatiempo, Olgiati and Schlein \cite{BBCOS, BBCOS2} for interactions involving a hard core. The lower bound was provided in two papers by Fournais and Solovej \cite{FS1, FS2}.
Lastly, the third order correction was first computed by Wu \cite{Wu} and then also Hugenholtz-Pines \cite{HP} and Sawada \cite{Sa}, all in 1959. Recently, it was established rigorously as an upper bound under an integrability assumption \cite{BOSS}.

Even more is known in the Gross-Pitaevskii regime. In particular, not only is the ground state energy known but also the low-lying energy spectrum \cite{BBCS-bogoliubovtheory} and the third order correction as a lower bound \cite{COSS}.
\end{remark}

\begin{remark}
The third term here is due to the Bogoliubov spectrum: consider a free gas with Bogoliubov dispersion relation $\eps(p)=\sqrt{\abs{p}^4+16\pi\aa \rho_0^\mathrm{id} p^2}$ where the change with respect to the free dispersion relation $\eps (p) =p^2$ comes from the presence of a condensate with density $\rho_0^\mathrm{id}$. It has the free energy
    $$\frac{1}{(2\pi)^3 \beta}\int dp \ln\left(1-\exp\left(-\beta\sqrt{\abs{p}^4+16\pi\aa \rho_0^\mathrm{id} p^2}\right)\right),$$
    see also \cite{LeeYang, Popov}
    for derivations in the physics literature.
    Expanding this integral yields the free energy of the non-interacting gas, a contribution to the second term and the third term. Note that for $T/T_c=const < 1$ it is of order $\rho^{13/6}$.
    The corresponding expansion for the free energy at low temperatures of order $T \sim \rho$ has recently been obtained in \cite{HHST, HHNST, FJGMOT}.
\end{remark}
\begin{remark}
    We state the Theorem for any temperature below the critical one. Note however, that for $T$ very close to the transition temperature, we have $\rho_0^\mathrm{id} \ll \rho$ and the new term we find, which is proportional to $T(\aa\rho_0^\mathrm{id})^{3/2}$, is smaller than the error term. More precisely, this happens if $\rho_0^\mathrm{id}/\rho\lesssim \rho^{1/9-2h/3}$ or equivalently $T \geq (1-(\rho\aa^3)^\alpha)T_c(\rho)$ for $\alpha >1/9-2h/3$; here we only consider $h< 1/6$.
\end{remark}

\begin{remark}
    The error is almost optimal in the sense that the next order is believed to be proportional to $\ln (\rho\aa^3)\rho^{7/3}$ for $T/T_c\sim 1$.
\end{remark}

\begin{remark}
    Our method is easy to extend to the case of temperatures above the critical one. However, as $\rho_0^\mathrm{id}=0$ in this case, there is no additional term that emerges within the precision we reach.
\end{remark}

\textit{Acknowledgements.} We gratefully acknowledge financial support from the Swiss National Science Foundation through the Grant “Bogoliubov theory for bosonic systems” and from the European Research Council through the ERC-AdG CLaQS. Morris Brooks gratefully acknowledges funding from the UZH Postdoc Grant FK-25-103 and from the European Research Council through the ERC-StG ETQPS.
The work of Jakob Oldenburg has benefited from French State support managed by ANR under the France 2030 program through the MaQuI CNRS Risky and High-Impact Research program $(\textrm{RI})^2$ (grant agreement ANR-24-RRII-0001).

\paragraph{\textbf{AI statement.}} Large Language Models were used for proofreading. All the results of the paper are solely due to the authors.

\subsection{Outline of the proof}
Based on the well-established equivalence of the canonical and the grand-canonical ensemble \cite{Rue}, $f(\rho,\beta)=f^{\mathrm{GC}}(\rho,\beta)$, it will be sufficient to find trial states $\Gamma_L$ on the grand-canonical Hilbert space $\mathcal{F}\! \left(L^2 (\Lambda_L)\right)$ satisfying $\langle \mathcal{N}\rangle_{\Gamma_L} = N$, where $\mathcal{N} = \sum_p a_p^* a_p$ is the particle number operator, and
\begin{align*}
    \lim_{L\rightarrow \infty} \frac{\langle H_L\rangle_{\Gamma_L} - 1/\beta S(\Gamma_L)}{L^3}
    \leq  f_0(\rho,\beta)
    +4\pi \aa \left(2\rho^2-(\rho_0^\mathrm{id})^2\right)
    -\frac{16\sqrt{\pi} T(\aa\rho_0^\mathrm{id})^{3/2}}{3}
    +C \rho^{7/3-h}.
\end{align*}
To motivate our construction of $\Gamma=\Gamma_L$, we recall results in the mean-field regime and the ultra-dilute Gross-Pitaevskii limit \cite{DNN,BDS,CD}, which suggest that the interacting Gibbs state $\Gamma_{N,L,\beta}$ can be approximated by a quasi-free state (after a dressing transformation in the GP case), i.e. by the Gibbs state corresponding to a set of harmonic oscillators (Bogoliubov operator). In the mean-field regime specifically, the formal derivation of Bogoliubov's approximation is straightforward: first, one factors out the condensate, mathematically described by a Weyl transformation acting on the Hamiltonian. Then, for the definition of the Bogoliubov operator, one only keeps the terms that are at most quadratic in creation and annihilation operators $a^*$ and $a$. While the residual terms still contribute to the energy, it is known that they do not have a relevant impact on the structure of the Gibbs state, see \cite{DNN}. This procedure corresponds to the separation of the condensate from the thermal cloud.

The situation is however drastically different in more singular regimes, such as the thermodynamic limit, where a significant portion of the free energy is stored in the correlation energy between particle pairs of low momentum $|k|\lesssim \rho^{1/3}$ and pairs of particles having a high momentum $|k|\gg \rho^{1/3}$. The momentum scale $\rho^{1/3}$ separating the two regimes is exactly the inverse of the interparticle distance $\ell_I=\rho^{-1/3}$. Notably, $\ell_I$ agrees with the thermal wavelength around the critical temperature and hence our particle pairs of low momentum have a large thermal occupation.
In addition, $\ell_I$ is large enough to track how two particles scatter off each other. 

In the Gross-Pitaevskii regime the correlation energy has been extracted in \cite{BDS,CD}. The first of these two results uses a transformation that is quartic in creation and annihilation operators, which builds upon a general method that has been developed for zero temperature, see e.g. \cite{BBCS-bogoliubovtheory,BCS,HST}. 

To carry out the program in the thermodynamic limit, we introduce a formal implementation of the correlation structure given by the unitary $U_{\mathrm{formal}}:=e^{D_{\mathrm{formal}}-\hc}$ defined in terms of a quartic kernel
\begin{align*}
   D_{\mathrm{formal}} &= -\frac{1}{2} \int dxdydsdt 
   \eta (x-y) \tau (x-s) \tau (y-t) a_x^* a_y^* a_s a_t .
\end{align*}

The correlations we describe here are the following: two particles of low momentum come in, scatter off one another and form a pair with large momentum correlated via the solution of a two-body problem. 
That is why we pick the kernels such that
\begin{align*}
   D_{\mathrm{formal}} \approx -\frac{1}{2L^3} \sum_{p,q,r\in \Lambda^*}
   \hat\eta_r \mathbbm{1}(\abs{p},\abs{q}\leq \ell_c^{-1}) a_{p+r}^* a_{q-r}^* a_q a_p .
\end{align*}
The kernel $\eta (x)\approx (1-f(x)) \mathbbm{1}(\abs{x}\leq \ell_c)$ is defined in terms of the scattering solution $f$ from \eqref{eq:f_definition}, which represents the exact correlations for a two-particle system in $\mathbb R^3$. The kernel $\tau$ is a smooth version of the low-momentum cutoff.
Here we picked a correlation length scale $\ell_c \ll \ell_I$. Note that the corresponding momentum $\ell_c^{-1}$ is much larger than the typical thermal momenta $\abs{p}\sim T^{1/2}\sim \rho^{1/3}$ which are thus allowed by the low-momentum cutoff.
By construction in position space both $\eta$ and $\tau$ have a compact support of size $\ell_c$; this will be crucial later for using local particle number operators.

The action of the unitary operator $U_{\mathrm{formal}}$ describing these correlations can be evaluated via expanding the Duhamel series for the expectation of the Hamiltonian. It turns out that the only terms that matter here are the ones where the high momentum side ($x, y$) is contracted within a commutator, and only the low momentum side ($s, t$) is evaluated in the thermal state leaving only one relevant term in each step of the commutator expansion.

Indeed, we have the formal approximation
\begin{align}
\label{Eq:extraction_of_leading_order}
 U^*_{\mathrm{formal}}H_{L} U_{\mathrm{formal}}  \sim \mathcal{K}+ \mathcal{Q},
\end{align}
by the kinetic energy $\mathcal{K}:=\sum_{k\in \Lambda^*}|k|^2 a_k^* a_k$ and the renormalized interaction energy
\begin{align*}
   \mathcal{Q}:=L^{-3} 4\pi \mathfrak{a}  \sum_{|j|,|k|,|j-r|,|k+r|\lesssim \ell_c^{-1}}  a_{j}^* a_k^* a_{j-r}a_{k+r} .
\end{align*}

The error in the approximation \eqref{Eq:extraction_of_leading_order} contains all contributions from momenta $|k|\gg \ell_c^{-1}$. The right hand side of \eqref{Eq:extraction_of_leading_order} is essentially of mean-field type and we can proceed with the separation of the condensate from the thermal cloud. For this purpose we factor out $N_0$ particles in the condensate by applying the Weyl transformation $W_{N_0}$, which is characterized by its action on $W_{N_0}^* a_k W_{N_0}=a_k+\sqrt{N_0} \delta_{0,k}$. We obtain
\begin{align}
\label{Eq:double_transformation}
      W_{N_0}^* U^*_{\mathrm{formal}} H_{L} U_{\mathrm{formal}} W_{N_0} \sim \frac{4\pi \mathfrak{a}}{L^3}(N_0^2 + 2N_0 \cN) +\mathbb H(N_0/L^3)+ \mathcal{Q},
\end{align}
where the Bogoliubov operator $\mathbb H(N_0/L^3)$ contains terms that are quadratic in $a$ and $a^*$ for the energetically relevant momentum regime $P_{\mathrm{Bog}}:=\{p\in\Lambda^*:0\neq  |p|\leq \rho^{1/3-\epsilon}\}$. Here, $\epsilon>0$ is  an arbitrarily small constant that guarantees that we include all thermally relevant modes. Explicitly, for any condensate density $\rho_0$ we denote
\begin{equation}\label{eq:defHbog}
    \mathbb H(\rho_0):=\sum_{k\in P_\mathrm{Bog}}\left[|k|^2 a_k^* a_k + 4\pi \mathfrak{a}\rho_0\left(2a_k^* a_k +a_ka_{-k}+a_k^* a_{-k}^*\right)\right].
\end{equation}
As in the mean-field regime, we expect that the additional term $\mathcal{Q}$ contributes to the energy but does not have a significant impact on the structure of the Gibbs state. Anticipating that $\frac{N_0}{L^3}\sim \rho_0^{\mathrm{id}}$, we therefore expect the Gibbs state of the Bogoliubov operator 
\begin{align}
\label{eq:def_Bog_state}
    \Gamma_{\mathrm{Bog}}:=\ket{ \Omega}\bra{ \Omega}\otimes\frac{e^{-\beta \mathbb H(\rho_0^{\mathrm{id}})}}{\tr e^{-\beta \mathbb H(\rho_0^{\mathrm{id}})}}
\end{align}
to give a good approximation of the free energy, with $\Omega$ representing the vacuum state in the modes outside of $ P_{\mathrm{Bog}}$.

In contrast to the approach in \cite{BDS,CD}, we define a trial state in terms of a unitary operator
\begin{align}
\label{Eq:Gamma_formal}
    \Gamma_{\mathrm{formal}}:=U_{\mathrm{formal}}W_{N_0}\Gamma_{\mathrm{Bog}} W_{N_0}^*U^*_{\mathrm{formal}}.
\end{align}
This is a notable advantage, as both $U$ and $W_{N_0}$ leave the entropy invariant, i.e. we have $S(\Gamma)=S(\Gamma_{\mathrm{Bog}})$. Consequently, the free energy is bounded from above by
\begin{align*}
    \langle H_{L}\rangle_{\Gamma}-T S(\Gamma)= \langle  W_{N_0}^* U_{\mathrm{formal}}^* H_{L}U_{\mathrm{formal}} W_{N_0}\rangle_{\Gamma_{\mathrm{Bog}}}-T S(\Gamma_{\mathrm{Bog}}),
\end{align*}
and it will be a central task to give a rigorous justification to the formal approximation of $U^* H_{L}U$ in \eqref{Eq:extraction_of_leading_order}. Employing the specific structure of the quasi-free state $\Gamma_\mathrm{Bog}$, we can then compute the relevant quantities $\langle \mathbb H(\rho_0^{\mathrm{id}})\rangle_{\Gamma_\mathrm{Bog}}-TS(\Gamma_\mathrm{Bog})$ and $\langle \mathcal{Q} \rangle_{\Gamma_\mathrm{Bog}}$, see \eqref{Eq:double_transformation}, explicitly. To make sure that the state $\Gamma$ respects the particle number constraint $\langle \mathcal{N}\rangle_{\Gamma}=N$, we will choose the number of particles $N_0$ such that
\begin{equation}\label{eq:def_N0}
  N_0 + \langle \cN \rangle_{\Gamma_{\mathrm{Bog}}} = N.
\end{equation}

We emphasize that \eqref{Eq:extraction_of_leading_order} is only a formal consideration so far, as it is not clear whether the residuum in the Duhamel expansion can be controlled, even though each individual term appearing in the expansion is well-behaved. The issue is that $U_{\mathrm{formal}}$ only preserves the global number of particles and might create an immense number of particles in a small region of space. This would lead to an unreasonably high interaction energy, and we have no reason to believe that the unitary $U_\mathrm{formal}$ leaves the local particle numbers bounded. We address this issue by adapting a method recently developed in \cite{BOSS}, see also \cite{BOS_Review} for a review, that is based on cut-offs in the local number of particles. To be precise, we utilize a modified unitary operator $U:=e^{D-\hc}$ instead of the purely formal choice $U_\mathrm{formal}$, defined through
\begin{align*}
     D = -\frac{1}{2} \int dxdydsdt \Theta\left(\rho^\delta \cN_{\chi_{\ell_I}}(\frac{x+y}{2})\right)
   \eta (x-y) \tau (x-s) \tau (y-t) a_x^* a_y^* a_s a_t.
\end{align*}
In contrast to $D_\mathrm{formal}$, the generator $D$ includes the operators $\Theta\left(\rho^\delta\cN_{\chi_{\ell_I}}(\frac{x+y}{2})\right)$, which guarantee that at most $2\rho^{-\delta}$ particles can be found within a distance $\ell_I:=\rho^{-1/3}$ of the middle point $\frac{x+y}{2}$, see \eqref{eq:defD} for a proper definition. Note that $\ell_I$ is the interparticle distance and hence we expect a constant number of particles in such a ball. Thus, compared to the formal definition we typically include the same scattering processes but remove rare events in which the particles are scattering in a region that is already way more occupied than one would expect on average.

Similar to the approach in \cite{BOSS}, we use the additional information on the local particle numbers to show that the Duhamel residuum is indeed negligible. Notably, the construction of $U$, and thereby of the trial state $\Gamma$, is performed directly in the thermodynamic regime, and in contrast to \cite{BOSS} it is no longer necessary to cut the thermodynamic box into smaller compartments.  Furthermore, we consider our cut-off as particularly simple, since it is defined as a function of the local particle number. For comparison, the construction in \cite{BOSS} involves the number of excited particles in a non-local sense instead, i.e. the local number of particles that are out of the condensate $n_x$ is being averaged in an $L^p$ sense $\left(\int_{\Lambda} (n_x+1)^p \mathrm{d}x\right)^{1/p}$. Our construction thereby shows that the extraction of the correlation energy and the corresponding renormalization of the potential $\widehat{V}(0)\rightarrow 8\pi \mathfrak{a}$ is independent of Bose-Einstein condensation, and only requires the gas to be dilute on local scales. This aligns well with the original motivation of Dyson on the leading order term $4\pi \mathfrak{a}\rho^2 L^3$ at zero temperature, which is based on the observation that interactions between three or more bodies are rare. Indeed we expect local diluteness to hold for the true interacting Gibbs state $\Gamma_L$. For our trial state, the fact that many-body interactions are rare follows immediately from our bounds on the local particle numbers. \\

\textbf{Outline.} The paper is structured as follows. In Section \ref{Sec:local_part} we provide a detailed construction of the trial state $\Gamma$, and verify sufficient bounds on the local number of particles, followed by a detailed analysis of the quasi free state $\Gamma_\mathrm{Bog}$ in Section \ref{Sec:Coeff}. The core argument on the approximation of $U^*H_{L} U$, formally announced in \eqref{Eq:extraction_of_leading_order}, is then carried out in Section \ref{Sec:Dressing}. Finally, in Section \ref{Sec:Computation}, we use the results from Section \ref{Sec:Coeff} to compute the relevant quantities $\langle \mathbb H(\rho_0^{\mathrm{id}})\rangle_{\Gamma_\mathrm{Bog}}-TS(\Gamma_\mathrm{Bog})$ and $\langle \mathcal{Q} \rangle_{\Gamma_\mathrm{Bog}}$.

\section{Local particle numbers and correlations}
\label{Sec:local_part}
This section is devoted to the proper construction of the trial state $\Gamma$ formally introduced in \eqref{Eq:Gamma_formal}, which will be shown to satisfy the strong bounds on the number of particles in Lemma \ref{Lem:ad_hock_particle_control}. In particular, we define the quartic transformation $D$, starting with the definition of the coefficients $\eta$ and $\tau$ and then giving a precise definition of the inserted cut-off. In the subsequent subsections \ref{subsec_bound_quasi_free} and \ref {subsec_bound_correlated}, we then show bounds on local particle numbers in both the quasi free state $\Gamma_{\mathrm{Bog}}$ and in the correlated state $\Gamma$.
\newline
From this point on, we require
\begin{equation*}
0<\epsilon<\frac{1}{15}, \hspace{1cm} 0< \delta <\frac{2}{9}-\frac{10}{3}\epsilon
\end{equation*}
and fix $m\in \mathbb{N}$ sufficiently large depending only on $\epsilon$ and $\delta$. We further assume that $\rho$ is sufficiently small and $L$ sufficiently large. We also fix $\chi \in C_c^\infty(\mathbb{R}^3)$ to be a radial function satisfying 
\begin{equation}
\label{eq:def_chi}
	0\leq \chi\leq 1, \quad 
	\chi(x)=\begin{cases}
		1 \textrm{ if } \abs{x}\leq 1\\
		0 \textrm{ if } \abs{x}\geq 2
	\end{cases},
\end{equation}
and set $\ell_c=\rho^{2\epsilon-1/3}$. We also use scaled cutoff functions
$
\chi_\ell (x) := \chi(x/\ell)
$
for any length $\ell >0$.

To define $\eta$, we first consider the solution $f$ of the zero-energy scattering equation \eqref{eq:f_definition} with the boundary condition $f(x)\rightarrow 1$ as $|x|\rightarrow \infty$. We note that $0\leq f\leq 1$ and recall that the scattering length $\aa$ can be recovered from $f$, see \eqref{eq:scatt_length}. Setting $w =(-2\Delta)^{-1} (Vf)$, we define
\begin{equation}\label{eq:defeta}
\eta (x) = w (x) \chi (x/\ell_c), \quad 
\ell_c = \rho^{2\epsilon-1/3}.
\end{equation}
Note that, in particular, 
\begin{align}
\label{Eq:useful_eta_Delta_eta}
    -\Delta (\eta(x)) \eta(x)
= 
\frac{Vfw(x)}{2} 
- 2 \frac{\aa}{\abs{x}} \chi  (x/\ell_c) \nabla\left(\frac{\aa}{\abs{x}}\right)\cdot \nabla \chi (x/\ell_c)\frac{1}{\ell_c}
-\frac{\aa^2}{\abs{x}^2} \chi  (x/\ell_c) \Delta\chi  (x/\ell_c)\frac{1}{\ell_c^2}
\end{align}

To define $\tau$, we first choose an even (in all coordinates) and real valued function $\tau_0$ which verifies $\int \tau_0 =1$, $\int x^{2k}\tau_0 = 0$ for all $1\leq k\leq m$, see the \hyperref[appendix]{Appendix} for the detailed construction. We then set
\begin{equation}\label{eq:deftau}
\tau (x) = \ell_c^{-3} \tau_0 (x/\ell_c).
\end{equation}

Some useful properties of the functions defined above are collected in the following lemma.
\begin{lemma}
Let $\eta$ be as defined in \eqref{eq:defeta}. Then,
\begin{equation}
\label{eq:norm_eta}
    \|\eta\|_1\leq C\ell_c^2 \leq C\rho^{4\epsilon-2/3}, \hspace{1.5cm} \norm{\eta}_2^2 \lesssim C\ell_c \leq C\rho^{2\epsilon-1/3} \hspace{1.5cm}  \|\Delta \eta\|_1\leq C. 
\end{equation}
For $p\in \Lambda^*$, let $\hat{\eta}_p$ denote the Fourier coefficient of $\eta$. Then, for $\alpha \in [0,2]$,
\begin{equation}
\label{eq:norm_eta_p}
    \sup_{p\in \Lambda^*}|p|^{\alpha}|\hat{\eta}_p|\leq C\ell_c^{2-\alpha}\leq C\rho^{(2-\alpha)(2\epsilon-1/3)}.
\end{equation}
Moreover, for $\tau$ defined in \eqref{eq:deftau},
\begin{equation}
\label{eq:norm_tau}
\|\tau\|_2^2\leq C\ell_c^{-3}\leq \rho^{1-6\epsilon}.
\end{equation}
Additionally, for $\hat{\tau}_p$ denoting the Fourier coefficient of $\tau$, we have that, for $p\in P_{\text{Bog}}$,
\begin{equation}
\label{eq:tau_p}
|1-\hat{\tau}_p|\leq C(\ell_c|p|)^{2m+1}\leq C \rho^{(2m+1)\epsilon}.
\end{equation}
\end{lemma}

\begin{proof}
The first bounds in \eqref{eq:norm_eta} follow from 
$|w(x)|\leq C$ for $x$ on the support of $V$, $|w(x)|\leq C/|x|$ for $x$ outside of the support of $V$ and $\eta(x)=0$ for $|x|\geq 2\ell_c$. For the one concerning $\Delta \eta$, we use additionally
\[
\Delta \eta(x)
= 
-Vf(x)/2 
+ 2 \nabla(\frac{\aa}{\abs{x}})\cdot \nabla \chi (x/\ell_c)\frac{1}{\ell_c}
+\frac{\aa}{\abs{x}}\Delta\chi  (x/\ell_c)\frac{1}{\ell_c^2}.
\]
The bound \eqref{eq:norm_eta_p} is then obtained by interpolating between $|\hat{\eta}_p|\leq C \|\eta\|_1$ and $|p^2\hat{\eta}_p|\leq \|\Delta \eta\|_1\leq C$. Finally, \eqref{eq:norm_tau} and \eqref{eq:tau_p} are direct consequences of the construction of $\tau$.
\end{proof}

We now define the quartic transformation $D$, and in particular the cutoff used to control the local density of particles.  We consider the length scale $\ell_I=\rho^{-1/3}$. With the cutoff, we restrict to configurations for which balls of radius $\ell_I$ contain at most $\rho^{-\delta}$ particles. Note that, since $\ell_I$ is chosen so that the typical number of particles in a ball of radius $\ell_I$ is $\rho \ell_I^3=1$, this will not substantially change its free energy.  We define
\begin{equation*}
    \cN_{\chi_{\ell_I}} (z) \coloneqq \int dv \, \chi((z-v)/\ell_I) a_v^* a_v
\end{equation*}
where $\chi$ verifies \eqref{eq:def_chi} and define, for any $\ell > 0$, the local particle number operator 
\begin{equation*}
    \cN_{\ell} (z) \coloneqq \int dv \mathbbm{1}(\abs{z-v}\leq \ell) \, a_v^* a_v.
\end{equation*}
In particular, observe that $\cN_{\chi_{\ell_I}} (z)$ can be understood as a smoothed out version of $\cN_{\ell_I} (z)$. 
\newline Choosing $\Theta\in C_c^\infty(\mathbb{R})$ such that
\begin{equation*}
	0\leq \Theta \leq 1, \quad 
	\Theta(x)=\begin{cases}
		1 \textrm{ if } \abs{x}\leq 1\\
		0 \textrm{ if } \abs{x}\geq 2,
	\end{cases}
\end{equation*}
we can define the quartic kernel as
\begin{equation}\label{eq:defD}
\begin{split}
   D &= -\frac{1}{2} \int dxdydsdt \Theta\left(\rho^\delta \cN_{\chi_{\ell_I}}(\frac{x+y}{2})\right)
   \eta (x-y) \tau (x-s) \tau (y-t) a_x^* a_y^* a_s a_t\\
   &= -\frac{1}{2} \int dxdydsdt    \eta (x-y) \tau (x-s) \tau (y-t) a_x^* a_y^* a_s a_t \Theta\left(\rho^\delta\cN_{\chi_{\ell_I}}(\frac{x+y}{2})\right)
  \end{split}
\end{equation}
where the equality follows from the fact that $\ell_c \ll \ell_I$  and thus all $4$ coordinates are within $\ell_I$ to $(x+y)/2$ on the support of $ \eta (x-y) \tau (x-s) \tau (y-t)$. In fact, the maximum distance between any pair of coordinates is $4 \ell_c \ll \ell_I /2 $. Further, observe that, abbreviating $
\Theta_{\chi_{\ell_I},z}
 = \Theta\left(\rho^\delta\cN_{\chi_{\ell_I}}(z)\right)
$ and
$\Pi_{\ell,z}
 = \mathbbm{1}\left(\cN_{\ell}(z)\leq 2 \rho^{-\delta}\right)
$,
\[
\Theta_{\chi_{\ell_I},z} = \Theta_{\chi_{\ell_I},z} \Pi_{\ell,w}
\]
for all $\abs{w-z}\leq \ell_I/2$ and $\ell \leq \ell_I/2$.
Thus, also 
\[
[\Theta\left(\rho^\delta\cN_{\chi_{\ell_I}}(z)\right), \eta (x-y) \tau (x-s) \tau (y-t) a_x^* a_y^* a_s a_t] =0
\]
if $z$ is within $\ell_I/2$ of any of the coordinates. With the generator $D$ at hand, we properly define the trial state $\Gamma$ as
\begin{align*}
    \Gamma:=e^{D- \hc}W_{N_0} \Gamma_{\mathrm{Bog}} W_{N_0}^*e^{D^*-\hc}.
\end{align*}
We will furthermore use the notation $\Gamma_0:=W_{N_0} \Gamma_{\mathrm{Bog}}W_{N_0} ^*$ for the Weyl transformed state, i.e. $\Gamma=e^{D- \hc} \Gamma_{0}e^{D^*-\hc}$.

\begin{remark}
    The reason why this cutoff allows a Duhamel expansion is that due to the locality of the kernel a singly contracted commutator with $D$ typically gains a factor
    \[
\ell_I^{3/2} \norm{\eta}_2 \norm{\tau}_2^2 
\cN_{\ell_I}^{3/2}
\sim 
 \rho^{1/3-5\epsilon-3\delta/2}
 \ll 1
\]
in Cauchy-Schwarz estimates. Here $\ell_I^{3/2} $ is a volume factor stemming from the short-range nature of the correlation structure and $\cN_{\ell_I}^{3/2}$ indicates some local particle number operator.
\end{remark}

\subsection{Bounds on local particle numbers in $\Gamma_{\mathrm{Bog}}$}
\label{subsec_bound_quasi_free}
We recall that a state, such as $\Gamma_{\mathrm{Bog}}$, is called quasi-free, in case it satisfies the Wick rule for operators $A_1,\dots ,A_{2m}\in \{a(f):f\in L^2(\Lambda)\}\cup \{a(f)^*:f\in L^2(\Lambda)\}$
\begin{align}
\label{Eq:Wick_Rule}
    \left\langle A_1\dots A_{2m}\right\rangle_{\Gamma_{\mathrm{Bog}}}=\sum_{\sigma\in S'_{2m}}\left\langle A_{\sigma(1)}A_{\sigma(2)}\right\rangle_{\Gamma_\mathrm{Bog}}\dots \left\langle A_{\sigma(2m-1)}A_{\sigma(2m)}\right\rangle_{\Gamma_{\mathrm{Bog}}},
 \end{align}
where $S_{2m}'\subseteq S_{2m}$ is the subset of all permutations $\sigma$ such that $\sigma(1)<\sigma(3)<\dots < \sigma(2m-1)$ and $\sigma(2j-1)<\sigma(2j)$, as well as for an odd power
\begin{align*}
   \left\langle A_1\dots A_{2m-1}\right\rangle_{\Gamma_{\mathrm{Bog}}}=0 .
\end{align*}
The state $\Gamma_{\mathrm{Bog}}$ is therefore characterized by its two point functions $\gamma$ and $\alpha$, defined as
\begin{align*}
    \langle f,\gamma g\rangle : & = \left\langle a(g)^* a(f)\right\rangle_{\Gamma_{\mathrm{Bog}}} ,\\
    \langle f, \alpha g\rangle : & =\left\langle a(\overline{g}) a(f)\right\rangle_{\Gamma_{\mathrm{Bog}}} ,
\end{align*}
which, since $\Gamma_{\mathrm{Bog}}\geq 0$, satisfy $\gamma\geq 0$ and $\alpha^* (1+\gamma)^{-1}\alpha\leq \gamma$. Furthermore, as $\Gamma_{\mathrm{Bog}}$ is translation-invariant, we can write $\gamma f=Q_\gamma * f$ and $\alpha f = Q_\alpha * f$ with suitable functions $Q_\gamma$ and $Q_\alpha$. By a slight abuse of notation we denote the Fourier transform of $Q_\gamma$ and $Q_\alpha$ by $\gamma_p$ and $\alpha_p$ respectively. In particular the conditions $\gamma\geq 0$ and $\alpha^* (1+\gamma)^{-1}\alpha\leq \gamma$ translate to $\gamma_p\geq 0$ and
\begin{align}
\label{Eq:thermal_relation_off_diag}
|\alpha_p|^2\leq \gamma_p^2 + \gamma _p   .
\end{align}
Before we study the moments of local particle number operators, we verify the following auxiliary Lemma \ref{Lem:Control_q_.}. 
\begin{lemma}
    \label{Lem:Control_q_.}
  We have the point-wise bounds $|Q_\gamma(z)|\leq \rho$ for all $z\in \Lambda$ as well as
    \begin{align}
    \label{Eq:thermal_L_2_estimate}
        \int_{B_{\ell_I}(z)}|Q_{\alpha}(x)|^2\mathrm{d}x\leq C\rho,
    \end{align}
    for a suitable constant $C>0$ and all $z\in \Lambda$.
\end{lemma}

\begin{proof}
    We first note that $\langle \mathcal{N} \rangle_{\Gamma_{\mathrm{Bog}}}=N-N_0\leq N=\rho L^3 $, see \eqref{eq:def_N0}, and furthermore
    \begin{align*}
      Q_\gamma(0)=L^{-3}\left\langle \mathcal{N} \right\rangle_{\Gamma_{\mathrm{Bog}}}.
    \end{align*}
    Since $\gamma_p\geq 0$, this implies $L^{-3}\|\gamma_p\|_1=Q_\gamma(0)\leq \rho$
    and hence $|Q_\gamma(z)|\leq L^{-3}\|\gamma_p\|_1\leq \rho$. 
   Regarding the second statement we split 
    \begin{align*}
        Q_\alpha=Q_1+Q_2,
    \end{align*}
such that $\widehat{Q}_i(k)=\mathbbm{1}_{\Omega_i}(k)\alpha_k$, where $\Omega_1$ is the set of all $k$ such that $\gamma_k\leq 1$ and $\Omega_2$ the set of all $k$ such that $\gamma_k> 1$. We verify \eqref{Eq:thermal_L_2_estimate} separately for $Q_1$ and $Q_2$. By \eqref{Eq:thermal_relation_off_diag} we obtain $|\widehat{Q}_1(k)|^2\leq 2\gamma_k$ and hence
\begin{align*}
    \int_{B_{\ell_I}(z)}|Q_{1}(x)|^2\mathrm{d}x\leq \|Q_1\|_2^2=L^{-3}\|\widehat{Q}_1\|_2^2\leq 2 L^{-3}\|\gamma_k\|_1\leq 2\rho.
\end{align*}
Using again \eqref{Eq:thermal_relation_off_diag} to study $Q_2$, we have $|\widehat{Q}_2(k)|\leq \sqrt{2}\gamma_k$ and therefore
\begin{align*}
|Q_2(z)|\leq L^{-3}\|\widehat{Q}_2\|_1\leq L^{-3}\sqrt{2}\|\gamma_k \|_1 \leq\sqrt{2}\rho,    
\end{align*}
which concludes the proof as
\begin{align*}
    \int_{B_{\ell_I}(z)}|Q_{2}(x)|^2\mathrm{d}x\leq \frac{4\pi}{3}\ell_I^3\|Q_2\|^2_\infty\leq\frac{8\pi}{3}\rho.
\end{align*}
\end{proof}
With Lemma \ref{Lem:Control_q_.}, we are in a position to control moments of local particle number operators in the subsequent Lemma \ref{Lem:Pre_Groenwall}.

\begin{lemma}
    \label{Lem:Pre_Groenwall}
   Recall the definition $\Gamma_0:=W_{N_0} \Gamma_{\mathrm{Bog}}W_{N_0} ^*$ with $N_0=N-\langle \cN \rangle_{\Gamma_{\mathrm{Bog}}}$. Then, for any $m\in \mathbb N$, there exists a constant $C_m>0$, which is independent of $\Gamma_0$, $\rho$, $L$ and $0\leq N_0\leq \rho L^3$, such that for all $z\in \Lambda$
    \begin{align}
    \label{Eq:Pre_Groenwall}
        \left\langle \mathcal{N}_{\ell_I}(z)^m \right\rangle_{\Gamma_0}= \left\langle W_{N_0}^* \mathcal{N}_{\ell_I}(z)^m W_{N_0}\right\rangle_{\Gamma_{\mathrm{Bog}}}\leq C_m.
    \end{align}
\end{lemma}
\begin{proof}
  Using the notation $\rho_0:=N_0/L^3\leq \rho$ and $f_z:=\sqrt{\rho_0}\mathbbm{1}_{B_{\ell_I}(z)}$ we have
  \begin{align*}
W_{N_0}^* \mathcal{N}_{\ell_I}(z)W_{N_0}=\mathcal{N}_{\ell_I}(z)+a(f_z)+a(f_z)^*+\frac{4\pi}{3}\frac{\rho_0}{\rho}.
  \end{align*}
  Taking this identity to the power $m$, and using $[\mathcal{N}_{\ell_I}(z),a(f_z)]=-a(f_z)$ to move all appearances of $\mathcal{N}_{\ell_I}(z)$ to the very left, we can write $W_{N_0}^* \mathcal{N}_{\ell_I}(z)^m W_{N_0}$ as a sum of terms of the form
  \begin{align*}
     & \ \ \ \   \left(\frac{4\pi}{3}\frac{\rho_0}{\rho}\right)^{m_1}\mathcal{N}_{\ell_I}(z)^{m_2}a(f_z)^{\#_1}\dots a(f_z)^{\#_{m_3}} + \hc\\
     & \leq \left(\frac{4\pi}{3}\right)^{2m_1} \mathcal{N}_{\ell_I}(z)^{2m_2}+ \left(a(f_z)^{\#_{m_3}}\right)^*\dots  \left(a(f_z)^{\#_{1}}\right)^*a(f_z)^{\#_1}\dots a(f_z)^{\#_{m_3}},
  \end{align*}
  with $m_1+m_2+m_3\leq m$ and $\#\in \{\cdot,*\}$. Using the fact that $\|f_z\|^2\leq \frac{4\pi}{3}$, it is elementary to see that
  \begin{align*}
     \left(a(f_z)^{\#_{m_3}}\right)^*\dots  \left(a(f_z)^{\#_{1}}\right)^*a(f_z)^{\#_1}\dots a(f_z)^{\#_{m_3}}\leq \left( \frac{4\pi}{3}\right)^{m_3}\left(\mathcal{N}_{\ell_I}(z)+m_3\right)^{m_3}.
  \end{align*}
  By our analysis so far, it is clear that in order to show \eqref{Eq:Pre_Groenwall}, it is enough to verify
  \begin{align*}
          \left\langle \mathcal{N}_{\ell_I}(z)^m \right\rangle_{\Gamma_{\mathrm{Bog}}}=\int_{B_{\ell_I}(z)} \mathrm{d}x_1\dots \int_{B_{\ell_I}(z)} \mathrm{d}x_m \left\langle a_{x_1}^* a_{x_1}\dots a_{x_m}^* a_{x_m} \right\rangle_{\Gamma_\mathrm{Bog}} \leq C_m.
  \end{align*}
 With the combinatorial coefficients $c_{m,j}$ defined by $c_{0,0}:=1$, $c_{0,j}:=0$ for $j\neq 0$ and $c_{m+1,j}:=c_{m,j-1}+jc_{m,j}$, we can write
  \begin{align*}
   & \ \ \ \  \int_{B_{\ell_I}(z)} \mathrm{d}x_1\dots \int_{B_{\ell_I}(z)} \mathrm{d}x_m  \, a_{x_1}^* a_{x_1}\dots a_{x_m}^* a_{x_m}\\
   &=\sum_{j=0}^m c_{m,j} \int_{B_{\ell_I}(z)} \mathrm{d}x_1\dots \int_{B_{\ell_I}(z)} \mathrm{d}x_j \, a_{x_j}^*\dots a_{x_1}^* a_{x_1}\dots a_{x_j}.
  \end{align*}
  Consequently, it is enough to bound 
  \begin{align*}
  T_m:=\int_{B_{\ell_I}(z)} \mathrm{d}x_1\dots \int_{B_{\ell_I}(z)} \mathrm{d}x_m \left\langle a_{x_1}^*\dots a_{x_m}^* a_{x_1}\dots a_{x_m} \right\rangle_{\Gamma_{\mathrm{Bog}}}    
  \end{align*}
  for $m\in \mathbb N$. Using the Wick rule \eqref{Eq:Wick_Rule} and the convention $x_{m+j}:=x_{j}$, we can write
  \begin{align*}
     T_m= \sum_{\sigma\in S_{2m}'}\int_{B_{\ell_I}(z)} \mathrm{d}x_1\dots \int_{B_{\ell_I}(z)} \mathrm{d}x_m Q_{\sigma,1}(x_{\sigma(1)}-x_{\sigma(2)})\dots Q_{\sigma,m}(x_{\sigma(2m-1)}-x_{\sigma(2m)}),
  \end{align*}
  where $Q_{\sigma,j}:=\overline{Q_{\alpha}}$ in case $\sigma(2j-1),\sigma(2j)$ are both in $\{1,\dots ,m\}$, which we refer to as case \textbf{A}, $Q_{\sigma,j}:=Q_{\alpha}$ in case $\sigma(2j-1),\sigma(2j)$ are both in $\{m+1,\dots ,2m\}$, which we refer to as case \textbf{B} and $Q_{\sigma,j}:=Q_{\gamma}$ in the left-over case \textbf{C}. Regarding the cases \textbf{A} and \textbf{B}, i.e. the cases $j$ where $|Q_{\sigma,j}|=|Q_\alpha|$, we enumerate all the $\sigma(2j-1)$ and $\sigma(2j)$ appearing in such a kernel $Q_{\sigma,j}(x_{\sigma(2j-1)}-x_{\sigma(2j)})$ by $x_{i_1},\dots ,x_{i_{2n}}$ with $i_j\in \{1,\dots,m\}$. Notably, $n\leq m$ and $i_{2j-1}\neq i_{2j}$, as $\sigma(2j-1)\neq \sigma(2j)$ in the cases \textbf{A} and \textbf{B}. Furthermore, every index $i\in \{1,\dots ,m\}$ can appear at most twice in the list $i_1,\dots ,i_{2n}$. Then, using the bound $|Q_{\sigma,j}(z)|\leq \rho $ in the case \textbf{C}, i.e. in the case $Q_{\sigma,j}=Q_{\gamma}$, we obtain
  \begin{align}
  \nonumber
    & \left|\int_{B_{\ell_I}(z)} \mathrm{d}x_1\dots \int_{B_{\ell_I}(z)} \mathrm{d}x_m Q_{\sigma,1}(x_{\sigma(1)}-x_{\sigma(2)})\dots Q_{\sigma,m}(x_{\sigma(2m-1)}-x_{\sigma(2m)})\right|\\
    \label{Eq:induction_base_multi_Q}
     & \ \ \leq \rho^{m-n}\int_{B_{\ell_I}(z)} \mathrm{d}x_1\dots \int_{B_{\ell_I}(z)} \mathrm{d}x_m |Q_{\alpha}(x_{i_1}-x_{i_2})|\dots |Q_{\alpha}(x_{i_{2n-1}}-x_{i_{2n}})|.
  \end{align}
  Finally, we show by induction in $n$ that the expression in \eqref{Eq:induction_base_multi_Q} is uniformly bounded by some constant $C_{m,n}$. The case $n=0$ is trivial, as $\ell_I=\rho^{-1/3}$. W.l.o.g. let us assume $i_1=1$. We first consider the case that the index $i_1=1$ appears twice, and w.l.o.g. we can assume that it appears again at $i_3=1$. Then, using
  \begin{align*}
      |Q_{\alpha}(x_{1}-x_{i_2})||Q_{\alpha}(x_{1}-x_{i_4})|\leq \frac{1}{2}|Q_{\alpha}(x_{1}-x_{i_2})|^2 + \frac{1}{2}|Q_{\alpha}(x_{1}-x_{i_4})|^2,
  \end{align*}
we obtain together with the bound in \eqref{Eq:thermal_L_2_estimate} that
  \begin{align}
  \nonumber 
  &   \int_{B_{\ell_I}(z)} \! \!   \!  \mathrm{d}x_1\dots \! \!  \int_{B_{\ell_I}(z)} \!   \! \!  \mathrm{d}x_m |Q_{\alpha}(x_{1}-x_{i_2})||Q_{\alpha}(x_{1}-x_{i_4})||Q_\alpha(x_{i_5}-x_{i_6})|\dots |Q_{\alpha}(x_{i_{2n-1}}-x_{i_{2n}})| \\
    \nonumber 
  &\ \ \leq \int_{B_{\ell_I}(z)} \mathrm{d}x_2\dots \int_{B_{\ell_I}(z)} \mathrm{d}x_m |Q_\alpha(x_{i_5}-x_{i_6})|\dots |Q_{\alpha}(x_{i_{2n-1}}-x_{i_{2n}})|\\
    \nonumber 
  & \ \ \ \  \times \frac{1}{2}\left(\int_{B_{\ell_I}(z)}\mathrm{d}x_1|Q_{\alpha}(x_{1}-x_{i_2})|^2+\int_{B_{\ell_I}(z)}\mathrm{d}x_1|Q_{\alpha}(x_{1}-x_{i_4})|^2\right)\\
  \label{Eq:use_induction_base}
  & \ \  \leq C \rho \int_{B_{\ell_I}(z)} \mathrm{d}x_2\dots \int_{B_{\ell_I}(z)} \mathrm{d}x_m |Q_\alpha(x_{i_5}-x_{i_6})|\dots |Q_{\alpha}(x_{i_{2n-1}}-x_{i_{2n}})|.
  \end{align}
  Notably, the term on the right hand side of \eqref{Eq:use_induction_base} can be bounded using the induction assumption for $n':=n-2$ and $m':=m-1$ by $\rho \rho^{n'-m'}=\rho^{n-m}$. In case the index $i_1=1$ appears only once, we use the estimate $|Q_{\alpha}(x_{1}-x_{i_2})|\leq \rho+\rho^{-1}|Q_{\alpha}(x_{1}-x_{i_2})|^2$ instead and proceed analogously.
\end{proof}

\subsection{Bounds on local particle numbers in correlated states}
\label{subsec_bound_correlated}
      We have the following control on the local particle numbers.
\begin{lemma}
\label{Lem:ad_hock_particle_control}
      Let $ \Gamma_s = e^{s D- \hc} \Gamma_0 e^{s D^*-\hc}$. Then, for any $C>0$ and $m,n\in \mathbb N$, there exists a constant $K>0$ such that for $0\leq s\leq 1$
    \begin{align*}
       \underset{|x_i-x_j|\leq C\ell_I}{\int\dots \int }\mathrm{d}x_1\dots \mathrm{d}x_m \, \Big\langle a_{x_m}^* \dots a_{x_1}^*\mathcal{N}_{C\ell_I}(x_1)^n a_{x_1}\dots a_{x_m}\Big\rangle_{\Gamma_s}\leq K\rho L^3 .
    \end{align*}
    Furthermore, $\int dw \Big\langle (\mathcal{N}_{C\ell_I}(w)+10)^p\Big\rangle_{\Gamma_s}\leq K_{p,C} L^3$.
\end{lemma}
\begin{proof}
We first consider
$F_p(s)
:=\int_\Lambda dw\,\left\langle\bigl(\mathcal N_{\chi_{\ell_I}}(w)+10\bigr)^p\right\rangle_{\Gamma_s}$ for $s\in [0,1]$.
By explicit computation, we have that
\begin{equation}
\label{eq:com_F_p}
	\begin{split}
		\Bigg[ \int &dw (\cN_{\chi_{\ell_I}} (w)+10)^p, D-D^*\Bigg]\\
		&=
		-\int \frac{1}{2}  \Theta_{\chi_{\ell_I},(x+y)/2}\eta (x-y) \tau (x-s) \tau (y-t)[ (\cN_{\chi_{\ell_I}} (w)+10)^p, 
    a_x^* a_y^* a_s a_t]+\hc\\
    &=-\sum_{k=0}^{p-1}
    \int \frac{1}{2}\Theta_{\chi_{\ell_I},(x+y)/2}
		\eta (x-y) \tau (x-s) \tau (y-t) (\cN_{\chi_{\ell_I}} (w)+10)^k\\
	&\hspace{2cm}\times	[ \cN_{\chi_{\ell_I}} (w), 
    a_x^* a_y^* a_s a_t]
    (\cN_{\chi_{\ell_I}} (w)+10)^{p-k-1}+\hc\\
 &=-\sum_{k=0}^{p-1}\int 
    \Theta_{\chi_{\ell_I},(x+y)/2}
		\eta (x-y) \tau (x-s) \tau (y-t) (\cN_{\chi_{\ell_I}} (w)+10)^k \chi_{\ell_I}(w-x)\\
  &\hspace{2cm}\times  a_x^* a_y^* a_s a_t
    (\cN_{\chi_{\ell_I}} (w)+10)^{p-k-1}+\hc\\
    &\quad+\sum_{k=0}^{p-1}\int 
   \Theta_{\chi_{\ell_I},(x+y)/2}
		\eta (x-y) \tau (x-s) \tau (y-t) (\cN_{\chi_{\ell_I}} (w)+10)^k \chi_{\ell_I}(w-s)\\
        &\hspace{2cm}\times    a_x^* a_y^* a_s a_t
    (\cN_{\chi_{\ell_I}} (w)+10)^{p-k-1}+\hc\\
    & =: T_1+T_2.
	\end{split}
\end{equation}

With the pull-through formula and Cauchy-Schwarz, we can bound
\begin{equation*}
	\begin{split}
		\abs{\la \xi, T_1 \xi\ra}
		\leq &C \int dw
		\Big(
		\int 
		\mathbbm{1}_{\abs{x-y}\leq 2\ell_c}\abs{ \tau (x-s)}^2\abs{ \tau (y-t)}^2 \chi_{\ell_I}(w-x)\\
        &\hspace{2cm}\times
    \norm{a_x a_y \Pi_{\ell_I/2,x}     (\cN_{\chi_{\ell_I}} (w)+10)^{(p-1)/2}\xi}^2
		\Big)^{1/2}\\
		&\times\Big(
		\int 
		\mathbbm{1}_{\abs{x-s}\leq \ell_c} \mathbbm{1}_{\abs{x-t}\leq 3\ell_c}
		\abs{\eta (x-y)}^2  \chi_{\ell_I}(w-x)\\
        &\hspace{2cm}\times
    \norm{a_s a_t   \Pi_{\ell_I/2,x}  (\cN_{\chi_{\ell_I}} (w)+10)^{(p-1)/2}\xi}^2
		\Big)^{1/2}\\
		\leq &C \norm{\tau}_2^2 \norm{\eta}_2 \ell_I^{3/2} \rho^{-(3/2) \delta}
		\la \xi, \int dw (\cN_{\chi_{\ell_I}} (w)+10)^p \xi\ra\\
		\leq &C \rho^{1/3-5\epsilon- (3/2) \delta} \la \xi, \int dw (\cN_{\chi_{\ell_I}} (w)+10)^p \xi\ra,
	\end{split}
\end{equation*}
where we used the local particle number cutoff for $y,s$ and $t$.
Similarly,
\begin{equation*}
	\begin{split}
		\abs{\la \xi, T_2 \xi\ra}
		\leq &C \int dw
		\Big(
		\int 
		\mathbbm{1}_{\abs{s-y}\leq 3\ell_c}\mathbbm{1}_{\abs{x-s}\leq \ell_c}
        \abs{ \tau (y-t)}^2 \chi_{\ell_I}(w-s)\\
        &\hspace{2cm}\times
    \norm{a_x a_y \Pi_{\ell_I/2,s}     (\cN_{\chi_{\ell_I}} (w)+10)^{(p-1)/2}\xi}^2
		\Big)^{1/2}\\
		&\times\Big(
		\int 
		\mathbbm{1}_{\abs{x-t}\leq 3\ell_c}
		\abs{\eta (x-y)}^2  \abs{ \tau (x-s)}^2 \chi_{\ell_I}(w-s)\\
        &\hspace{2cm}\times
    \norm{a_s a_t  \Pi_{\ell_I/2,x}  (\cN_{\chi_{\ell_I}} (w)+10)^{(p-1)/2}\xi}^2
		\Big)^{1/2}\\
		\leq &C \norm{\tau}_2^2 \norm{\eta}_2 \ell_I^{3/2} \rho^{-(3/2) \delta}
		\la \xi, \int dw (\cN_{\chi_{\ell_I}} (w)+10)^p \xi\ra\\
		\leq &C \rho^{1/3-5\epsilon- (3/2) \delta} \la \xi, \int dw (\cN_{\chi_{\ell_I}} (w)+10)^p \xi\ra.
	\end{split}
\end{equation*}
Using the two previous bounds in \eqref{eq:com_F_p}, we thus obtain 
\[|\partial_s F_p(s)|=\big|\big\langle\big[\int_\Lambda dw\,\bigl(\mathcal N_{\chi_{\ell_I}}(w)+10\bigr)^p,
D-D^*\big]\big\rangle_{\Gamma_s}\big|\leq KF_p(s).\]
By Gronwall's Lemma, this yields
 \begin{equation}
 \label{eq:gronwall_F}
 F_p(s)\leq KF_p(0)\leq K_pL^3
 \end{equation}
 where we used Lemma \ref{Lem:Pre_Groenwall} and a simple covering argument in the last inequality.
 
We now consider a fixed $C>0$. We can choose $n_C$ points $z_1,...,z_{n_C}\in \mathbb R^3$, so that
\[
B_{C\ell_I}(w)\subseteq\bigcup_{j=1}^{n_C}B_{\ell_I}(w+\ell_Iz_j).
\]
Since $\chi_{\ell_I}=1$ on $B_{\ell_I}(0)$, it follows that
\[
\mathcal N_{C\ell_I}(w)\leq\sum_{j=1}^{n_C}\mathcal N_{\chi_{\ell_I}}(w+\ell_Iz_j),
\]
and therefore, for $p\in\mathbb N$,
\[
\bigl(\mathcal N_{C\ell_I}(w)+10\bigr)^p\leq n_C^{p-1}\sum_{j=1}^{n_C}\bigl(\mathcal N_{\chi_{\ell_I}}(w+\ell_Iz_j)+10\bigr)^p.
\]
Taking the expectation in $\Gamma_s$ and integrating over $w$, we obtain
\[
\int_\Lambda dw\,\left\langle\bigl(\mathcal N_{C\ell_I}(w)+10\bigr)^p\right\rangle_{\Gamma_s}\leq n_C^pF_p(s).
\]
Combining this estimate with \eqref{eq:gronwall_F} proves the second bound in the statement of the Lemma.

We now show the first bound of the Lemma. Inserting a new variable $w$ and setting $R=(C+1)\ell_I$, we get
\begin{align*}
       &\underset{|x_i-x_j|\leq C\ell_I}{\int\dots \int }\mathrm{d}x_1\dots \mathrm{d}x_m \, \Big\langle a_{x_m}^* \dots a_{x_1}^*\mathcal{N}_{C\ell_I}(x_1)^n a_{x_1}\dots a_{x_m}\Big\rangle_{\Gamma_s}\\&\leq
\frac{1}{|B_{\ell_I}|}
\underset{|x_i-x_j|\leq C\ell_I}\int
dx_1\cdots dx_m\, \int_{B_{\ell_I}(x_1)} dw
\left\langle
a_{x_m}^*\cdots a_{x_1}^*
\mathcal N_{R}(w)^n
a_{x_1}\cdots a_{x_m}
\right\rangle_{\Gamma_s}\\&\leq
\frac{1}{|B_{\ell_I}|}
\int_\Lambda dw
\int_{B_{R}(w)^m}
dx_1\cdots dx_m\,
\left\langle
a_{x_m}^*\cdots a_{x_1}^*
\mathcal N_{R}(w)^n
a_{x_1}\cdots a_{x_m}
\right\rangle_{\Gamma_s}\\&\leq
\frac{1}{|B_{\ell_I}|}
\int_\Lambda dw
\left\langle
\mathcal N_{R}(w)^{n+m}
\right\rangle_{\Gamma_s}\leq K\rho L^3,
    \end{align*} 
where we used several times that $\cN_{R}(w)a_x=a_x(\cN_{R}(w)-1)$ if $x\in B_R(w)$ and the inequality shown above in the last estimate.
\end{proof}

\section{Coefficients of the quasi-free state}
\label{Sec:Coeff}
We analyze the relevant properties of the coefficients appearing in the trial state $\Gamma_\mathrm{Bog}$ defined in \cref{eq:def_Bog_state}.

Note that $\mathbb H(\rho_0^{\mathrm{id}})$ as defined in \eqref{eq:defHbog} is diagonalized by a Bogoliubov transformation with coefficients
\[
\varphi_p
 =  -\frac{1}{4}\ln\Big( 1 + \frac{16\pi\aa \rho_0^\mathrm{id} }{p^2} \Big).
\]
We also define the Bogoliubov dispersion
\[
  \eps_p = \sqrt{\abs{p}^4 + 16\pi\aa \rho_0^\mathrm{id}p^2  }
\]
for $p\in \Lambda^*\setminus \{0\}$ and find for $u_p=\cosh(\varphi_p)$ and $v_p=\sinh(\varphi_p)$ 
\begin{equation}
\label{eq:v_p_u_p_def}
v_p^2 = \frac{p^2+ 8\pi\aa  \rho_0^\mathrm{id} -\eps_p}{2\eps_p}
, \quad
u_p^2 = \frac{p^2+  8\pi\aa \rho_0^\mathrm{id} +\eps_p}{2\eps_p}
\end{equation}
and
\begin{equation*}
u_p^2+v_p^2 = \frac{p^2+8\pi\aa\rho_0^\mathrm{id}}{\eps_p},
\quad u_p v_p = -\frac{4\pi\aa\rho_0^\mathrm{id}}{\eps_p}
\end{equation*}

Having these coefficients, the occupation respectively pairing function $\gamma_p$ and $\alpha_p$, introduced above \eqref{Eq:thermal_relation_off_diag}, can be expressed explicitly as
\begin{equation}\label{eq:occupation_pairing}
	\begin{split}
  	\gamma_p &= \langle a_p^* a_p \rangle_{\Gamma_{\mathrm{Bog}}} =  \mathbbm{1}(p\in P_\mathrm{Bog}) \left( \frac{u_p^2 + v_p^2}{\exp (\beta \eps_p)-1} + v_p^2\right)\\
  	\alpha_p &= \langle a_{-p} a_p \rangle_{\Gamma_{\mathrm{Bog}}} =   \mathbbm{1}(p\in P_\mathrm{Bog}) u_p v_p \left( \frac{2}{\exp (\beta \eps_p)-1} + 1\right)
  	\end{split}
\end{equation}

We collect some properties of these coefficients.
\begin{lemma}
For $p\in \frac{2\pi}{L} \mathbbm{Z}^3$, let $v(p)$ be as in \eqref{eq:v_p_u_p_def} and $\alpha_p, \gamma_p$ as in \eqref{eq:occupation_pairing}. Then
\label{lemma_alpha_one}
\begin{equation}
\label{eq_v_p_two}
    \frac{1}{L^3}\sum_{p\in P_{\text{Bog}}}v_p^2\leq C(\rho_0^{\mathrm{id}})^{3/2}
\end{equation}
\begin{equation}
\label{eq:bound_alpha}
    \frac{1}{L^3}\sum_{p\in \Lambda^*}|\alpha_p|\leq C\rho^{7/6}
\end{equation}
\begin{equation}
\label{eq:bound_gamma}
    \frac{1}{L^3}\sum_{p\in \Lambda^*}|\gamma_p|\leq \rho.
\end{equation}

\begin{equation}
\label{eq:bound_gamma_p2}
    \frac{1}{L^3}\sum_{p\in \Lambda^*}p^2 |\gamma_p|\leq C\rho^{5/3}
\end{equation}
As a consequence $\langle \mathcal{K} \rangle_{\Gamma_{0}}\leq CL^3\rho^{5/3}$, and we have for any $f:(\Lambda^*)^3\longrightarrow \mathbb C$
\begin{equation}
\label{eq:bound_V}
 \left|  \frac{1}{L^3} \sum_{p,q,r\in\Lambda^*} f(p,q,r) \langle a_{p+r}^* a_{q-r}^* a_q a_p\rangle_{\Gamma_{0}} \right|
   \leq CL^3\norm{f}_\infty\rho^{2}.
\end{equation}

Moreover, for $p\in P_\mathrm{Bog}$,
\begin{equation}
\label{eq:Vf}
\abs{\widehat{Vf}(p)-8 \pi\aa} \leq C \rho^{2/3-2\epsilon}.
\end{equation}

\end{lemma}

\begin{proof}
For the first bound, with the definition \eqref{eq:v_p_u_p_def}, we find
\begin{equation*}
   \sum_{p\in P_{\text{Bog}}}v_p^2\leq  C \sum_{\substack{p \in P_\mathrm{Bog}\\ \abs{p}\leq\sqrt{\rho_0^\mathrm{id}}}} \frac{(\rho_0^{\text{id}})^{1/2}}{|p|}+ C \sum_{\substack{p \in P_\mathrm{Bog}\\ \abs{p}>\sqrt{\rho_0^\mathrm{id}}}}\frac{(\rho_0^{\text{id}})^2}{|p|^4} \leq CL^3(\rho_0^{\text{id}})^{3/2}.
\end{equation*}
For the second one, with \eqref{eq:occupation_pairing}, we get
\begin{equation*}
\begin{split}
  \sum_{p\in\Lambda^*}\abs{\alpha_p}
  &\leq  \sum_{p \in P_\mathrm{Bog}} \abs{u_p v_p} \left( \frac{2}{\exp (\beta \eps_p)-1} + 1\right)\\
  &\lesssim  \sum_{p \in P_\mathrm{Bog}} \frac{\rho_0^\mathrm{id}}{\eps_p} \left( \frac{2T}{\eps_p} + 1\right)\\
  &\lesssim \sum_{p \in P_\mathrm{Bog}} \frac{\rho_0^\mathrm{id}}{p^2}
  +C\sum_{p \in P_\mathrm{Bog}: \abs{p}\leq\sqrt{\rho_0^\mathrm{id}}} \frac{T}{p^2}
  +\rho_0^\mathrm{id} \sum_{p \in P_\mathrm{Bog}: \abs{p}>\sqrt{\rho_0^\mathrm{id}}} \frac{T}{\abs{p}^4}\\
  &\leq C\rho_0^\mathrm{id}\rho^{1/3-\epsilon} L^3
+C T\sqrt{\rho_0^\mathrm{id}} L^3
\leq C \rho^{7/6} L^3,
\end{split}
\end{equation*}
having used $\epsilon < 1/6$. 
The third bound is an immediate consequence of \eqref{eq:def_N0} as $\sum_{p\in \Lambda^*}\gamma_p=\langle \cN\rangle_{\Gamma_{\mathrm{Bog}}}$ and $\gamma_p\geq 0$.

We now show \eqref{eq:bound_gamma_p2} and compute
\begin{align*}
    \frac{1}{L^3}\sum_{p\in \Lambda^*}p^2 |\gamma_p|
    &=
    \frac{1}{L^3}\sum_{p\in P_\mathrm{Bog}}p^2  \frac{u_p^2 + v_p^2}{\exp (\beta \eps_p)-1}
   + \frac{1}{L^3}\sum_{p\in P_\mathrm{Bog}}p^2 v_p^2\\
   &\leq     \frac{1}{\beta L^3}\sum_{p\in P_\mathrm{Bog}}
\frac{\beta \eps_p}{\exp (\beta \eps_p)-1}
   + \frac{1}{L^3}\sum_{p\in P_\mathrm{Bog}}p^2 v_p^2\\
      &\leq     \frac{1}{\beta L^3}\sum_{p\in P_\mathrm{Bog}}
\frac{\beta p^2}{\exp (\beta p^2)-1}
   + \frac{C}{L^3}\sum_{p\in P_\mathrm{Bog}}p^2 \frac{(\rho_0^\mathrm{id})^2}{p^4}\\
   &\leq C \beta^{-5/2} + C \rho^{7/3-\epsilon}.
\end{align*}
Here, we used monotonicity to replace the Bogoliubov dispersion with the free one and an integral comparison in the last line.
We note that the bound on $\langle \mathcal{K}\rangle_{\Gamma_0}=\langle \mathcal{K}\rangle_{\Gamma_\mathrm{Bog}}=\sum_{p\in \Lambda^*}p^2 \gamma_p$ follows immediately from \eqref{eq:bound_gamma_p2}. Furthermore, by \eqref{eq:bound_alpha} and \eqref{eq:bound_gamma}, both $ \frac{1}{L^3}\sum_{p\in \Lambda^*}|\gamma_p|$ and $ \frac{1}{L^3}\sum_{p\in \Lambda^*}|\alpha_p|$ are bounded by $C\rho$, and clearly $\frac{1}{L^3}N_0\leq \rho$. Hence, \eqref{eq:bound_V} follows immediately from the explicit computation using \eqref{Eq:Wick_Rule}
\begin{align*}
   & \sum_{p,q,r\in\Lambda^*} f(p,q,r) \langle a_{p+r}^* a_{q-r}^* a_q a_p\rangle_{\Gamma_{0}}  =f(0,0,0)N_0^2+N_0\sum_{r\in \Lambda^*}f(0,0,r)\overline{\alpha}_r\\
   & +N_0 \sum_{p\in \Lambda^*}f(p,-p,-p)\alpha_p+N_0\sum_{p\in \Lambda^*} \left(f(p,0,0)+f(p,0,-p)+f(0,p,0)+f(0,p,p)\right)\gamma_p\\
   & + \sum_{p,q\in \Lambda^*}\left(f(p,q,0)+f(p,q,q-p)\right)\gamma_p\gamma_q+\sum_{p,v\in \Lambda^*}f(p,-p,v-p)\overline{\alpha}_v \alpha_p.
\end{align*}
The last bound follows from $\widehat{Vf}(p)$ being radial and $\widehat{Vf}(0)=8 \pi\aa$.

\end{proof}

In order to compare the Bogoliubov dispersion to the one of the free gas, we further introduce coefficients that interpolate between the two. Denote

\begin{equation}\label{eq:interpolation_coefficients}
  \varphi_p (s)
 =  -\frac{1}{4}\ln\left( 1 + s\frac{16\pi\aa \rho_0^\mathrm{id}}{p^2} \right),
 \quad
 \eps_p(s) = \sqrt{\abs{p}^4 + s 16\pi\aa \rho_0^\mathrm{id} p^2}
\end{equation}
for $0\leq s\leq 1$ and $p\in \Lambda^*\setminus \{0\}$ as well as $u_p(s)=\cosh(\varphi_p(s))$ and $v_p(s)=\sinh(\varphi_p(s))$. 

\begin{lemma}\label{lemma:interpolating_coefficients}
The functions defined above satisfy
\[
\partial_s \varphi_p(s)
=  - \frac{4\pi\aa\rho_0^\mathrm{id} p^2}{\eps_p(s)^2},
\]
\[
\partial_s (u_p (s)^2 + v_p(s)^2) 
=
\frac{s p^2}{\eps_p(s)^3}
[8\pi\aa\rho_0^\mathrm{id}]^2,
\]
\[
  \partial_s \eps_p(s) 
  = \frac{8\pi\aa \rho_0^\mathrm{id} p^2}{\eps_p(s)}
\]
and
\[
\partial_s\frac{1}{\exp (\beta \eps_p(s))-1} 
= - \frac{\beta \exp (\beta \eps_p(s)) }{[\exp (\beta \eps_p(s))-1]^2} \frac{ 8\pi\aa \rho_0^\mathrm{id} p^2}{\eps_p(s)}.
\]
\end{lemma}
\begin{proof}
	Direct computation. 
\end{proof}

\begin{lemma}\label{lemma:shift_rho_0}
Let $T< T_c(\rho)$, $\rho_0^\mathrm{id} = \rho -\rho_c(\beta)>0$. Then
    \begin{equation*}
      - \frac{CT}{ L}
       -C\rho_0^\mathrm{id}\rho^{1/3-\epsilon}
       \leq
       \frac{N_0}{L^3} -  \rho_0^\mathrm{id} - T\sqrt{\frac{\aa \rho_0^\mathrm{id}}{4\pi} }
        \leq 
\frac{CT}{ L}+C\rho e^{-c\rho^{-2\epsilon}}+C\rho_0^\mathrm{id}\rho^{1/3-\epsilon}
    \end{equation*}
and
    \begin{equation*}
        \abs{\frac{N_0}{L^3} -  \rho_0^\mathrm{id}} \leq 
\frac{CT}{ L}+C\rho e^{-c\rho^{-2\epsilon}}+C\rho^{7/6}
    \end{equation*}
    for $C$ independent of $\rho$, $T$, $N$.
    \end{lemma}
\begin{remark}
	Note that the first inequality in particular implies that for $\rho$ small enough we have $N_0 > 0$ for $L$ large enough making the trial state well-defined for large $N$. 
    Here we see that the first order effect of the Bogoliubov dispersion is to increase the number of particles in the condensate. This shift only appears quadratically in the energy and thus does not matter for the free energy to the precision we consider here; we extract it to show that we have a well-defined trial state in the entire temperature range. Unlike the terms of order $\rho_0^\mathrm{id}\rho^{1/3-\epsilon}$ it is in fact bigger than $\rho_0^\mathrm{id}$ for $T$ sufficiently close to $T_c$.

\end{remark}

\begin{proof}
Combining \cref{eq:rho_0id} and \cref{eq:def_N0}, we find
that 
	\begin{equation}
    \begin{split}
    \label{eq:diff_rho_0}
  \frac{N_0}{L^3}- \rho_0^\mathrm{id}&=\rho_c(\beta)-\frac{1}{L^3}\langle \cN\rangle_{\Gamma_{\mathrm{Bog}}}
  =\rho_c(\beta)-\frac{1}{L^3}\sum_{p\in\Lambda^*}\langle a_p^* a_p\rangle_{\Gamma_{\mathrm{Bog}}}\\
  &=\rho_c(\beta)- \frac{1}{L^3}\sum_{p\in P_\mathrm{Bog}} \left( \frac{u_p^2 + v_p^2}{ e^{\beta \eps_p}-1} + v_p^2\right).
  \end{split}
\end{equation}
First, the sum associated to  $v_p^2$ is bounded by $C(\rho_0^\mathrm{id})^{3/2}$ \eqref{eq_v_p_two}.
For the remaining momentum sum, we write
\begin{equation}
\label{eq:sep_sum}
\begin{split}
 & \frac{1}{L^3} \sum_{p\in P_\mathrm{Bog}} \frac{u_p^2 + v_p^2}{e^{\beta \eps_p}-1}
  =\frac{1}{L^3} \sum_{p\in P_\mathrm{Bog}} \frac{u_p (0)^2 + v_p(0)^2}{e^{\beta \eps_p(0)}-1}+\int_0^1 ds \frac{1}{L^3} \sum_{p\in P_\mathrm{Bog}} \partial_s\frac{u_p (s)^2 + v_p(s)^2}{e^{\beta \eps_p(s)}-1}.
\end{split}
\end{equation}
The first term on the r.h.s can be written as
\begin{equation}
\label{eq:exp_u(0)_v(0)}
\begin{split}
  &\frac{1}{L^3} \sum_{p\in P_\mathrm{Bog}} \frac{u_p (0)^2 + v_p(0)^2}{e^{\beta \eps_p(0)}-1}
  =\frac{1}{L^3} \sum_{p\in P_\mathrm{Bog}} \frac{1}{e^{\beta p^2}-1}
  \\&
  =\rho_c(\beta)
  - \frac{1}{L^3} \sum_{\substack{p\in \Lambda^*\\|p|>\rho^{1/3-\epsilon}}} \frac{1}{e^{\beta p^2}-1} 
  \\&-\frac{1}{(2\pi)^3}\int_{[-\frac{\pi}{L},\frac{\pi}{L}]^3} \frac{1}{e^{\beta p^2}-1} dp+\frac{1}{(2\pi)^3}\sum_{p\in\Lambda^*_+}\int_{[p-\frac{\pi}{L},p+\frac{\pi}{L}]^3}\Big(\frac{1}{e^{\beta p^2}-1}-\frac{1}{e^{\beta k^2}-1}\Big)dk. 
\end{split}
\end{equation}
Now the $\rho_c(\beta)$ here cancels the one in \eqref{eq:diff_rho_0}. Next we note that the second term in this equation has a minus sign which together with the minus sign in \eqref{eq:diff_rho_0} and the positivity of the summand show that it can be dropped for the lower bound. For the upper bound, note that for $|p|>\rho^{1/3-\epsilon}$, we have $\beta p^2\geq C\rho^{-2\epsilon}$ and thus for $\rho$ sufficiently small, $\beta p^2\geq 1$. Therefore $
e^{\beta p^2}-1\geq \frac{1}{2}e^{\beta p^2}$ and we can estimate
\begin{equation*}
\frac{1}{L^3} \sum_{\substack{p\in \Lambda^*\\|p|>\rho^{1/3-\epsilon}}} \frac{1}{e^{\beta p^2}-1} \leq \frac{C}{L^3} \sum_{\substack{p\in \Lambda^*\\|p|>\rho^{1/3-\epsilon}}} e^{-\beta p^2} \leq \frac{Ce^{-\frac{\beta}{2} \rho^{2/3-2\epsilon}}}{L^3} \sum_{p\in \Lambda^*} e^{-\frac{\beta p^2}{2}}. 
\end{equation*} 
The sum on the right side can be evaluated with 
\begin{equation}
\begin{split}
&\frac{1}{L^3}\sum_{p\in \Lambda^*}  e^{-\frac{\beta p^2}{2}} \leq \frac{1}{L^3}\Big(\sum_{p\in \mathbb{Z}} e^{-\frac{2\pi^2\beta}{L^2}p^2}\Big)^3\leq \frac{1}{L^3}\Big(1+ \int dp\; e^{-\frac{2\pi^2\beta}{L^2}p^2}\Big)^3\leq \frac{C}{\beta^{3/2}}+\frac{C}{L^3}\leq C\rho,
\end{split}
\end{equation}
and thus we obtain 
\begin{equation*}
\frac{1}{L^3} \sum_{\substack{p\in \Lambda^*\\|p|>\rho^{1/3-\epsilon}}} \frac{1}{e^{\beta p^2}-1} \leq C\rho e^{-c\rho^{-2\epsilon}}. 
\end{equation*}
The remaining two terms are Riemann approximation errors. For the third term we have, using $e^{\beta p^2}-1\geq \beta p^2$,
\begin{equation*}
\frac{1}{(2\pi)^3}\int_{[-\frac{\pi}{L},\frac{\pi}{L}]^3} \frac{1}{e^{\beta p^2}-1} dp\leq \frac{C}{\beta L}.
\end{equation*}
For the last term in \eqref{eq:exp_u(0)_v(0)}, we find 
\begin{equation*}
\begin{split}
\Big|\frac{1}{(2\pi)^3}&\sum_{p\in\Lambda^*_+}\int_{[p-\frac{\pi}{L},p+\frac{\pi}{L}]^3}\Big(\frac{1}{e^{\beta p^2}-1}-\frac{1}{e^{\beta k^2}-1}\Big)dk\Big| \leq \frac{C}{L^5}\sum_{p\in\Lambda^*_+} \sup_{k \in [p-\frac{\pi}{L},p+\frac{\pi}{L}]^3}{\text{D}^2\big(\frac{1}{e^{\beta k^2}-1}\big)}\\\leq &\frac{C}{L^5}\sum_{p\in\Lambda^*_+} \frac{1}{\beta p^4}\leq \frac{C}{\beta L},
\end{split}
\end{equation*}
having used that, by symmetry, the first term in the Taylor expansion does not contribute and that $|\text{D}^2\big(\frac{1}{e^{\beta k^2}-1}\big)|\leq C\beta^{-1}|k|^{-4}$. We have therefore shown that
\begin{equation}
\label{e:sum_u_o_v_o}
\frac{1}{L^3} \sum_{p\in P_\mathrm{Bog}} \frac{u_p (0)^2 + v_p(0)^2}{e^{\beta \eps_p(0)}-1}
  =\rho_c(\beta)+\cE
\end{equation}
where 
$
-C\frac{T}{L} -C \rho e^{-c\rho^{-2\epsilon}}\leq 
\mathcal E
\leq C
\frac{T}{ L}
.
$
We next consider the second term on the r.h.s of \eqref{eq:sep_sum}. By Lemma \ref{lemma:interpolating_coefficients}, we have
\begin{equation}\label{eq:expansionN0_start}
\begin{split}
  \frac{1}{L^3} &\sum_{p\in P_\mathrm{Bog}} \partial_s\frac{u_p (s)^2 + v_p(s)^2}{e^{\beta \eps_p(s)}-1}
  \\&=\frac{1}{L^3} \sum_{p\in P_\mathrm{Bog}}\frac{1}{e^{\beta \eps_p(s)}-1} \frac{s p^2}{\eps_p(s)^3}
[8\pi\aa\rho_0^\mathrm{id}]^2\\
&-\frac{1}{L^3} \sum_{p\in P_\mathrm{Bog}} \frac{\beta e^{\beta \eps_p(s)} }{[e^{\beta \eps_p(s)}-1]^2} \frac{8\pi\aa\rho_0^\mathrm{id} p^2}{\eps_p(s)}
\frac{p^2+s8\pi\aa\rho_0^\mathrm{id}}{\eps_p(s)}\\
  &=\frac{1}{L^3} \sum_{p\in P_\mathrm{Bog}}\frac{1}{e^{\beta \eps_p(s)}-1} \frac{s p^2}{\eps_p(s)^3}
[8\pi\aa\rho_0^\mathrm{id} ]^2-\frac{1}{L^3} \sum_{p\in P_\mathrm{Bog}} \frac{\beta  }{[e^{\beta \eps_p(s)}-1]^2} \frac{s p^2 [8\pi\aa\rho_0^\mathrm{id}]^2}{\eps_p(s)^2}
\\
&-\frac{1}{L^3} \sum_{p\in P_\mathrm{Bog}} \frac{\beta  }{[e^{\beta \eps_p(s)}-1]^2} \frac{ 8\pi\aa \rho_0^\mathrm{id}\abs{p}^4}{\eps_p(s)^2}
-\frac{1}{L^3} \sum_{p\in P_\mathrm{Bog}} \frac{\beta  }{e^{\beta \eps_p(s)}-1} \frac{8\pi\aa\rho_0^\mathrm{id} p^2[p^2+s8\pi\aa \rho_0^\mathrm{id}]}{\eps_p(s)^2}\\
\end{split}
\end{equation}
Combining the first two terms, we obtain
\begin{equation*}
\begin{split}
  &\frac{1}{L^3} \sum_{p\in P_\mathrm{Bog}}
  \abs{\frac{1}{e^{\beta \eps_p(s)}-1} \frac{s p^2}{\eps_p(s)^2}
[8\pi\aa\rho_0^\mathrm{id} ]^2
\beta\left[\frac{1}{\beta\eps_p(s)}
-\frac{1  }{e^{\beta \eps_p(s)}-1}
\right]}
\\
&\leq  \frac{C [\rho_0^\mathrm{id} ]^2}{L^3} \sum_{p\in P_\mathrm{Bog}}
  \abs{\frac{1}{e^{\beta \eps_p(s)}-1} \frac{s p^2}{\eps_p(s)^2}
\beta}\\
&\leq  \frac{C [\rho_0^\mathrm{id} ]^2}{L^3} \sum_{p\in P_\mathrm{Bog}}
  \abs{ \frac{s p^2}{\eps_p(s)^3}}
  \leq  \frac{C \rho_0^\mathrm{id} }{L^3} \sum_{\substack{p\in P_\mathrm{Bog}\\|p|\leq \sqrt{\rho_0^\mathrm{id}}}}
  \frac{1}{\abs{p}^2}+\frac{C (\rho_0^\mathrm{id})^2 }{L^3} \sum_{\substack{p\in P_\mathrm{Bog}\\|p|> \sqrt{\rho_0^\mathrm{id}}}}
  \frac{1}{\abs{p}^4}
  \leq C (\rho_0^\mathrm{id})^{3/2},
\\
\end{split}
\end{equation*}
where we used $\abs{1/x- 1/(e^x-1)}\leq C$ for $x>0$ in the first step.

We expand the third one further as
\begin{equation*}
\begin{split}
&\frac{1}{L^3} \sum_{p\in P_\mathrm{Bog}} \frac{\beta  }{[\exp (\beta \eps_p(s))-1]^2} \frac{8\pi\aa \rho_0^\mathrm{id} \abs{p}^4}{\eps_p(s)^2} \\
&=\frac{T}{L^3} \sum_{p\in P_\mathrm{Bog}} 
\frac{ 8\pi\aa\rho_0^\mathrm{id} \abs{p}^4}{\eps_p(s)^4}
+\frac{\beta}{L^3} \sum_{p\in P_\mathrm{Bog}} 
\left(\frac{1  }{[\exp (\beta \eps_p(s))-1]^2} -\frac{1}{\beta^2 \eps_p(s)^2}\right)\frac{8\pi\aa \rho_0^\mathrm{id} \abs{p}^4}{\eps_p(s)^2}
\end{split}
\end{equation*}
Now bounding the bracket in the second part here by $C/(\beta \eps_p(s))$ we find that the corresponding sum is bounded by $C L^{-3}\rho_0^\mathrm{id}\sum_{p\in P_\mathrm{Bog}} \abs{p}^{-2} \leq C \rho_0^\mathrm{id} \rho^{1/3-\epsilon}$.

Finally, for the fourth term in \eqref{eq:expansionN0_start},
\begin{equation*}
\begin{split}
\frac{1}{L^3} &\sum_{p\in P_\mathrm{Bog}} \abs{\frac{\beta  }{e^{\beta \eps_p(s)}-1} \frac{8\pi\aa \rho_0^\mathrm{id} p^2[p^2+s8\pi\aa\rho_0^\mathrm{id}]}{\eps_p(s)^2}} \leq \frac{C\rho_0^\mathrm{id}\beta}{L^3}\sum_{p\in P_\mathrm{Bog}} \frac{1 }{e^{\beta \eps_p(s)}-1}\\& \leq C\rho_0^\mathrm{id}\rho^{1/3}
\end{split}
\end{equation*}
having used that the second sum is of order $\beta^{-3/2}L^3$.
Combining these estimates therefore yields
\begin{equation}
\label{eq:sum_bound_deriv}
     \int_0^1 ds 
     \abs{\frac{1}{L^3} \sum_{p\in P_\mathrm{Bog}} \partial_s\frac{u_p (s)^2 + v_p(s)^2}{e^{\beta \eps_p(s)}-1}
     +\frac{T}{L^3} \sum_{p\in P_\mathrm{Bog}} 
\frac{8\pi\aa \rho_0^\mathrm{id} \abs{p}^4}{\eps_p(s)^4}
     }\leq C\rho_0^\mathrm{id} \rho^{1/3-\epsilon}.
\end{equation}
Thus, we have extracted the main term for which we can now perform the $s$-integration. We have
\begin{equation*}
\begin{split}
\int_0^1 ds 
\frac{T}{L^3} \sum_{p\in P_\mathrm{Bog}} 
\frac{8\pi\aa \rho_0^\mathrm{id} \abs{p}^4}{\eps_p(s)^4}
=-\int_0^1 ds 
\frac{T}{2L^3} \sum_{p\in P_\mathrm{Bog}} 
\partial_s\frac{\abs{p}^2}{\eps_p(s)^2}
=\frac{T}{L^3} \sum_{p\in P_\mathrm{Bog}} \frac{8\pi\aa\rho_0^\mathrm{id} }{\abs{p}^4 + 16\pi\aa \rho_0^\mathrm{id}p^2}.
\end{split}
\end{equation*}
We restore high momenta giving an error of order $T\rho_0^\mathrm{id}/\rho^{1/3-\epsilon}\lesssim \rho_0^\mathrm{id} \rho^{1/3+\epsilon}$ and switch to a Riemann integral analogously to the one for $\rho_c$ above. 
By scaling $p= \sqrt{16\pi\aa\rho_0^\mathrm{id} } \xi$ we find
$$
\frac{T}{2(2\pi)^3}\int d^3p \frac{\rho_0^\mathrm{id} 16\pi\aa}{\abs{p}^4 + 16 \pi\aa p^2 \rho_0^\mathrm{id} }
=\frac{T\sqrt{16\pi\aa\rho_0^\mathrm{id} }}{2(2\pi)^3}\int d^3\xi \frac{1}{\abs{\xi}^4 +  \xi^2  } 
=T \sqrt{\frac{\aa \rho_0^\mathrm{id}}{4\pi} }
$$
Substituting this together with \eqref{eq_v_p_two}, \eqref{e:sum_u_o_v_o} and \eqref{eq:sum_bound_deriv} into \eqref{eq:diff_rho_0} completes the proof.

\end{proof}

\section{Dressing the Hamiltonian}
\label{Sec:Dressing}

We denote the potential energy as
\[
\cV = \frac{1}{2} \int dxdy V(x-y) a_x^* a_y^* a_y a_x
\]
and the kinetic energy as
\[
\cK = \int dx \nabla_x a_x^* \nabla_x a_x.
\]
In this Section we investigate the impact of the correlation structure $D$, appearing in the definition of our trial state $ \Gamma_s = e^{s D- \hc} \Gamma_0 e^{s D^*-\hc}$, on both the potential as well as the kinetic energy. As can be seen in the subsequent Lemma \ref{Lem:potential_expansion} and Lemma \ref{Lem:kinetic_expansion}, the presence of this additional structure gives rise to additional contributions on top of the quasi-free expectation $\langle \cV \rangle_{\Gamma_0}$ and $\left\langle \cK \right\rangle_{\Gamma_0}$ respectively. The proof of Lemma \ref{Lem:potential_expansion} is then carried out in Subsection \ref{Subsection:Potential_energy}, while the proof of Lemma \ref{Lem:kinetic_expansion} is the content of Subsection \ref{Subsec:Kinetic}.

\begin{lemma}\label{Lem:potential_expansion}
	Let $ \Gamma_t := e^{tD- \hc} \Gamma_0 e^{t D^*-\hc}$. Then we obtain,  for $\kappa:= \ell_c^{-5}$ and a suitable constant $C>0$
	\begin{equation*}
		\begin{split}
        \langle \cV \rangle_{\Gamma_1}
			&\leq \langle \cV \rangle_{\Gamma_0}\\
			&-\mathrm{Re}\left\langle \int dxdydsdt    Vw (x-y) \tau (x-s) \tau (y-t) a_x^* a_y^* a_s a_t\right\rangle_{\Gamma_0}\\
			&+\frac{1}{2}\left\langle  \int dxdydsdtdudv    Vw^2 (x-y) \tau (x-s) \tau (y-t) \tau (x-u) \tau (y-v) a_u^* a_v^* a_s a_t \right\rangle_{\Gamma_0}\\
			&+C L^3\rho^{3/2} \sqrt{\kappa}.
		\end{split}
	\end{equation*}
\end{lemma}

\begin{lemma}
\label{Lem:kinetic_expansion}
Let $ \Gamma_t := e^{tD- \hc} \Gamma_0 e^{t D^*-\hc}$. Then we obtain for  $\kappa:= \ell_c^{-5}$ and a suitable constant $C>0$
	\begin{equation*}
		\begin{split}
			\left\langle \cK \right\rangle_{\Gamma_1}
			&\leq  \left\langle \cK \right\rangle_{\Gamma_0}+\left\langle \cT_1+\cT_2\right\rangle_{\Gamma_0}\\
            &+\frac{1}{2}\left\langle \int dxdydsdtdudv    Vwf (x-y) \tau (x-s) \tau (y-t) \tau (x-u) \tau (y-v) a_u^* a_v^* a_s a_t\right\rangle_{\Gamma_0}\\
			&+C L^3\rho^{3/2} \sqrt{\kappa}+CL^3 \rho^2 \left(\frac{\log \ell_c}{\ell_c}+\frac{1}{\ell_c}\right),
		\end{split}
	\end{equation*}
where 
\begin{equation}
\label{eq:def_T_1_T_2}
\begin{split}
\cT_1&=\int dxdydsdt   \, \Delta \eta (x-y) \tau (x-s) \tau (y-t) a_x^* a_y^* a_s a_t +\hc,\\
\cT_2&=2\int dxdydsdt\,    \nabla \eta (x-y) \nabla \tau (x-s) \tau (y-t)  a_x^* a_y^* a_s a_t+\hc.
\end{split}
\end{equation}
\end{lemma}

\subsection{Potential energy}
\label{Subsection:Potential_energy}
In order to compute $\langle \cV \rangle_{\Gamma_1}$, or more generally $\langle \mathcal{V} \rangle_{\Gamma_r}$, we will employ the first order Duhamel expansion
\begin{align}
\label{Eq:descriptive_part_Duhamel}
    \langle \mathcal{V} \rangle_{\Gamma_r}= \langle \mathcal{V} \rangle_{\Gamma_0}+\int_0^r \langle [\mathcal{V},D-D^*]\rangle_{\Gamma_u}\mathrm{d}u = \langle \mathcal{V} \rangle_{\Gamma_0}+2\int_0^r \mathrm{Re}\langle [\mathcal{V},D]\rangle_{\Gamma_u}\mathrm{d}u,
\end{align}
where $[\mathcal{V},D]$ is explicitly given by
\begin{align*}
   & [\mathcal{V},D]  =-\frac{1}{2} \int dxdydsdt \,     V\eta (x-y) \tau (x-s) \tau (y-t) a_x^* a_y^* a_s a_t \Theta\left(\rho^\delta\cN_{\chi_{\ell_I}}(\frac{x+y}{2})\right)\\
    & -\int dxdy dz dsdt \,     V(x-y) \eta (z-y) \tau (z-s) \tau (y-t) a_x^* a_y^* a_z^* a_x a_t a_s \Theta\left(\rho^\delta\cN_{\chi_{\ell_I}}(\frac{z+y}{2})\right)\\
      &  + \int dxdy dz dy'dz' \,     \Theta\left(\rho^\delta\cN_{\chi_{\ell_I}}(\frac{z'+y'}{2})\right)\eta(z'-y')V(x-y) \tau (z-z') \tau (y-y')\\
      & \ \ \ \ \  \times a_{z'}^* a_{y'}^*   a_{x}^*a_x a_y a_{z}\\
    & +\frac{1}{2} \int dxdydx'dy' \,     \Theta\left(\rho^{\delta}\cN_{\chi_{\ell_I}}(\frac{x'+y'}{2})\right)\eta(x'-y')V(x-y) \tau (x-x') \tau (y-y') a_{y'}^* a_{x'}^*a_x a_y \\
    &  =: \mathcal{V}_1 + \mathcal{V}_2+ \mathcal{V}_3+ \mathcal{V}_4,
\end{align*}
Besides $\langle \mathcal{V} \rangle_{\Gamma_0}$, the term $\langle \mathcal{V}_1\rangle_{\Gamma_u}$ is the main contributor in the expansion \eqref{Eq:descriptive_part_Duhamel}, which carries an energy of the order $\rho^2 L^3$ that can be extracted by an additional Duhamel expansion. In contrast to $\mathcal{V}_1$, we will see that the terms $\mathcal{V}_2$, $\mathcal{V}_3$ and $\mathcal{V}_4$ are error terms that contribute only to the order $L^3\rho^{3/2} \sqrt{\kappa}$, where $\kappa$ is as in Lemma \ref{Lem:potential_expansion}. While we postpone the proof of Lemma \ref{Lem:potential_expansion} to the end of Subsection \ref{Subsection:Potential_energy}, we will illustrate in the following how to control $\langle \mathcal{V}_i\rangle_{\Gamma_u}$ for $i\in \{2,3,4\}$. For this purpose, let us use the abbreviation $\theta:=\Theta(\rho^\delta \cdot )$ and use the Cauchy-Schwarz inequality
\begin{align*}
 \frac{1}{2}\mathrm{Re} \mathcal{V}_2   \leq \,&\frac{\epsilon}{4} \int dxdy  \,     V (x-y)  a_x^* a_y^*a_y a_x\\
    \nonumber
    &+\frac{1}{2\epsilon} \int dxdydz dsdt dz' ds' dt' \,     V (x-y)\tau (z-s) \tau (y-t)\tau(z'-s')\tau(y-t') \\
    & \times \eta(z-y)\eta(z'-y)\theta\left(\cN_{\chi_{\ell_I}}\left(\frac{z'+y}{2}\right)\right)a_{t'}^* a_{s'}^*  a_x^* a_{z'} a_{z}^*  a_x a_s a_t \theta\left(\cN_{\chi_{\ell_I}}\left(\frac{z+y}{2}\right)\right).
\end{align*}
Using the canonical commutation relations $a_{z'} a_{z}^*=  \delta(z-z')+a_{z}^* a_{z'}$ and the definition
\begin{align*}
    Q^{\textrm{(Ia)}}: & =\int dxdydz dsdt ds' dt' \,     V (x-y)\eta(z-y)^2\tau (z-s) \tau (y-t)\\
    &\ \ \times  \tau(z-s')\tau(y-t')
    \theta\left(\cN_{\chi_{\ell_I}}\left(\frac{z+y}{2}\right)\right)a_{t'}^* a_{s'}^*  a_x^*  a_x a_s a_t \theta\left(\cN_{\chi_{\ell_I}}\left(\frac{z+y}{2}\right)\right)\\
     Q^{\textrm{(Ib)}}: & =\int dxdydz dsdt dz' ds' dt' \,     V (x-y)\eta(z-y)\eta(z'-y)\tau (z-s) \tau (y-t)\\
    &\ \ \times  \tau(z'-s')\tau(y-t')\theta\left(\cN_{\chi_{\ell_I}}\left(\frac{z'+y}{2}\right)\right)a_{t'}^* a_{s'}^*  a_x^*  a_{z}^*  a_{z'} a_x a_s a_t \theta\left(\cN_{\chi_{\ell_I}}\left(\frac{z+y}{2}\right)\right),
\end{align*}
we can therefore estimate
\begin{align}
\label{Eq:estimate_first_Ia,b}
    \frac{1}{2}\mathrm{Re} \mathcal{V}_2   \leq \frac{\epsilon}{2}\mathcal{V}+\frac{1}{2\epsilon} \left(Q^{\textrm{(Ia)}}+Q^{\textrm{(Ib)}}\right).
\end{align}
The subsequent Lemma \ref{Lem:Aux_potential} then provides sufficient apriori bounds on $\langle Q^{\textrm{(Ia)}}\rangle_{\Gamma_u}$ and $\langle Q^{\textrm{(Ib)}}\rangle_{\Gamma_u}$. In order to avoid repetition, we identify $Q^{\textrm{(Ia)}}$ and $Q^{\textrm{(Ib)}}$ as members of a much larger family of operators  
\begin{align}
\label{Eq:def_Ia}
        & Q^{\textrm{(Ia)}}_{g,W,\beta_1,\beta_2}:  =\int \mathrm{d}x\mathrm{d}y\mathrm{d}z\mathrm{d}x_1\mathrm{d}y_1\mathrm{d}z_1\mathrm{d}x_2\mathrm{d}y_2\mathrm{d}z_2 \mathrm{d}y_3\mathrm{d}y_4 W(x-y)\eta(y_3-z) \eta(y_4-z)\\
        \nonumber
       & \ \  \times   \beta_1(x-x_1)\beta_1(x-x_2)\beta_2(y-y_3)\beta_2(y-y_4) \tau(y_3-y_1)\tau(z-z_1)\tau(y_4-y_2)\tau(z-z_2) \\
       \nonumber
       &\ \ \times g\! \left( \mathcal{N}_{\chi_{\ell_I}}\left(\frac{y_3+z}{2}\right)\right) a_{z_1}^*a_{y_1}^* a_{x_1}^* a_{x_2} a_{y_2}a_{z_2}g\! \left( \mathcal{N}_{\chi_{\ell_I}}\left(\frac{y_4+z}{2}\right)\right),\\
       \label{Eq:def_Ib}
     &   Q^{\textrm{(Ib)}}_{g,W,\beta_1,\beta_2}:  =\int \mathrm{d}x\mathrm{d}y\mathrm{d}x_1\mathrm{d}y_1\mathrm{d}z_1\mathrm{d}x_2\mathrm{d}y_2\mathrm{d}z_2 \mathrm{d}y_3 \mathrm{d}z_3\mathrm{d}y_4 \mathrm{d}z_4 W(x-y)\eta(y_3-z_3) \eta(y_4-z_4)\\
        \nonumber
       &   \times   \beta_1(x-x_1)\beta_1(x-x_2)\beta_2(y-y_3)\beta_2(y-y_4) \tau(y_3-y_1)\tau(z_1-z_3)\tau(y_4-y_2)\tau(z_2-z_4) \\
       \nonumber
       & \times g\! \left( \mathcal{N}_{\chi_{\ell_I}}\left(\frac{y_3+z_3}{2}\right)\right) a_{z_4}^*a_{z_1}^*a_{y_1}^* a_{x_1}^* a_{x_2} a_{y_2}a_{z_2}a_{z_3}g\! \left( \mathcal{N}_{\chi_{\ell_I}}\left(\frac{y_4+z_4}{2}\right)\right),
\end{align}
where $\beta_1,\beta_2\in \left\{\delta ,\tau,\ell_c \partial_j \tau\right\}$, $g$ is one of the three functions $g(m):=\Theta(\rho^\delta m)$, $g(m):=1-\Theta(\rho^\delta m)$ or the constant function $g(m)=1$, and we choose as the potential
\begin{align*}
    W\in \{V,Vf,V\eta^2,\Delta \eta,|\Delta \eta|,\frac{1}{\ell_c}\partial_j \eta,|\frac{1}{\ell_c}\partial_j \eta| \}.
\end{align*}
It is the content of Lemma \ref{Lem:Aux_potential} to provide bounds on the operators defined in \eqref{Eq:def_Ia} and \eqref{Eq:def_Ib}, and in particular on $Q^{\textrm{(Ia)}}=Q^{\textrm{(Ia)}}_{\theta,V,\delta,\delta}$ and $Q^{\textrm{(Ib)}}=Q^{\textrm{(Ib)}}_{\theta,V,\delta,\delta}$. Together with \eqref{Eq:estimate_first_Ia,b}, Lemma \ref{Lem:Aux_potential} yields for an optimal choice of $\epsilon>0$
\begin{align}
\label{Eq:in_text_V_2}
    \frac{1}{2}\mathrm{Re} \langle \mathcal{V}_2\rangle_{\Gamma_u}\leq  \left\langle Q^{\textrm{(Ia)}}_{\theta,V,\delta,\delta}+Q^{\textrm{(Ib)}}_{\theta,V,\delta,\delta} \right\rangle_{\Gamma_u}^{1/2} \langle \mathcal{V} \rangle_{\Gamma_u}^{1/2}\lesssim L^{3/2} \sqrt{\rho \kappa}\langle \mathcal{V} \rangle_{\Gamma_u}^{1/2}.
\end{align}
Anticipating already that $\langle \mathcal{V} \rangle_{\Gamma_u}^{1/2}$ is of the order $L^{3/2}\rho$, we expect that the right side of \eqref{Eq:in_text_V_2} is indeed a negligible error term in the sense of Lemma \ref{Lem:potential_expansion}. In a similar fashion, we have by Lemma \ref{Lem:Aux_potential}
\begin{align}
\label{Eq:in_text_V_3}
   \frac{1}{2} \mathrm{Re} \langle \mathcal{V}_3\rangle_{\Gamma_u} &\leq   \left\langle Q^{\textrm{(IIa)}}_{\theta,V,\delta,\delta}+Q^{\textrm{(IIb)}}_{\theta,V,\delta,\delta} \right\rangle_{\Gamma_u}^{1/2} \langle \mathcal{V} \rangle_{\Gamma_u}^{1/2}\lesssim L^{3/2}\sqrt{\rho \kappa}\langle \mathcal{V} \rangle_{\Gamma_u}^{1/2},
\end{align}
where we define the family of operators
\begin{align}
\label{Eq:def_IIa}
     Q^{\textrm{(IIa)}}_{g,W,\beta_1,\beta_2} : & = \int \mathrm{d}x \mathrm{d}y \mathrm{d}z \mathrm{d}x_1 \mathrm{d}y_1 \mathrm{d}z_1 \mathrm{d}x_2 \mathrm{d}y_2 \mathrm{d}z_2 W(x-y) \eta(y_1-z_1) \eta(y_2 - z_2) \\
     \nonumber 
      & \ \  \times  \beta_1(x - x_1) \beta_1(x - x_2) (\tau*\beta_2)(y - y_1) (\tau * \beta_2)(y-y_2) \tau(z - z_1) \tau(z - z_2)\\
      \nonumber
      & \ \ \times g\! \left( \mathcal{N}_{\chi_{\ell_I}}\left(\frac{y_1+z_1}{2}\right)\right)a_{z_1}^*a_{y_1}^* a_{x_1}^* a_{x_2} a_{y_2}a_{z_2}g\! \left( \mathcal{N}_{\chi_{\ell_I}}\left(\frac{y_2+z_2}{2}\right)\right), \\
      \label{Eq:def_IIb}
      Q^{\textrm{(IIb)}}_{g,W,\beta_1,\beta_2} : & = \int \mathrm{d}x \mathrm{d}y  \mathrm{d}x_1 \mathrm{d}y_1 \mathrm{d}z_1 \mathrm{d}x_2 \mathrm{d}y_2 \mathrm{d}z_2 \mathrm{d}z_3 \mathrm{d}z_4 W(x-y) \eta(y_1-z_1) \eta(y_2 - z_2) \\
      \nonumber
      &   \times   \beta_1(x - x_1) \beta_1(x - x_2)(\tau*\beta_2)(y - y_1) (\tau * \beta_2)(y-y_2) \tau(z_3 - z_1) \tau(z_4 - z_2)\\
      \nonumber
      & \times g\! \left( \mathcal{N}_{\chi_{\ell_I}}\left(\frac{y_1+z_1}{2}\right) \right)a_{z_4}^* a_{z_1}^*a_{y_1}^* a_{x_1}^* a_{x_2} a_{y_2}a_{z_2}a_{z_3}g\! \left( \mathcal{N}_{\chi_{\ell_I}}\left(\frac{y_2+z_2}{2}\right)\right).
\end{align}
Finally, employing the family of operators
\begin{align}
\label{Eq:def_III}
     &  Q^{\textrm{(III)}}_{g,W,\xi_1,\xi_2,\zeta_1,\zeta_2}:  =\int \mathrm{d}x \mathrm{d}y \mathrm{d}x_1 \mathrm{d}y_1\mathrm{d} x_2 \mathrm{d}y_2 \mathrm{d}x_3 \mathrm{d}y_3 \mathrm{d}x_4 \mathrm{d}y_4 W(x-y)  \xi_1(x-x_1)\xi_1(x-x_2)\\
       \nonumber
       & \ \ \ \ \ \times \xi_2(y-y_1)\xi_2(y-y_2)\zeta_1(x_1-x_3)\zeta_1(x_2-x_4)\zeta_2(y_1-y_3)\zeta_2(y_2-y_4) \\
       \nonumber
       & \ \ \ \ \  \times \eta(x_1-y_1)\eta(x_2-y_2) g\! \left( \mathcal{N}_{\chi_{\ell_I}}\left(\frac{y_1+x_1}{2}\right)\right) a_{y_3}^* a_{x_3}^* a_{x_4}a_{y_4}g\! \left( \mathcal{N}_{\chi_{\ell_I}}\left(\frac{y_2+x_2}{2}\right)\right),
    \end{align}
  which we define specifically for $\xi_1,\xi_2\in \left\{\delta,\tau,\ell_c \partial_j \tau,\tau*\tau, \ell_c\tau* \partial_j\tau\right\}$ as well as $\zeta_1,\zeta_2\in \left\{\delta,\tau,\ell_c\partial_j\tau\right\}$, we obtain by Lemma \ref{Lem:Aux_potential} 
\begin{align}
\label{Eq:in_text_V_4}
       \mathrm{Re} \langle \mathcal{V}_4\rangle_{\Gamma_u} &\leq   \left\langle Q^{\textrm{(III)}}_{\theta,V,\tau,\tau,\delta,\delta} \right\rangle_{\Gamma_u}^{1/2} \langle \mathcal{V} \rangle_{\Gamma_u}^{1/2}\lesssim L^{3/2}\sqrt{\rho \kappa}\langle \mathcal{V} \rangle_{\Gamma_u}^{1/2}.
\end{align}

The three distinct estimates appearing in \eqref{Eq:in_text_V_2}, \eqref{Eq:in_text_V_3} and \eqref{Eq:in_text_V_4} are prototypical for the various bounds that are necessary to verify Lemma \ref{Lem:potential_expansion}, and they play a key part in the proof of Lemma \ref{Lem:kinetic_expansion} as well. We now verify the auxiliary Lemma \ref{Lem:Aux_potential}, which uses the strong bounds on the number of local particles from Lemma \ref{Lem:ad_hock_particle_control} as an input, and which gives us the necessary a priori bounds on the three families of operators $Q^{\textrm{(Ia--b})}$, $Q^{\textrm{(IIa--b)}}$ and $Q^{\textrm{(III)}}$.

\begin{lemma}
\label{Lem:Aux_potential}
Let $Q^{\textrm{(Ia)}}_{g,W,\beta_1,\beta_2}$ and $Q^{\textrm{(Ib)}}_{g,W,\beta_1,\beta_2}$ be the operators defined in \eqref{Eq:def_Ia} and \eqref{Eq:def_Ib}, $Q^{\textrm{(IIa)}}_{g,W,\beta_1,\beta_2}$ and $Q^{\textrm{(IIb)}}_{g,W,\beta_1,\beta_2}$ the operators from \eqref{Eq:def_IIa} and \eqref{Eq:def_IIb} and let $Q^{\textrm{(III)}}_{g,W,\xi_1,\xi_2,\zeta_1,\zeta_2}$ be as in \eqref{Eq:def_III}. Then, there exists a $C>0$ such that for $X\in \{Ia,Ib,IIa,IIb\}$ and $0 \leq s \leq 1$
    \begin{align}
    \label{Eq:aux_Q_Iab}
        \left|\left\langle Q^{(X )}_{g,W,\beta_1,\beta_2} \right\rangle_{\Gamma_s}\right| \leq  CL^3 \frac{\rho}{\ell_c^5} ,
    \end{align}
        and \eqref{Eq:aux_Q_Iab} holds as well for $Q^{\textrm{(III)}}_{g,W,\xi_1,\xi_2,\zeta_1,\zeta_2}$ in case $\xi_1,\xi_2\neq \delta$. Furthermore, in the special case $g=1-\Theta(\rho^\delta \cdot )$, there exists for all $\alpha\in \mathbb N$ a $C_\alpha>0$ such that for $X\in \{Ia,Ib,IIa,IIb\}$
    \begin{align}
      \label{Eq:aux_Q_Iab_special}
       \left|\left\langle Q^{(X )}_{g,W,\beta_1,\beta_2} \right\rangle_{\Gamma_s}\right|   \leq  C_\alpha L^3 \rho^\alpha  ,
    \end{align}
     and \eqref{Eq:aux_Q_Iab_special} holds as well for $Q^{\textrm{(III)}}_{g,W,\xi_1,\xi_2,\zeta_1,\zeta_2}$ in case either $\xi_1,\xi_2\neq \delta$ or $\zeta_1,\zeta_2\neq \delta$.
\end{lemma}
\begin{proof}
    In order to estimate the operator $Q^{\textrm{(Ia)}}_{g,W,\beta_1,\beta_2}$, we employ the simple Cauchy-Schwarz inequality for $u:=W(x-y) \beta_1(x-x_1)\beta_1(x-x_2)\beta_2(y-y_3)\beta_2(y-y_4)$
        \begin{align*}
      &  2u \, \eta(y_3-z) \eta(y_4-z)\tau(y_3 \! - \! y_1)\tau(z \! - \! z_1)\tau(y_4 \! - \! y_2)\tau(z \! - \! z_2)\\
      &  \ \   \ \  \times g\! \left( \mathcal{N}_{\chi_{\ell_I}}\left(\frac{y_3+z}{2}\right)\right) a_{z_1}^*a_{y_1}^* a_{x_1}^* a_{x_2} a_{y_2}a_{z_2}g\! \left( \mathcal{N}_{\chi_{\ell_I}}\left(\frac{y_4+z}{2}\right)\right)\\
      & \leq |u|\, |\tau(y_4 \! - \! y_2)\tau(z \! - \! z_2)\eta(y_3-z)|^2 \\
      &  \ \   \ \  \times g\! \left( \mathcal{N}_{\chi_{\ell_I}}\left(\frac{y_3+z}{2}\right)\right) a_{z_1}^*a_{y_1}^* a_{x_1}^* a_{x_1} a_{y_1}a_{z_1} g\! \left( \mathcal{N}_{\chi_{\ell_I}}\left(\frac{y_3+z}{2}\right)\right)\\
      &   +|u|\, | \tau(y_3 \! - \! y_1)\tau(z \! - \! z_1)\eta(y_4-z)|^2 \\
      & \ \   \ \  \times g\! \left( \mathcal{N}_{\chi_{\ell_I}}\left(\frac{y_4+z}{2}\right)\right)a_{z_2}^*a_{y_2}^* a_{x_2}^* a_{x_2} a_{y_2}a_{z_2}g\! \left( \mathcal{N}_{\chi_{\ell_I}}\left(\frac{y_4+z}{2}\right)\right),
    \end{align*}
    and use the fact that $|g|\leq 1$
    \begin{align*}
 \nonumber
       & \ \ \ \ g\! \left( \mathcal{N}_{\chi_{\ell_I}}\left(\frac{y_4+z}{2}\right)\right)a_{z_2}^*a_{y_2}^* a_{x_2}^* a_{x_2} a_{y_2}a_{z_2}g\! \left( \mathcal{N}_{\chi_{\ell_I}}\left(\frac{y_4+z}{2}\right)\right) \\ 
       \nonumber
       &  =a_{z_2}^*a_{y_2}^* a_{x_2}^* g\! \left( \mathcal{N}_{\chi_{\ell_I}}\left(\frac{y_4+z}{2}\right)+\sum_{u\in \{x_2,y_2,z_2\}}\chi_{\ell_I}\left(u-\frac{y_4+z}{2}\right)\right)^2 a_{x_2} a_{y_2}a_{z_2}\\
       & \leq a_{z_2}^*a_{y_2}^* a_{x_2}^*  a_{x_2} a_{y_2}a_{z_2}.
    \end{align*}
    Using furthermore a symmetry between the variables $x_1,y_1,z_1,y_3$ and $x_2,y_2,z_2,y_4$, and the fact that the diameter of the variables $\{x_1,y_1,z_1\}$ is bounded by $5\ell_I$, we obtain
    \begin{align*}
     &   \left|\left\langle Q^{\textrm{(Ia)}}_{g,W,\beta_1,\beta_2} \right\rangle_{\Gamma_s}\right|  \leq \int_{G} \mathrm{d}x\mathrm{d}y\mathrm{d}z\mathrm{d}x_1\mathrm{d}y_1\mathrm{d}z_1\mathrm{d}x_2\mathrm{d}y_2\mathrm{d}z_2 \mathrm{d}y_3\mathrm{d}y_4 \left|W(x-y)\eta(y_3-z)^2\right|\\
       & \ \ \ \ \  \times 
       \left| \beta_1(x-x_1)\beta_1(x-x_2) \beta_2(y-y_3)\beta_2(y-y_4) 
       \tau(y_4-y_2)^2\tau(z-z_2)^2\right|\\
       & \ \ \ \ \  \times \left\langle  a_{z_1}^*a_{y_1}^* a_{x_1}^* a_{x_1} a_{y_1}a_{z_1}\right\rangle_{\Gamma_s} ,
    \end{align*}
where $G$ is the set of points such that $|x_1-y_1|,|x_1-z_1|,|y_1-z_1|\leq 5\ell_I$, and hence
    \begin{align*}
        \left|\left\langle Q^{\textrm{(Ia)}}_{g,W,\beta_1,\beta_2} \right\rangle_{\Gamma_s}\right|  \leq C^{\textrm{(Ia)}}_{W,\beta_1,\beta_2} \int_{|w_i-w_j|\leq 5 \ell_I}\mathrm{d}w_1 \mathrm{d}w_2 \mathrm{d}w_3 \left\langle a_{w_3}^* a_{w_2}^* a_{w_1}^* a_{w_1} a_{w_2} a_{w_3}  \right\rangle_{\Gamma_s}
    \end{align*}
    with the factor $C^{\textrm{(Ia)}}_{W,\beta_1,\beta_2}\in (0,\infty)$ defined as
    \begin{align*}
        C^{\textrm{(Ia)}}_{W,\beta_1,\beta_2}: & =\sup_{x_1,y_1,z_1}\int \mathrm{d}x\mathrm{d}y\mathrm{d}z\mathrm{d}x_2\mathrm{d}y_2\mathrm{d}z_2 \mathrm{d}y_3\mathrm{d}y_4 \left|W(x-y)\eta(y_3-z)^2\beta_1(x-x_1)\beta_1(x-x_2)\right|\\
       &  \ \  \ \  \ \  \ \  \ \  \times   \left|\beta_2(y-y_3)\beta_2(y-y_4)\tau(y_4-y_2)^2\tau(z-z_2)^2\right|.
    \end{align*}
    Using the elementary bounds
    \begin{align}
    \label{Eq:elementary_norm_bounds}
  \|\tau\|^2_2\leq C\ell_{c}^{-3}, \ \  \|\eta\|^2_2\leq C\ell_c, \ \ \|W\|_1\leq C, \ \ \|\beta_i\|_1\leq C,
    \end{align}
     yields for a suitable constant $C>0$
    \begin{align*}
        0  \leq C^{\textrm{(Ia)}}_{W,\beta_1,\beta_2} & = \|\tau\|_2^4 \|\eta\|_2^2 \|W\|_1 \|\beta_1\|_1^2 \|\beta_2\|_1^2\leq \frac{C}{\ell_c^{5}}.
    \end{align*}
    Using Lemma \ref{Lem:ad_hock_particle_control}, and proceeding similarly for $Q^{\textrm{(Ib)}}_{W,\beta_1,\beta_2}$ concludes the proof of \eqref{Eq:aux_Q_Iab} for (Ia) and (Ib).

    Regarding $Q^{\textrm{(IIa)}}_{g,W,\beta_1,\beta_2}$, we estimate with $u:=W(x-y) \beta_1(x - x_1) \beta_1(x - x_2) $
    \begin{align*}
      & \ \ 2u\, (\tau*\beta_2)(y - y_1) (\tau * \beta_2)(y-y_2) \tau(z - z_1) \tau(z - z_2) \eta(y_1-z_1)\eta(y_2-z_2)\\
      &\ \ \ \ \ \ \ \  \times g\! \left( \mathcal{N}_{\chi_{\ell_I}}\left(\frac{y_1+z_1}{2}\right)\right)a_{z_1}^*a_{y_1}^* a_{x_1}^* a_{x_2} a_{y_2}a_{z_2}g\! \left( \mathcal{N}_{\chi_{\ell_I}}\left(\frac{y_2+z_2}{2}\right)\right)\\
         & \leq |u|\, |\tau(z - z_1)(\tau * \beta_2)(y-y_2)\eta(y_2-z_2)|^2 a_{z_1}^*a_{y_1}^* a_{x_1}^* a_{x_1} a_{y_1}a_{z_1}\\
         & + |u|\, |\tau(z - z_2)(\tau*\beta_2)(y - y_1) \eta(y_1-z_1)|^2a_{z_2}^*a_{y_2}^* a_{x_2}^* a_{x_2} a_{y_2}a_{z_2},
    \end{align*}
    leading, similar to our analysis of $Q^{\textrm{(Ia)}}_{g,W,\beta_1,\beta_2}$, to the bound
\begin{align*}
        \left|\left\langle Q^{\textrm{(IIa)}}_{g,W,\beta_1,\beta_2} \right\rangle_{\Gamma_s}\right|  \leq C^{\textrm{(IIa)}}_{W,\beta_1,\beta_2} \int_{|w_i-w_j|\leq 5 \ell_I}\mathrm{d}w_1 \mathrm{d}w_2 \mathrm{d}w_3 \left\langle a_{w_3}^* a_{w_2}^* a_{w_1}^* a_{w_1} a_{w_2} a_{w_3}  \right\rangle_{\Gamma_s},
    \end{align*}
    with the factor $C^{\textrm{(IIa)}}_{W,\beta_1,\beta_2}\in (0,\infty)$ defined as
    \begin{align*}
        C^{\textrm{(IIa)}}_{W,\beta_1,\beta_2} : & = \sup_{x_1,y_1,z_1}\int \mathrm{d}x \mathrm{d}y \mathrm{d}z  \mathrm{d}x_2 \mathrm{d}y_2 \mathrm{d}z_2 \left| W(x-y) \eta(y_2 - z_2)^2 \beta_1(x - x_1) \beta_1(x - x_2)\right|\\
      & \ \  \ \  \ \  \ \  \ \  \ \  \ \  \times  \left|  (\tau * \beta_2)(y-y_2)^2 \tau(z - z_1)^2 \right|.
    \end{align*}
    We apply again \eqref{Eq:elementary_norm_bounds}, which in particular implies $\|\tau * \beta_2\|_2^2\leq C\ell_c^{-3}$, in order to obtain $0\leq C^{\textrm{(IIa)}}_{W,\beta_1,\beta_2}\leq C \ell_c^{-5}$. Again, by Lemma \ref{Lem:ad_hock_particle_control} and an analogous argument for $Q^{\textrm{(IIb)}}_{g,W,\beta_1,\beta_2}$, we conclude the proof of \eqref{Eq:aux_Q_Iab} in the cases (IIa) and (IIb).
    
    Regarding \eqref{Eq:aux_Q_Iab} in the final case (III) with $\xi_1,\xi_2\neq \delta$, we use the Cauchy-Schwarz estimate with $u:=W(x-y) \zeta_1(x_1-x_3) \zeta_1(x_2-x_4)\zeta_2(y_1-y_3)\zeta_2(y_2-y_4)$
    \begin{align*}
         & u \, \eta(x_1-y_1)\eta(x_2-y_2)\xi_1(x-x_1)\xi_1(x-x_2) \xi_2(y-y_1)\xi_2(y-y_2) \\
         & \ \ \times g\! \left( \mathcal{N}_{\chi_{\ell_I}}\left(\frac{y_1+x_1}{2}\right)\right) a_{y_3}^* a_{x_3}^* a_{x_4} a_{y_4}g\! \left( \mathcal{N}_{\chi_{\ell_I}}\left(\frac{y_2+x_2}{2}\right)\right) \\
         & \leq \frac{|u|}{2}\Big(|\eta(x_2-y_2)\xi_1(x-x_2)\xi_2(y-y_1)|^2 a_{y_3}^* a_{x_3}^* a_{x_3} a_{y_3} \\
          &  \ \ +|\eta(x_1-y_1)\xi_1(x-x_1)\xi_2(y-y_2)|^2 a_{y_4}^* a_{x_4}^* a_{x_4} a_{y_4} \Big),
    \end{align*}
    and obtain the bound
    \begin{align*}
        \left|\left\langle Q^{\textrm{(III)}}_{g,W,\xi_1,\xi_2,\zeta_1,\zeta_2} \right\rangle_{\Gamma_s}\right|  \leq C^{\textrm{(III)}}_{W,\xi_1,\xi_2,\zeta_1,\zeta_2} \int_{|w_1-w_2|\leq 3 \ell_I}\mathrm{d}w_1 \mathrm{d}w_2  \left\langle  a_{w_2}^* a_{w_1}^* a_{w_1} a_{w_2}   \right\rangle_{\Gamma_s},
    \end{align*}
    with the factor $C^{\textrm{(III)}}_{W,\xi_1,\xi_2,\zeta_1,\zeta_2}\in (0,\infty)$ defined as
    \begin{align*}
        C^{\textrm{(III)}}_{W,\xi_1,\xi_2,\zeta_1,\zeta_2} : & = \sup_{x_3,y_3}\int \mathrm{d}x \mathrm{d}y \mathrm{d}x_1 \mathrm{d}y_1\mathrm{d} x_2 \mathrm{d}y_2  \mathrm{d}x_4 \mathrm{d}y_4 \left|W(x-y)  \xi_1(x-x_2)^2\xi_2(y-y_1)^2\right|\\
       & \ \  \ \  \ \  \ \  \ \  \times \left|\eta(x_2-y_2)^2\zeta_1(x_1-x_3)\zeta_1(x_2-x_4)\zeta_2(y_1-y_3)\zeta_2(y_2-y_4)\right|.
    \end{align*}
Using again \eqref{Eq:elementary_norm_bounds}, we obtain $\|\xi_i\|_2^2\leq C\ell_c^{-3}$ and $\|\zeta_i\|_1\leq C$, and hence
\begin{align*}
    0\leq C^{\textrm{(III)}}_{W,\xi_1,\xi_2,\zeta_1,\zeta_2}=\|\xi_1\|_2^2 \|\xi_2\|_2^2 \|W\|_1 \|\eta\|_2^2\|\zeta_1\|_1^2 \|\zeta_2\|_1^2\leq\frac{ C}{\ell_c^{5}}.
\end{align*}

Regarding \eqref{Eq:aux_Q_Iab_special}, let $g=1-\Theta(\rho^\delta \cdot )$ and let us observe that $g(m)^2\leq C_\alpha \rho^{\alpha \delta} m^\alpha$ for any $\alpha\in \mathbb N$. We will focus on the case (III) with $\zeta_1,\zeta_2\neq \delta$ and $\xi_1=\xi_2=\delta$ here, the other cases can be treated analogously, and we observe that the diameter of the set $\{x,y,x_4\}$ is bounded by $2\ell_I$, at least for configurations that are in the support of the integral in the definition of $Q^{\textrm{(III)}}_{g,W,\xi_1,\xi_2,\zeta_1,\zeta_2}=Q^{\textrm{(III)}}_{g,W,\delta,\delta,\tau,\tau}$. We will employ for $u:=W\eta^2(x-y) \zeta_1(x-x_3)\zeta_1(x-x_4)$ the estimate
\begin{align*}
  &  u\, \zeta_2(y-y_3)\zeta_2(y-y_4) g\! \left( \mathcal{N}_{\chi_{\ell_I}}\left(\frac{y+x}{2}\right)\right) a_{y_3}^* a_{x_3}^* a_{x_4}a_{y_4}g\! \left( \mathcal{N}_{\chi_{\ell_I}}\left(\frac{y+x}{2}\right)\right)\\
    &\leq \frac{|u|}{2}|\zeta_2(y-y_3)|^2 g\! \left( \mathcal{N}_{\chi_{\ell_I}}\left(\frac{y+x}{2}\right)\right) a_{y_4}^* a_{x_4}^* a_{x_4}a_{y_4}g\! \left( \mathcal{N}_{\chi_{\ell_I}}\left(\frac{y+x}{2}\right)\right)\\
    & + \frac{|u|}{2}|\zeta_2(y-y_4)|^2g\! \left( \mathcal{N}_{\chi_{\ell_I}}\left(\frac{y+x}{2}\right)\right) a_{y_3}^* a_{x_3}^* a_{x_3}a_{y_3}g\! \left( \mathcal{N}_{\chi_{\ell_I}}\left(\frac{y+x}{2}\right)\right),
\end{align*}
and note the bound
\begin{align*}
   &  \ \ \ \  \ g\! \left( \mathcal{N}_{\chi_{\ell_I}}\left(\frac{y+x}{2}\right)\right) a_{y_4}^* a_{x_4}^* a_{x_4}a_{y_4}g\! \left( \mathcal{N}_{\chi_{\ell_I}}\left(\frac{y+x}{2}\right)\right)\\
   & =a_{y_4}^* a_{x_4}^*g\! \left( \mathcal{N}_{\chi_{\ell_I}}\left(\frac{y+x}{2}\right)+\sum_{u\in \{x_4,y_4\}}\chi_{\ell_I}\left(u-\frac{y+x}{2}\right)\right)^2 a_{x_4}a_{y_4}\\
   & \leq C_\alpha \rho^{\alpha \delta}a_{y_4}^* a_{x_4}^* \left( \mathcal{N}_{\chi_{\ell_I}}\left(\frac{y+x}{2}\right)+\sum_{u\in \{x_4,y_4\}}\chi_{\ell_I}\left(u-\frac{y+x}{2}\right)\right)^{\alpha} a_{x_4}a_{y_4}\\
   & \leq 2^\alpha C_\alpha \rho^{\alpha \delta}a_{y_4}^* a_{x_4}^* \left( \mathcal{N}_{2\ell_I}\left(\frac{y+x}{2}\right)+1\right)^{\alpha} a_{x_4}a_{y_4}\\
   & \leq 2^\alpha C_\alpha \rho^{\alpha \delta}a_{y_4}^* a_{x_4}^* \left( \mathcal{N}_{4\ell_I}\left(x_4\right)+1\right)^{\alpha} a_{x_4}a_{y_4},
\end{align*}
where we have used in the final estimate the fact that $\left|x_4-\frac{y+x}{2}\right|\leq 2\ell_I$, and in particular $|w-x_4|\leq 4\ell_I$ for all $w$ with $|w-\frac{y+x}{2}|\leq 2\ell_I$. Proceeding as previously and using that $|x_4-y_4|\leq 3\ell_I$ on the support of the integral in the definition of $Q^{\textrm{(III)}}_{g,W,\xi_1,\xi_2,\zeta_1,\zeta_2}$
\begin{align*}
 &  \left|\left\langle Q^{\textrm{(III)}}_{g,W,\xi_1,\xi_2,\zeta_1,\zeta_2} \right\rangle_{\Gamma_s}\right|  \leq  2^\alpha C_\alpha\rho^{\alpha \delta}\int_{|x_4-y_4|\leq 3\ell_I} dxdydx_3dy_3dx_4dy_4 |W\eta^2(x-y) |\\
   & \ \ \ \ \times  |\zeta_1(x-x_3)\zeta_1(x-x_4)\zeta_2(y-y_3)^2|\langle a_{y_4}^* a_{x_4}^* \left( \mathcal{N}_{4\ell_I}\left(x_4\right)+1\right)^{\alpha} a_{x_4}a_{y_4}\rangle_{\Gamma_s} \\
   & = 2^\alpha C_\alpha\rho^{\alpha \delta}\|W\eta^2\|_1 \|\zeta_1\|_1^2 \|\zeta_2\|_2^2 \int_{|x_4-y_4|\leq 3\ell_I} dx_4dy_4 \langle a_{y_4}^* a_{x_4}^* \left( \mathcal{N}_{4\ell_I}\left(x_4\right)+1\right)^{\alpha} a_{x_4}a_{y_4}\rangle_{\Gamma_s},
\end{align*}
which concludes the proof together with Lemma \ref{Lem:ad_hock_particle_control} and the fact that $\|\zeta_i\|_2^2\leq C\ell_c^{-3}$, $\|\zeta_i\|_1\leq C$ and $\|W\eta^2\|_1\leq \|W\|_1\leq C$.
\end{proof}

Equipped with the estimates in Lemma \ref{Lem:Aux_potential}, we are now in a position to compute the interaction energy of our correlated state $\Gamma_1$ and  verify Lemma \ref{Lem:potential_expansion}.

\begin{proof}[Proof of \cref{Lem:potential_expansion}]
We recall from \eqref{Eq:descriptive_part_Duhamel} and below the expansion
\begin{align*}
    \langle \mathcal{V} \rangle_{\Gamma_r}= \langle \mathcal{V} \rangle_{\Gamma_0}+2\sum_{i=1}^4\int_0^r \mathrm{Re}\langle \mathcal{V}_i\rangle_{\Gamma_u}\mathrm{d}u,
\end{align*}
and denote by $\widetilde{\mathcal{V}}_1$ a version of $\mathcal{V}_1$, in which we substitute the operator $\Theta\left(\dots \right)$ by the identity, i.e.
\begin{align*}
    \widetilde{\mathcal{V}}_1 := -\frac{1}{2} \int dxdydsdt \,     V\eta (x-y) \tau (x-s) \tau (y-t) a_x^* a_y^* a_s a_t,
\end{align*}
With the abbreviation $\theta:=1-\Theta(\rho^\delta \cdot )$ we can estimate
\begin{align}
\nonumber
  &  \mathrm{Re}\left(\mathcal{V}_1-\widetilde{\mathcal{V}}_1\right)  =\frac{1}{2}\mathrm{Re} \int dxdydsdt \,     V\eta (x-y) \tau (x-s) \tau (y-t) a_x^* a_y^* a_s a_t \theta\left(\cN_{\chi_{\ell_I}}(\frac{x+y}{2})\right)\\
   \nonumber
    & \ \ \leq \frac{\epsilon}{4} \int dxdy \,     V (x-y)  a_x^* a_y^*a_y a_x+\frac{1}{2\epsilon} \int dxdydsdt ds' dt' \,     V\eta^2 (x-y)\\
    \nonumber
    &\ \ \ \ \times \tau (x-s) \tau (y-t)\tau(x-s')\tau(y-t') \theta\left(\cN_{\chi_{\ell_I}}(\frac{x+y}{2})\right)a_{t'}^* a_{s'}^* a_s a_t \theta\left(\cN_{\chi_{\ell_I}}(\frac{x+y}{2})\right)\\
    \label{Eq:est_tilde_V_terms}
    &\ \ = \frac{\epsilon}{2}\mathcal{V}+\frac{1}{2\epsilon} Q^{\textrm{(III)}}_{\theta,V,\delta,\delta,\tau,\tau},
\end{align}
and obtain in analogy to \eqref{Eq:in_text_V_4}, using \eqref{Eq:aux_Q_Iab_special} in the case (III) and an optimal choice of $\epsilon>0$, the bound
\begin{align}
\label{Eq:potential_diff_cut_off}
   \mathrm{Re} \langle  \mathcal{V}_1-\widetilde{\mathcal{V}}_1 \rangle_{\Gamma_u}\leq  \left\langle Q^{\textrm{(III)}}_{\theta,V,\delta,\delta,\tau,\tau} \right\rangle_{\Gamma_u}^{1/2} \langle \mathcal{V} \rangle_{\Gamma_u}^{1/2}\lesssim L^{3/2}\rho^{\alpha/2}\langle \mathcal{V} \rangle_{\Gamma_u}^{1/2}.
\end{align}
In combination with \eqref{Eq:in_text_V_2}, \eqref{Eq:in_text_V_3} and \eqref{Eq:in_text_V_4}, this implies for $0\leq r\leq 1$ and $\alpha\in \mathbb N$, and a suitable $C>0$
\begin{align}
\label{Eq:expansion}
    \langle \mathcal{V} \rangle_{\Gamma_r} \leq  \langle \mathcal{V} \rangle_{\Gamma_0}+2\int_0^r \mathrm{Re}\langle \widetilde{\mathcal{V}}_1 \rangle_{\Gamma_u}du+CL^{3/2}\left(\sqrt{\rho \kappa}+\rho^{\alpha/2}\right)\int_0^r\langle \mathcal{V} \rangle_{\Gamma_u}^{1/2}du.
\end{align}
We recall here that we defined $\kappa= \ell_c^{-5}$.
In the next step, we analyze the contribution $\langle \widetilde{\mathcal{V}}_1 \rangle_{\Gamma_t}$ by expanding it again
\begin{align}
\label{Eq:pot_term_similar_to_kin}
    \langle \widetilde{\mathcal{V}}_1 \rangle_{\Gamma_u}=\langle \widetilde{\mathcal{V}}_1 \rangle_{\Gamma_0}+\int_0^u \left(\langle [\widetilde{\mathcal{V}}_1,D] \rangle_{\Gamma_v}+\langle [\widetilde{\mathcal{V}}_1,-D^*] \rangle_{\Gamma_v}\right) dv.
\end{align}
We first analyze the term $[\widetilde{\mathcal{V}}_1,-D^*]$ and compute
\begin{align*}
  [\widetilde{\mathcal{V}}_1,-D^*]  & =\frac{1}{2} \int dxdydsdtds'dt' \,   \Theta\left(\rho^\delta\cN_{\chi_{\ell_I}}(\frac{x+y}{2})\right)  V\eta^2 (x-y)\\
  & \times \tau (x-s) \tau (y-t) \tau (x-s') \tau (y-t') a_{t'}^* a_{s'}^* a_s a_t\\
    & + \int dxdydzdsdtds'dt' \,   \Theta\left(\rho^\delta\cN_{\chi_{\ell_I}}(\frac{z+y}{2})\right)  V\eta(x-y)\eta (z-y)\\
    & \times \tau (x-s) \tau (y-t) \tau (z-s') \tau (y-t') a_{t'}^* a_{s'}^* a_x^* a_z a_s a_t\\
    & -\frac{1}{2} \int dxdydsdt ds' dt' \,     V\eta (x-y)\eta(s'-t') \tau (x-s) \tau (y-t)\tau (s'-s) \tau (t'-t)\\
    & \times a_x^* a_y^* a_{s'} a_{t'} \ \Theta\left(\rho^\delta\cN_{\chi_{\ell_I}}(\frac{s'+t'}{2})\right)\\
    & - \int dxdydzdsdt ds' dt' \,     V\eta (x-y)\eta(s'-t') \tau (x-s) \tau (y-t)\tau (s'-z) \tau (t'-t)\\
    & \times a_x^* a_y^* a_z^* a_s a_{s'} a_{t'} \ \Theta\left(\rho^\delta\cN_{\chi_{\ell_I}}(\frac{s'+t'}{2})\right) \\
    &+\frac{1}{4}\int dx dy ds dt V\eta(x-y)\tau(x-s)\tau(y-t)a_x^*a_y^*  D_{x,y,s,t} a_s a_t\\
    & =: \mathcal{V}_{1,1}+\mathcal{V}_{1,2}+\mathcal{V}_{1,3}+\mathcal{V}_{1,4}+\mathcal{C}_1,
\end{align*}
with the commutator term $\mathcal{C}_1$ being defined in terms of the operators 
\begin{align}
\label{eq:def_D_subscript}
     D_{x,y,s,t} : & = \int dx'dy'ds'dt' \eta(x'-y')\tau(x'-s')\tau(y'-t') a_{s'}^*a_{t'}^* a_{x'}a_{y'}\\
     \nonumber
     & \times \bigg[\Theta\! \left(\rho^\delta\left(\cN_{\chi_{\ell_I}}(\frac{x'+y'}{2})+\chi_{\ell_I}(x-\frac{x'+y'}{2})+\chi_{\ell_I}(y-\frac{x'+y'}{2})\right)\right)\\
     \nonumber
     & \ \ - \Theta\! \left(\rho^\delta\left(\cN_{\chi_{\ell_I}}(\frac{x'+y'}{2})+\chi_{\ell_I}(s-\frac{x'+y'}{2})+\chi_{\ell_I}(t-\frac{x'+y'}{2})\right)\right)\bigg].
\end{align}
Again we define a modified version of $ \mathcal{V}_{1,1}$ as
\begin{align}
\label{Eq:introduction_V_1_1}
    \widetilde{\mathcal{V}}_{1,1}:=\frac{1}{2} \int dxdydsdtds'dt' \,   V\eta^2 (x-y) \tau (x-s) \tau (y-t) \tau (x-s') \tau (y-t') a_{t'}^* a_{s'}^* a_s a_t,
\end{align}
and, proceeding as in \eqref{Eq:est_tilde_V_terms}, we note for $\alpha\in \mathbb N$ and denoting here $\theta:=\Theta(\rho^\delta \cdot )$ the bounds
\begin{align*}
     \mathrm{Re} \langle  \mathcal{V}_{1,1}-\widetilde{\mathcal{V}}_{1,1} \rangle_{\Gamma_v} & \leq  \left\langle Q^{\textrm{(III)}}_{1-\theta,V,\delta,\delta,\tau,\tau} \right\rangle_{\Gamma_v}^{1/2} \langle \widetilde{\mathcal{V}}_{1,1} \rangle_{\Gamma_v}^{1/2}\lesssim L^{3/2}\rho^{\alpha/2}\langle \widetilde{\mathcal{V}}_{1,1} \rangle_{\Gamma_v}^{1/2},\\
     \frac{1}{2}\mathrm{Re} \langle \mathcal{V}_{1,2}\rangle_{\Gamma_v} & \leq  \left\langle Q^{\textrm{(Ia)}}_{\theta,V,\delta,\delta}+Q^{\textrm{(Ib)}}_{\theta,V,\delta,\delta} \right\rangle_{\Gamma_v}^{1/2} \langle \widetilde{\mathcal{V}}_{1,1} \rangle_{\Gamma_v}^{1/2}\lesssim L^{3/2}\sqrt{\rho \kappa}\langle \widetilde{\mathcal{V}}_{1,1} \rangle_{\Gamma_v}^{1/2},\\
         \mathrm{Re} \langle \mathcal{V}_{1,3}\rangle_{\Gamma_v} &\leq   \left\langle Q^{\textrm{(III)}}_{\theta,V\eta^2,\tau*\tau,\tau*\tau,\delta,\delta} \right\rangle_{\Gamma_v}^{1/2} \langle \mathcal{V} \rangle_{\Gamma_v}^{1/2}\lesssim L^{3/2}\sqrt{\rho \kappa}\langle \mathcal{V} \rangle_{\Gamma_v}^{1/2},\\
   \frac{1}{2} \mathrm{Re} \langle \mathcal{V}_{1,4}\rangle_{\Gamma_v} &\leq   \left\langle Q^{\textrm{(IIa)}}_{\theta,V\eta^2,\tau,\tau}+Q^{\textrm{(IIb)}}_{\theta,V\eta^2,\tau,\tau} \right\rangle_{\Gamma_v}^{1/2} \langle \mathcal{V} \rangle_{\Gamma_v}^{1/2}\lesssim L^{3/2}\sqrt{\rho \kappa}\langle \mathcal{V} \rangle_{\Gamma_v}^{1/2}.
\end{align*}
Concerning the commutator term $\mathcal{C}_1$,we notice that the expression $[\dots ]$ in \eqref{eq:def_D_subscript} vanishes in case $\mathrm{dist}(\{x,y,s,t\},\{x',y'\})> 2\ell_I$, and it vanishes on the spectral subspace
\begin{align}
\label{eq:spectral_subspace_property}
   \rho^\delta \mathcal{N}_{2\ell_I}(\frac{x'+y'}{2})\leq 1/2 < 1-2\rho^\delta
\end{align}
as well. The integral kernels furthermore ensure that the distance between the points in $\{x,y,s,t\}$ is at most $3\ell_I$, and the same goes for $\{x',y',s',t'\}$. As a consequence we can assume that all points in $\{x',y',s',t'\}$ are within a $8\ell_I$ radius of $s$ and we can restrict the integrals in \eqref{eq:def_D_subscript} to the region $B_{8\ell_I}(s)$. Together with the bounds $\|\tau\|_2^2\lesssim \ell_c^{-3}$ and $\int_{B_{8\ell_I}(s)^2}dx'dy' \eta(x'-y')^2\lesssim \frac{\ell_c}{\rho}$, we obtain, following the procedure in Lemma \ref{Lem:Aux_potential},
\begin{align*}
    D_{x,y,s,t}^*D_{x,y,s,t} \lesssim \frac{1}{\rho \ell_c^5} \left(\mathcal{N}_{8\ell_I}(s)+1\right)^4.
\end{align*}
Let $g(z):=\mathbbm{1}(\rho^\delta z\geq 1/2)$. Using $|s-\frac{x'+y'}{2}|\leq 8\ell_I$ and the fact that the term $[\dots]$ in \eqref{eq:def_D_subscript} vanishes on the spectral subspace \eqref{eq:spectral_subspace_property}, we obtain $D_{x,y,s,t}=D_{x,y,s,t}g(\cN_{10\ell_I}(s))$.  Therefore, $ \mathfrak{Re} \,\mathcal{C}_1 $ is bounded for any $\alpha\in \mathbb N$, $\epsilon>0$ and suitable constants $C,C_\alpha$ by
\begin{align}
\nonumber 
   & C\epsilon \mathcal{V}+\frac{C}{\epsilon \rho \ell_c^5}\int dxdydsdt V\eta(x-y)|\tau(x-s)\tau(y-t)| a_s^*a_t^* \left(\mathcal{N}_{8\ell_I}(s)+1\right)^4 g(\cN_{10\ell_I}(s))^2 a_s a_t\\
   \label{eq:first_comm_term_pre}
    & \ \ \ \leq C\epsilon \mathcal{V}+\frac{C_\alpha \rho^{\alpha}}{\epsilon \rho \ell_c^8}\int_{|s-t|\leq 10\ell_I} dsdt \, a_s^*a_t^* \left(\mathcal{N}_{10\ell_I}(s)+1\right)^{4+\alpha} a_s a_t,
\end{align}
where we have used $\|V\eta\|_1\lesssim 1$ and $\|\tau\|_\infty\lesssim \ell_c^{-3}$. Using Lemma \ref{Lem:ad_hock_particle_control}, and optimizing over $\epsilon>0$, we therefore obtain for arbitrary $\alpha\in \mathbb N$ and suitable $C_\alpha$
\begin{align}
\label{eq:first_comm_term}
    \left|\langle \mathcal{C}_1\rangle_{\Gamma_v}\right|\leq C_\alpha L^{3/2}\rho^{\alpha/2}\langle \mathcal{V}\rangle_{\Gamma_v}^{1/2}.
\end{align}
Regarding the term $ [\widetilde{\mathcal{V}}_1,D]$ we note the identity
\begin{align*}
     [\widetilde{\mathcal{V}}_1,D] & = \frac{1}{2} \int dxdyds dtds'dt' \,     V\eta (x-y)\eta(s-t) \tau(x-s)\tau(y-t)\tau (s-s') \tau (t-t')\\
   & \ \ \times a_x^* a_y^* a_{s'} a_{t'} \Theta\left(\rho^\delta\cN_{\chi_{\ell_I}}(\frac{s+t}{2})\right)\\
    & +\int  dxdydz dsdtds'dt' \,     V\eta(x-y)\eta (z-t)\tau(x-s)\tau(y-t)  \tau (z-s') \tau (t-t')\\
    & \ \ \times a_x^* a_y^* a_z^* a_s a_{t'} a_{s'} \Theta\left(\rho^\delta\cN_{\chi_{\ell_I}}(\frac{z+t}{2})\right)\\
    & -\frac{1}{2} \int dxdy ds dt dx'dy' \,     \Theta\left(\rho^\delta\cN_{\chi_{\ell_I}}(\frac{x'+y'}{2})\right)\eta(x'-y')V\eta(x-y) \\
    &  \ \ \times \tau(x-s)\tau(y-t)\tau (x-x') \tau (y-y') a_{y'}^* a_{x'}^*a_s a_t  \\
    & - \int dxdy dz ds dt dy'dz'  \,     \Theta\left(\rho^\delta\cN_{\chi_{\ell_I}}(\frac{z'+y'}{2})\right)\eta(z'-y')V\eta(x-y)\\
    &  \ \ \times \tau(x-s)\tau(y-t) \tau (z-z') \tau (y-y') a_{z'}^* a_{y'}^*   a_{x}^*a_s a_t a_{z}\\
    & - \frac{1}{4}\int dx dy ds dt V\eta(x-y)\tau(x-s)\tau(y-t)a_x^*a_y^*  D_{x,y,s,t}^* a_s a_t\\
    & =: \mathcal{V}_{1,5} + \mathcal{V}_{1,6}+ \mathcal{V}_{1,7}+ \mathcal{V}_{1,8}+\mathcal{C}_2,
\end{align*}
as well as the bounds
\begin{align*}
\mathrm{Re} \langle \mathcal{V}_{1,5}\rangle_{\Gamma_v} &\leq   \left\langle Q^{\textrm{(III)}}_{\theta,V\eta^2,\tau, \tau,\tau,\tau} \right\rangle_{\Gamma_v}^{1/2} \langle \mathcal{V}\rangle_{\Gamma_v}^{1/2}\lesssim L^{3/2}\sqrt{\rho \kappa}\langle  \mathcal{V} \rangle_{\Gamma_v}^{1/2},\\
   \frac{1}{2}\mathrm{Re} \langle \mathcal{V}_{1,6}\rangle_{\Gamma_v} & \leq  \left\langle Q^{\textrm{(Ia)}}_{\theta,V\eta^2,\tau,\tau}+Q^{\textrm{(Ib)}}_{\theta,V\eta^2,\tau,\tau} \right\rangle_{\Gamma_v}^{1/2} \langle \mathcal{V} \rangle_{\Gamma_v}^{1/2}\lesssim L^{3/2}\sqrt{\rho \kappa}\langle \mathcal{V} \rangle_{\Gamma_v}^{1/2},\\
      \mathrm{Re} \langle \mathcal{V}_{1,7}\rangle_{\Gamma_v} &\leq   \left\langle Q^{\textrm{(III)}}_{\theta,V,\tau,\tau,\delta,\delta} \right\rangle_{\Gamma_v}^{1/2} \langle  \widetilde{\mathcal{V}}_{1,1}\rangle_{\Gamma_v}^{1/2}\lesssim L^{3/2}\sqrt{\rho \kappa}\langle  \widetilde{\mathcal{V}}_{1,1} \rangle_{\Gamma_v}^{1/2},\\
   \frac{1}{2} \mathrm{Re} \langle \mathcal{V}_{1,8}\rangle_{\Gamma_v} &\leq   \left\langle Q^{\textrm{(IIa)}}_{\theta,V,\delta,\delta}+Q^{\textrm{(IIb)}}_{\theta,V,\delta,\delta} \right\rangle_{\Gamma_v}^{1/2} \langle  \widetilde{\mathcal{V}}_{1,1} \rangle_{\Gamma_v}^{1/2}\lesssim L^{3/2}\sqrt{\rho \kappa}\langle  \widetilde{\mathcal{V}}_{1,1} \rangle_{\Gamma_v}^{1/2}.
\end{align*}
Moreover, we have $ \left|\langle \mathcal{C}_2\rangle_{\Gamma_v}\right|\leq C_\alpha L^{3/2}\rho^{\alpha/2}\langle \mathcal{V}\rangle_{\Gamma_v}^{1/2}$ in analogy to \eqref{eq:first_comm_term}. In summary, we can estimate $\mathrm{Re}\langle \widetilde{\mathcal{V}}_1 \rangle_{\Gamma_v}$ by
\begin{align}
\label{Eq:expansion_1}
    \mathrm{Re}\langle \widetilde{\mathcal{V}}_1 \rangle_{\Gamma_u}\leq \mathrm{Re}\langle \widetilde{\mathcal{V}}_1 \rangle_{\Gamma_0}+\int_0^u \langle \widetilde{\mathcal{V}}_{1,1} \rangle_{\Gamma_v}dv+CL^{3/2}\left(\sqrt{\rho \kappa}+\rho^{\alpha/2}\right)\int_0^u\left(\langle \mathcal{V} \rangle_{\Gamma_v}^{1/2}+\langle \widetilde{\mathcal{V}}_{1,1} \rangle_{\Gamma_v}^{1/2}\right)dv.
\end{align}

Finally, we investigate the term $ \langle \widetilde{\mathcal{V}}_{1,1} \rangle_{\Gamma_v}$ and expand
\begin{align}
\label{Eq:expansion_1,1}
     \langle \widetilde{\mathcal{V}}_{1,1} \rangle_{\Gamma_v}= \langle \widetilde{\mathcal{V}}_{1,1}\rangle_{\Gamma_0}+2\int_0^v \mathrm{Re}\langle [\widetilde{\mathcal{V}}_{1,1},D]\rangle_{\Gamma_w}\mathrm{d}w,
\end{align}
with 
\begin{align*}
 &    [\widetilde{\mathcal{V}}_{1,1},D] =-\frac{1}{2} \int dxdydsdtds'dt'ds''dt'' \,     V\eta^2(x-y)\tau(x-s)\tau(y-t)\tau(x-s')\tau(y-t') \\
     & \ \ \times  \eta (s'-t')\tau (s'-s'') \tau (t'-t'') a_s^* a_t^* a_{s''} a_{t''} \Theta\left(\rho^\delta\cN_{\chi_{\ell_I}}(\frac{s'+t'}{2})\right)\\
    &  \ \ -\int dxdy dz dsdtds'dt'ds''dt'' \,     V\eta^2(x-y)\tau(x-s)\tau(y-t)\tau(x-s')\tau(y-t')  \\
    & \ \  \times \eta(z-t')\tau (z-s'') \tau (t'-t'')a_s^* a_t^* a_z^* a_{s'} a_{t''} a_{s''} \Theta\left(\rho^\delta\cN_{\chi_{\ell_I}}(\frac{z+t'}{2})\right)\\
    & \ \  +\frac{1}{2} \int dxdydsdtdx'dy'ds'dt' \,     \Theta\left(\rho^\delta\cN_{\chi_{\ell_I}}(\frac{x'+y'}{2})\right)\eta(x'-y')V\eta^2(x-y)\\
    & \ \ \times  \tau(x-s)\tau(y-t)\tau(x-s')\tau(y-t')\tau (s-x') \tau (t-y') a_{y'}^* a_{x'}^*a_{s'} a_{t'}  \\
    & \ \  + \int dxdy dz dsdtdy'dz'ds'dt' \,     \Theta\left(\rho^\delta\cN_{\chi_{\ell_I}}(\frac{z'+y'}{2})\right)\eta(z'-y')V\eta^2(x-y) \\
    & \ \ \times  \tau(x-s)\tau(y-t)\tau(x-s')\tau(y-t')\tau (z-z') \tau (t-y') a_{z'}^* a_{y'}^*   a_{s}^*a_{s'} a_{t'} a_{z}\\
    & \ \  +\frac{1}{4} \int dxdydsdtds'dt' \,   V\eta^2 (x-y) \tau (x-s) \tau (y-t) \tau (x-s') \tau (y-t') a_{t'}^* a_{s'}^* D^*_{s',t',s,t} a_s a_t\\
    & \ \  =: \mathcal{V}_{1,1,1} + \mathcal{V}_{1,1,2}+ \mathcal{V}_{1,1,3}+ \mathcal{V}_{1,1,4}+\mathcal{C}_3.
\end{align*}
The terms $\mathcal{V}_{1,1,2},\mathcal{V}_{1,1,3}$ and $\mathcal{V}_{1,1,4}$ can be analyzed exactly as the terms $\mathcal{V}_2,\mathcal{V}_3$ and $\mathcal{V}_4$, i.e. we have for $j\in \{2,3,4\}$
\begin{align}
\label{Eq:expansion_1,1_A}
     \mathrm{Re} \langle \mathcal{V}_{1,1,j}\rangle_{\Gamma_w} &\lesssim L^{3/2}\sqrt{\rho \kappa}\langle \widetilde{\mathcal{V}}_{1,1} \rangle_{\Gamma_w}^{1/2},
\end{align}
and we have in analogy to \eqref{eq:first_comm_term_pre} the bound $\left|\langle \mathcal{C}_3\rangle_{\Gamma_v}\right|\leq C_\alpha L^{3}\rho^{\alpha}$. However, in contrast to the term $\mathcal{V}_1$, we obtain the improved estimate for $\mathcal{V}_{1,1,1}$, with $\theta:=\Theta(\rho^\delta \cdot )$,
\begin{align}
\label{Eq:expansion_1,1_B}
     \mathrm{Re} \langle \mathcal{V}_{1,1,1}\rangle_{\Gamma_w} &\leq \left\langle Q^{\textrm{(III)}}_{\theta,V\eta^2,\tau,\tau,\tau,\tau} \right\rangle_{\Gamma_w}^{1/2} \langle \widetilde{\mathcal{V}}_{1,1} \rangle_{\Gamma_w}^{1/2} \lesssim L^{3/2}\sqrt{\rho \kappa}\langle \widetilde{\mathcal{V}}_{1,1} \rangle_{\Gamma_w}^{1/2}.
\end{align}
Combining \eqref{Eq:expansion_1,1} with \eqref{Eq:expansion_1,1_A} and \eqref{Eq:expansion_1,1_B} yields for a suitable constant $C>0$
\begin{align}
\label{Eq:expansion_1_alternative}
     \langle \widetilde{\mathcal{V}}_{1,1} \rangle_{\Gamma_v}\leq  \langle \widetilde{\mathcal{V}}_{1,1} \rangle_{\Gamma_0}+CL^{3/2}\sqrt{\rho \kappa}\int_0^v \langle \widetilde{\mathcal{V}}_{1,1} \rangle_{\Gamma_w}^{1/2}dw +CL^3\rho^\alpha,
\end{align}
and therefore by Gronwall's Lemma (recalling that $\kappa= \ell_c^{-5}$)
\begin{align*}
    0\leq \langle \widetilde{\mathcal{V}}_{1,1} \rangle_{\Gamma_v}\leq e^{C\sqrt{\kappa/\rho}}\left(\langle \widetilde{\mathcal{V}}_{1,1} \rangle_{\Gamma_0}+CL^3 \rho^{3/2} \sqrt{\kappa}\right).
\end{align*}
Representing the operator $\widetilde{\mathcal{V}}_{1,1}$ in momentum space, and using \eqref{eq:bound_V} together with the fact that $|\widehat{\tau}(q)|\leq \|\tau\|_1\leq C$ and $|\widehat{V\eta^2}(r)|\leq \|V\eta^2\|_1\leq \|V\|_1<\infty$, we note that
\begin{align}
\label{Eq:potential_in_momentum}
    \langle \widetilde{\mathcal{V}}_{1,1} \rangle_{\Gamma_0}=\frac{1}{L^3}\sum_{p,q,r}\frac{1}{2}\widehat{V\eta^2}(r)\widehat{\tau}(p)\widehat{\tau}(q)\widehat{\tau}(q+r)\widehat{\tau}(p-r)\langle a_p^* a_q^* a_{q+r}a_{p-r}\rangle_{\Gamma_0}\lesssim L^3 \rho^2.
\end{align}
Hence, we have for a suitable $C>0$
\begin{align*}
   \langle \widetilde{\mathcal{V}}_{1,1} \rangle_{\Gamma_v}\leq \langle \widetilde{\mathcal{V}}_{1,1} \rangle_{\Gamma_0}+CL^3 \rho^{3/2} \sqrt{\kappa},
\end{align*}
and in particular $\langle \widetilde{\mathcal{V}}_{1,1} \rangle_{\Gamma_v}\lesssim \rho^2 L^3$. In combination with \eqref{Eq:expansion} and \eqref{Eq:expansion_1}, and choosing $\alpha$ large enough, we obtain for a suitable constant $C>0$
\begin{align*}
    \langle \mathcal{V} \rangle_{\Gamma_r}\leq \langle \mathcal{V} \rangle_{\Gamma_0}+2r\mathrm{Re}\langle \widetilde{\mathcal{V}}_1 \rangle_{\Gamma_0}+r^2 \langle \widetilde{\mathcal{V}}_{1,1} \rangle_{\Gamma_0}+CL^3\rho^{3/2} \sqrt{\kappa}+CL^{3/2}\sqrt{\rho \kappa}\int_0^r \langle \mathcal{V} \rangle_{\Gamma_u}^{1/2}du.
\end{align*}
Analogously to \eqref{Eq:potential_in_momentum}, we have $\langle \mathcal{V} \rangle_{\Gamma_0},\langle \widetilde{\mathcal{V}}_1 \rangle_{\Gamma_0}\lesssim L^3 \rho^2$, and we obtain by Gronwall's Lemma for suitable constants $C_1,C_2$
\begin{align*}
    \langle \mathcal{V} \rangle_{\Gamma_1} & \leq e^{C_1 \sqrt{\kappa/\rho}}\left(\langle \mathcal{V} \rangle_{\Gamma_0}+2\mathrm{Re}\langle \widetilde{\mathcal{V}}_1 \rangle_{\Gamma_0}+\langle \widetilde{\mathcal{V}}_{1,1} \rangle_{\Gamma_0}+CL^3 \rho^{3/2}\sqrt{\kappa}\right)\\
    & \leq \langle \mathcal{V} \rangle_{\Gamma_0}+2\mathrm{Re}\langle \widetilde{\mathcal{V}}_1 \rangle_{\Gamma_0}+\langle \widetilde{\mathcal{V}}_{1,1} \rangle_{\Gamma_0}+C_2 L^3\rho^{3/2} \sqrt{\kappa}.
\end{align*}
\end{proof}

\subsection{Kinetic energy}
\label{Subsec:Kinetic}
Similar as in the proof of Lemma \ref{Lem:potential_expansion}, we will use the auxiliary Lemma \ref{Lem:Aux_potential} again in order to compute the kinetic energy of the correlated trial state $\Gamma_1$ in our proof of Lemma \ref{Lem:kinetic_expansion} below. Since the kinetic energy $\mathcal{K}$ does not commute with the cut-off operators $\Theta\left(\rho^{\delta}\cN_{\chi_{\ell_I}}(\frac{x+y}{2})\right)$, we have to control additional commutators that have not been present in the proof of Lemma \ref{Lem:potential_expansion}.
\begin{proof}[Proof of Lemma \ref{Lem:kinetic_expansion}]
We first expand for $0\leq r\leq 1$ the term
\begin{align}
\label{Eq:kinetic_I}
    \langle \mathcal{K}\rangle_{\Gamma_t}= \langle \mathcal{K}\rangle_{\Gamma_0}+2\int_0^t \mathrm{Re}\big\langle [\mathcal{K},D]\big\rangle_{\Gamma_r}dr,
\end{align}
and compute explicitly
\begin{align*}
    [\mathcal{K},D]=\mathcal{K}_1+\dots + \mathcal{K}_5,
\end{align*}
where we define $\mathcal{K}_1,\dots ,\mathcal{K}_5$ as
\begin{align*}
    \mathcal{K}_1 : & = \int dxdydsdt\,    \Delta \eta (x-y) \tau (x-s) \tau (y-t)  a_x^* a_y^* a_s a_t\, \Theta\left(\rho^{\delta}\cN_{\chi_{\ell_I}}(\frac{x+y}{2})\right) ,\\
    \mathcal{K}_2 :& = 2\int dxdydsdt\,    \nabla \eta (x-y) \nabla \tau (x-s) \tau (y-t)  a_x^* a_y^* a_s a_t\, \Theta\left(\rho^{\delta}\cN_{\chi_{\ell_I}}(\frac{x+y}{2})\right)\\
    &  = 2\sum_{j=1}^3\int dxdydsdt\,    \frac{1}{\ell_c}\partial_j \eta (x-y) \ell_c \partial_j \tau (x-s) \tau (y-t)  a_x^* a_y^* a_s a_t\, \Theta\left(\rho^{\delta}\cN_{\chi_{\ell_I}}(\frac{x+y}{2})\right), \\
    \mathcal{K}_3 : & = \int dxdydsdt\,   \eta (x-y) \tau (x-s) \tau (y-t)  a_x^* a_y^* a_s a_t\, \Delta_x \Theta\left(\rho^{\delta}\cN_{\chi_{\ell_I}}(\frac{x+y}{2})\right),\\
    \mathcal{K}_4 : & = 2\int dxdydsdt\,   \nabla_x\big(\eta (x-y) \tau (x-s)\big) \tau (y-t)  a_x^* a_y^* a_s a_t\, \nabla_x \Theta\left(\rho^{\delta}\cN_{\chi_{\ell_I}}(\frac{x+y}{2})\right),\\
    \mathcal{K}_5: & = \frac{1}{2}\int dxdydsdt\,     \eta (x-y) \tau (x-s) \tau (y-t)  a_x^* a_y^* a_s a_t \,\left[\Theta\left(\rho^{\delta}\cN_{\chi_{\ell_I}}(\frac{x+y}{2})\right),\mathcal{K}\right].
\end{align*}
Recall the definition of $\mathcal{T}_1$ and $\mathcal{T}_2$ in Lemma \ref{Lem:kinetic_expansion} and let us further define
\begin{align*}
    \mathcal{T}'_{1}: & =2\int dxdydsdtds'dt' \,    (-\eta \Delta \eta) (x-y) \tau (x-s) \tau (y-t) \tau (x-s') \tau (y-t') a_{t'}^* a_{s'}^* a_s a_t,\\
        \mathcal{T}''_{1}: & =\int dxdydsdtds'dt' \,   Vfw (x-y) \tau (x-s) \tau (y-t) \tau (x-s') \tau (y-t') a_{t'}^* a_{s'}^* a_s a_t,\\
     \mathcal{T}'_{2}: & =4\int dxdydsdtds'dt' \,    (-\eta \nabla \eta) (x-y) \nabla \tau (x-s) \tau (y-t) \tau (x-s') \tau (y-t') a_{t'}^* a_{s'}^* a_s a_t.
\end{align*}
Proceeding as in the proof of Lemma \ref{Lem:potential_expansion}, see in particular \eqref{Eq:expansion_1} and \eqref{Eq:expansion_1_alternative}, as well as \eqref{Eq:potential_diff_cut_off}, we find
\begin{align}
\label{Eq:core_estimate_K_2}
     2\mathrm{Re}\langle \mathcal{K}_2\rangle_{\Gamma_r} \leq \langle \mathcal{T}_2 \rangle_{\Gamma_0}+r\mathrm{Re}\langle \mathcal{T}'_{2} \rangle_{\Gamma_0}+ CL^{3/2}\sqrt{\rho \kappa}\int_{0}^r \left(\langle \mathcal{W}\rangle_{\Gamma_v}^{1/2}+\langle \mathcal{W}_{1,1}'\rangle_{\Gamma_v}^{1/2}+\langle \mathcal{W}_{1,1}''\rangle_{\Gamma_v}^{1/2}\right)dv,
\end{align}
where $\mathcal{W}:=\frac{1}{2}\int dx dy W(x-y)a_y^* a_x^* a_x a_y$ is defined analogously to $\mathcal{V}$ with the potential $W:=\frac{1}{\ell_c}|\nabla \eta|$ instead of $V$, and similar to \eqref{Eq:introduction_V_1_1} we have introduced 
\begin{align*}
 \mathcal{W}_{1,1}': & =\frac{1}{2} \! \int \! dxdydsdtds'dt'    W(x-y)  \tau (x-s) \tau (y-t) \tau (x-s') \tau (y-t') a_{t'}^* a_{s'}^* a_s a_t,\\
    \mathcal{W}_{1,1}'': & =\frac{1}{2} \!  \int \! dxdydsdtds'dt'    W(x-y) \ell_c \nabla \tau (x-s) \tau (y-t) \ell_c \nabla \tau (x-s') \tau (y-t') a_{t'}^* a_{s'}^* a_s a_t.
\end{align*}
Following again Lemma \ref{Lem:potential_expansion},  and using the fact that the auxiliary Lemma \ref{Lem:Aux_potential} can be applied for the modified potential $W$ as well, we observe $\langle \mathcal{W}\rangle_{\Gamma_v},\langle \mathcal{W}_{1,1}'\rangle_{\Gamma_v},\langle \mathcal{W}_{1,1}''\rangle_{\Gamma_v}\leq \rho^2 L^3$. Together with the corresponding estimate to \eqref{Eq:core_estimate_K_2} for $\mathcal{K}_1$, we therefore obtain for a suitable $C>0$
\begin{align}
\label{Eq:kinetic_II}
    2\mathrm{Re}\langle \mathcal{K}_1+\mathcal{K}_2\rangle_{\Gamma_r}\leq \langle \mathcal{T}_1+\mathcal{T}_2 \rangle_{\Gamma_0}+ r\langle \mathcal{T}'_{1} \rangle_{\Gamma_0}+r\mathrm{Re}\langle \mathcal{T}'_{2} \rangle_{\Gamma_0}+CL^3\rho^{3/2} \sqrt{\kappa},
\end{align}
see in particular the analysis of the term in \eqref{Eq:pot_term_similar_to_kin}. Writing the operator $\mathcal{T}_2'$ in momentum space and applying \eqref{eq:bound_V}, analogous to the proof of \eqref{Eq:potential_in_momentum}, further yields
\begin{align}
\label{Eq:kinetic_III}
    |\langle \mathcal{T}'_{2} \rangle_{\Gamma_0}|\lesssim L^3\rho^2\|\tau\|_1^3 \|\nabla \tau\|_1 \|\eta \nabla \eta\|_1\lesssim L^3\rho^2 \frac{\log \ell_c}{\ell_c},
\end{align}
and similarly, making use of the identity \eqref{Eq:useful_eta_Delta_eta}, 
\begin{align}
\label{Eq:kinetic_IV}
     |\langle \mathcal{T}'_{1} \rangle_{\Gamma_0}-\langle \mathcal{T}''_{1} \rangle_{\Gamma_0}|\lesssim L^3\rho^2\|\tau\|_1^4 \|2\eta\Delta \eta +Vfw\|_1 \lesssim L^3\rho^2 \frac{1}{\ell_c}.
\end{align}
Next, we focus on controlling $\mathcal{K}_5$ and compute
\begin{align}
\nonumber 
   & \left[\Theta\left(\rho^{\delta}\cN_{\chi_{\ell_I}}(z)\right),\mathcal{K}\right]=\rho^{\delta}\sum_{j}\left\{\nabla_{x_j},\Theta'\left(\rho^{\delta}\cN_{\chi_{\ell_I}}(z)\right)\nabla\chi_{\ell_I}(x_j-z)\right\}\\
   \nonumber 
   & \ \ =\rho^{\delta}\sum_{j}\left(\Theta'\left(\rho^{\delta}\cN_{\chi_{\ell_I}}(z)\right)\Delta\chi_{\ell_I}(x_j-z)+\rho^{\delta}\Theta''\left(\rho^{\delta}\cN_{\chi_{\ell_I}}(z)\right)|\nabla\chi_{\ell_I}(x_j-z)|^2\right) \\
   \nonumber
   & \ \ \ \ \ \ + 2\rho^{\delta}\sum_{j}\Theta'\left(\rho^{\delta}\cN_{\chi_{\ell_I}}(z)\right)\nabla\chi_{\ell_I}(x_j-z)\nabla_{x_j}\\
   \nonumber
   & \ \ = \rho^{\delta}\Theta'\left(\rho^{\delta}\cN_{\chi_{\ell_I}}(z)\right)\mathcal{N}_{\Delta \chi_{\ell_I}}(z)+\rho^{2\delta}\Theta''\left(\rho^{\delta}\cN_{\chi_{\ell_I}}(z)\right)\mathcal{N}_{|\nabla  \chi_{\ell_I}|^2 }(z)\\
   \label{Eq:T_5_three_split}
   & \ \ \ \ \ \ +2\rho^{\delta}\sum_{j}\Theta'\left(\rho^{\delta}\cN_{\chi_{\ell_I}}(z)\right)\nabla\chi_{\ell_I}(x_j-z)\nabla_{x_j}.
\end{align}
According to the three terms appearing in \eqref{Eq:T_5_three_split} we decompose $\mathcal{K}_5=\mathcal{K}_{5,1}+\mathcal{K}_{5,2}+\mathcal{K}_{5,3}$. We first analyze the term
\begin{align*}
   \mathcal{K}_{5,1}   & =\frac{\rho^{\delta}}{2}\int dxdydsdt\,     \eta (x-y) \tau (x-s) \tau (y-t)  a_x^* a_y^* a_s a_t \\
   & \ \ \ \ \times \Theta'\left(\rho^{\delta}\cN_{\chi_{\ell_I}}(\frac{x+y}{2})\right)\mathcal{N}_{\Delta \chi_{\ell_I}}(\frac{x+y}{2}) ,
\end{align*}
and estimate for $\epsilon>0$, using the fact that $\|\eta\|_\infty\leq 1$,
\begin{align*}
  &  \mathrm{Re}\ \mathcal{K}_{5,1}    \leq \epsilon  \rho^{2\delta}\int_{|x-y|\leq \ell_I} dxdydsdt\,   \abs{\tau (x-s) \tau (y-t)}  a_x^* a_y^* a_x a_y \\
  &+\epsilon^{-1} \int_{|s-t|\leq 4\ell_I} dxdydsdt \abs{ \tau (x-s) \tau (y-t)} \\
  & \ \ \times \Theta'\left(\rho^{\delta}\cN_{\chi_{\ell_I}}(\frac{x+y}{2})\right)\mathcal{N}_{\Delta \chi_{\ell_I}}(\frac{x+y}{2})a_t^* a_s^* a_s a_t \Theta'\left(\rho^{\delta}\cN_{\chi_{\ell_I}}(\frac{x+y}{2})\right)\mathcal{N}_{\Delta \chi_{\ell_I}}(\frac{x+y}{2}).
\end{align*}
Making use of the fact that $a_s a_t \Theta'\left(\rho^{\delta}\cN_{\chi_{\ell_I}}(z)\right)\mathcal{N}_{\Delta \chi_{\ell_I}}(z)$ is identical to
\begin{align*}
   \Theta'\left(\rho^{\delta}\left(\cN_{\chi_{\ell_I}}(z) \! + \! \chi_{\ell_I}(s-z) \! + \! \chi_{\ell_I}(t-z)\right)\right)\left(\mathcal{N}_{\Delta \chi_{\ell_I}}(z)  \! + \! \Delta\chi_{\ell_I}(s-z) \! + \! \Delta\chi_{\ell_I}(t-z)\right)a_s a_t,
\end{align*}
as well as the fact that $\mathcal{N}_{\chi_{\ell_I}}(z),\mathcal{N}_{\Delta \chi_{\ell_I}}(z)\leq C\mathcal{N}_{2\ell_I}(z)\leq C\mathcal{N}_{4\ell_I}(s)$, in case $|z-s|\leq 2\ell_I$, and that $|\Theta'(q)|\leq C_m q^m$ for any $m\in \mathbb N$, yields 
\begin{align*}
   & \Theta'\left(\rho^{\delta}\left(\cN_{\chi_{\ell_I}}(z)+\chi_{\ell_I}(s-z)+\chi_{\ell_I}(t-z)\right)\right)^2\left(\mathcal{N}_{\Delta \chi_{\ell_I}}(z) +\Delta\chi_{\ell_I}(s-z)+\Delta\chi_{\ell_I}(t-z)\right)^2\\
    & \ \ \lesssim \rho^{2m\delta }\left(\cN_{\chi_{\ell_I}}(z)+\chi_{\ell_I}(s-z)+\chi_{\ell_I}(t-z)\right)^{2m}\left(\mathcal{N}_{\Delta \chi_{\ell_I}}(z) +1\right)^2\\
    & \ \ \lesssim \rho^{2m\delta }\left(\cN_{2\ell_I}(z)+1\right)^{2m}\left(\mathcal{N}_{ 2\ell_I}(z) +1\right)^2\\
    & \ \ \leq \rho^{2m\delta }\left(\cN_{4\ell_I}(s)+1\right)^{2m+2}.
\end{align*}
where we have used that $\chi_{\ell_I}$ is a bounded function and $\|\Delta \chi_{\ell_I}\|_\infty\lesssim \ell_I^{-2}\lesssim 1$.
As a consequence, utilizing $\|\tau\|_1\lesssim 1$, we have for suitable constants $C_m>0$
\begin{align*}
     &  \mathrm{Re}\ \mathcal{K}_{5,1}    \leq \epsilon  \rho^{2\delta}\int_{|x-y|\leq \ell_I} dxdydsdt\,   |\tau (x-s) \tau (y-t)|  a_x^* a_y^* a_x a_y  \\
    &   +\epsilon^{-1} C_m \rho^{2m\delta }\int_{|s-t|\leq 4\ell_I} dxdydsdt |\tau (x-s) \tau (y-t)|a_t^* a_s^* \left(\mathcal{N}_{4\ell_I}(s)+1\right)^{2m+2} a_s a_t \\
    & \leq C \epsilon  \rho^{2\delta} \int_{|x-y|\leq \ell_I} dxdy \, a_x^* a_y^* a_x a_y + \epsilon^{-1} C_m  \rho^{2m\delta }\int_{|s-t|\leq 4\ell_I} dsdt \, a_t^* a_s^* \left(\mathcal{N}_{4\ell_I}(s)+1\right)^{2m+2} a_s a_t,
\end{align*}
Hence, we obtain by Lemma \ref{Lem:ad_hock_particle_control} for an optimal $\epsilon>0$
\begin{align*}
    \mathrm{Re}\langle \mathcal{K}_{5,1} \rangle\lesssim \epsilon \rho^{1+2\delta}L^3+\epsilon^{-1}\rho^{1+2m\delta}L^3\lesssim \rho^{1+(m+1)\delta}L^3.
\end{align*}
In the following we choose $m$ large enough such that $\rho^{1+(m+1)\delta}\leq \rho^{3/2}\sqrt{\kappa}$, i.e.
\begin{align}\label{Eq:kinetic_V}
    \mathrm{Re}\langle \mathcal{K}_{5,1} \rangle\leq C\rho^{3/2}\sqrt{\kappa}L^3 .
\end{align}
Since $\nabla_x \Theta\left(\rho^{\delta}\cN_{\chi_{\ell_I}}(\frac{x+y}{2})\right)=\frac{\rho^\delta}{2} \Theta'\left(\rho^{\delta}\cN_{\chi_{\ell_I}}(\frac{x+y}{2})\right)\cN_{\nabla \chi_{ \ell_I}}(\frac{x+y}{2})$, it is clear that $\mathcal{K}_4$ is of the same structure as $\mathcal{K}_{5,1}$, and the same goes for $\mathcal{K}_3$ and $\mathcal{K}_{5,2}$.
Hence, we can proceed analogously and obtain
\begin{align}
\label{Eq:kinetic_VI}
    \mathrm{Re}\langle \mathcal{K}_{3} \rangle,\mathrm{Re}\langle \mathcal{K}_{4} \rangle,\mathrm{Re}\langle \mathcal{K}_{5,2} \rangle\leq C\rho^{3/2}\sqrt{\kappa}L^3.
\end{align}

Finally, we analyze in detail the contribution 
\begin{align*}
   \mathcal{K}_{5,3} & = \rho^{\delta}\sum_{j}\int dxdydsdt\,     \eta (x-y) \tau (x-s) \tau (y-t) \\
   & \ \ \times a_x^* a_y^* a_s a_t\Theta'\left(\rho^{\delta}\cN_{\chi_{\ell_I}}(\frac{x+y}2)\right)\nabla\chi_{\ell_I}(x_j-\frac{x+y}2)\nabla_{x_j}.
\end{align*}
We note that for $m\in \mathbb N$ and a suitable constant $C_m$
\begin{align*}
     \sum_j \Theta'\left(\rho^{\delta}\cN_{\chi_{\ell_I}}(z)\right)^2 |\nabla\chi_{\ell_I}(x_j-z)|^2 & =\Theta'\left(\rho^{\delta}\cN_{\chi_{\ell_I}}(z)\right)^2 \mathcal{N}_{|\nabla \chi_{\ell_I}|^2 }(z)\\
    & \leq C_m\rho^{\delta m}\mathcal{N}_{2\ell_I}(z)^{m+1}
\end{align*}
 Defining $f_{x,y}(z):=1$ in case $\nabla \chi_{\ell_I}(z-\frac{x+y}{2})\neq 0$ and $\eta(x-y)\neq 0$, and $f_{x,y}(z):=0$ otherwise, we therefore obtain for $\epsilon>0$ and $x,y\in \Lambda$
\begin{align*}
  &    \mathrm{Re} \sum_{j} \!  \int \! dsdt\,     \eta (x \! - \! y) \tau (x \! - \! s) \tau (y\! - \!t)  a_x^* a_y^* a_s a_t\Theta' \!\left( \! \rho^{\delta}\cN_{\chi_{\ell_I}}(\frac{x+y}2)\! \right) \! \nabla\chi_{\ell_I}(x_j-\frac{x \! + \! y}{2})\nabla_{x_j} \\
 &    \leq \epsilon \sum_j \nabla_{x_j}^* f_{x,y}(x_j) \nabla_{x_j} + \frac{C\rho^{\delta m}}{\epsilon}\int dsdtds'dt'\  |\tau (x-s) \tau (y-t)\tau(x-s')\tau(y-t')|\\
 & \ \ \ \ \ \ \ \  \  \times \eta (x-y)^2 a_x^* a_y^* a_s a_t \mathcal{N}_{2\ell_I}(\frac{x+y}{2})^{m+1}  a_{s'}^*a_{t'}^*a_x a_y .
\end{align*}
Integration in $x,y\in \Lambda$, using $\int \mathrm{d}x\int\mathrm{d}yf_{x,y}(z)\leq C\ell_I^3\ell_c^3$ for all $z\in \Lambda$, therefore yields
\begin{align*}
  &  \ \ \ \ \   \mathrm{Re}\, \mathcal{K}_{5,3}  \leq C\ell_I^3 \ell_c^3 \epsilon \mathcal{K}+\frac{C\rho^{\delta m}}{\epsilon}\int dxdydsdtds'dt' \\ 
   &\times  \eta (x-y)^2 | \tau (x-s) \tau (y-t)\tau(x-s')\tau(y-t')| a_x^* a_y^* a_s a_t \mathcal{N}_{2\ell_I}(\frac{x+y}{2})^{m+1}  a_{s'}^*a_{t'}^*a_x a_y.
\end{align*}
On the support of $\eta(x-y)$ it is clear that $\mathcal{N}_{2\ell_I}(\frac{x+y}{2})\leq \mathcal{N}_{3\ell_I}(x)$, and consequently we obtain for such $x$ and $y$
\begin{align*}
    & \ \ \ \ \ \ \ \ \ \  a_x^* a_y^* a_s a_t \mathcal{N}_{2\ell_I}(\frac{x+y}{2})^{m+1}  a_{s'}^*a_{t'}^*a_x a_y\\
    & \leq  a_x^* a_y^* a_{s}^*a_{t}^* \left(  4+\mathcal{N}_{3\ell_I}(x)  \right)^{m+1}    a_s a_t a_x a_y + a_x^* a_y^* a_{s'}^*a_{t'}^* \left(  4+\mathcal{N}_{3\ell_I}(x)  \right)^{m+1}    a_{s'} a_{t'} a_x a_y\\
    & +\delta(t-t')\left( a_x^* a_y^* a_{s}^* \left(  4+\mathcal{N}_{3\ell_I}(x)  \right)^{m+1}   a_s a_x a_y + a_x^* a_y^* a_{s'}^* \left( 4+\mathcal{N}_{3\ell_I}(x)  \right)^{m+1}  a_{s'} a_x a_y\right)\\
   & +\delta(s-s')\left( a_x^* a_y^* a_{t}^* \left(  4+\mathcal{N}_{3\ell_I}(x)  \right)^{m+1}   a_t a_x a_y + a_x^* a_y^* a_{t'}^* \left( 4+\mathcal{N}_{3\ell_I}(x)  \right)^{m+1}  a_{t'} a_x a_y\right)\\
& +\delta(t-s')\left( a_x^* a_y^* a_{t'}^* \left(  4+\mathcal{N}_{3\ell_I}(x)  \right)^{m+1}   a_{t'} a_x a_y + a_x^* a_y^* a_{s}^* \left( 4+\mathcal{N}_{3\ell_I}(x)  \right)^{m+1}  a_{s} a_x a_y\right)\\
    & +\delta(s-t')\left( a_x^* a_y^* a_{t}^* \left(  4+\mathcal{N}_{3\ell_I}(x)  \right)^{m+1}   a_t a_x a_y + a_x^* a_y^* a_{s'}^* \left( 4+\mathcal{N}_{3\ell_I}(x)  \right)^{m+1}  a_{s'} a_x a_y\right)\\
    & + \left(\delta(s-s')\delta(t-t')+\delta(s-t')\delta(t-s')\right) a_x^* a_y^* \left(  4+\mathcal{N}_{3\ell_I}(x)  \right)^{m+1}   a_x a_y .
\end{align*}
Using Lemma \ref{Lem:ad_hock_particle_control}, together with the fact that the diameter of $\{x,y,t,s,s',t'\}$ is bounded by $3\ell_I$ for any configuration in the support of $\eta (x-y) ^2 |\tau (x-s) \tau (y-t)\tau(x-s')\tau(y-t')|$, and this function is bounded by  $C\ell_c^{-12}$, we obtain for an optimal choice of $\epsilon$
\begin{align*}
    \left|\left\langle \mathcal{K}_{5,3}\right\rangle_{\Gamma_s}\right| & \leq \frac{C}{2}\epsilon \ell_I^3 \ell_c^3\left\langle \mathcal{K}\right\rangle_{\Gamma_s}+\frac{C\rho^{1+m\delta}}{2\epsilon}\ell_c^{-6}L^3=CL^{3/2} \rho^{(1+m\delta)/2}\ell_I^{3/2}\ell_c^{-3/2}\left\langle \mathcal{K}\right\rangle_{\Gamma_s}^{1/2}.
\end{align*}
Choosing $m$ large enough, yields
\begin{align}
\label{Eq:kinetic_VII}
   \left|\left\langle \mathcal{K}_{5,3}\right\rangle_{\Gamma_s}\right|\leq  CL^{3/2} \sqrt{\kappa}\rho^{2/3}\left\langle \mathcal{K}\right\rangle_{\Gamma_s}^{1/2}.
\end{align}

Combining \eqref{Eq:kinetic_I} and \eqref{Eq:kinetic_II}, with the estimates in \eqref{Eq:kinetic_III}, \eqref{Eq:kinetic_IV}, \eqref{Eq:kinetic_V}, \eqref{Eq:kinetic_VI} and \eqref{Eq:kinetic_VII} gives the upper bound
\begin{align*}
    \langle \mathcal{K}\rangle_{\Gamma_r} & \leq \langle \mathcal{K}\rangle_{\Gamma_0}+r\langle \mathcal{T}_1+\mathcal{T}_2 \rangle_{\Gamma_0}+\frac{r^2}{2}\langle \mathcal{T}''_{1} \rangle_{\Gamma_0}+CL^3\rho^{3/2} \sqrt{\kappa}+CL^3 \rho^2 \left(\frac{\log \ell_c}{\ell_c}+\frac{1}{\ell_c}\right)\\
    & \ \ \ \ +CL^{3/2} \rho^{2/3}\sqrt{\kappa}\int_0^r\left\langle \mathcal{K}\right\rangle_{\Gamma_s}^{1/2}ds.
\end{align*}
Applying again \eqref{eq:bound_V}, we observe that $\langle \mathcal{T}_1\rangle_{\Gamma_0},\langle \mathcal{T}_2\rangle_{\Gamma_0},\langle \mathcal{T}''_{1} \rangle_{\Gamma_0}\lesssim L^3\rho^2$, and furthermore $\langle \mathcal{K}\rangle_{\Gamma_0}\leq L^3\rho^{5/3}$, see the comment above \eqref{eq:bound_V}. Using Gronwall's Lemma, we therefore obtain for suitable constants $C_1,C_2>0$ the following upper bound on $ \langle \mathcal{K}\rangle_{\Gamma_1}$
\begin{align*}
& e^{C_1 \rho^{-1/6}\sqrt{\kappa}}\left(\langle \mathcal{K}\rangle_{\Gamma_0}+\langle \mathcal{T}_1+\mathcal{T}_2 \rangle_{\Gamma_0}+\frac{1}{2}\langle \mathcal{T}''_{1} \rangle_{\Gamma_0}+C_1 L^3\rho^{3/2} \sqrt{\kappa}+CL^3 \rho^2 \left(\frac{\log \ell_c}{\ell_c}+\frac{1}{\ell_c}\right)\right)\\
    & \ \  \leq \langle \mathcal{K}\rangle_{\Gamma_0}+\langle \mathcal{T}_1+\mathcal{T}_2 \rangle_{\Gamma_0}+\frac{1}{2}\langle \mathcal{T}''_{1} \rangle_{\Gamma_0}+C_2 L^3\rho^{3/2} \sqrt{\kappa}+CL^3 \rho^2 \left(\frac{\log \ell_c}{\ell_c}+\frac{1}{\ell_c}\right).
\end{align*}
\end{proof}

\section{Computation in the quasi-free state}
\label{Sec:Computation}
\begin{lemma}
\label{lemma:unexpected_small-ness}
Let $\cT_1$ and $\cT_2$ be as defined in \eqref{eq:def_T_1_T_2}. Then
    \begin{align*}
       \big|\langle \cT_1+\cT_2 \rangle_{\Gamma_0}\big|\leq CL^3 \rho^{13/6+(2m+1)\epsilon} .
    \end{align*}
\end{lemma}

\begin{proof}
Using momentum space we write,
\begin{equation*}
\begin{split}
   &\langle \cT_1+\cT_2 \rangle_{\Gamma_0}=\langle \cT_1+\cT_2 \rangle_{W_{N_0} \Gamma_{\mathrm{Bog}} W_{N_0}^*} \\&= \frac{1}{L^3}\sum_{p,q,r\in\Lambda^*} \hat{\eta}_r ( r^2+2 \, p\cdot r) (\hat\tau_{p+r} \hat\tau_{q-r}-\hat\tau_p \hat\tau_q ) \langle a_{p+r}^* a_{q-r}^* a_q a_p\rangle_{W_{N_0} \Gamma_{\mathrm{Bog}} W_{N_0}^*} \\ &=\frac{1}{L^3}\sum_{p,q,r\in\Lambda^*} \hat{\eta}_r ( r^2+2 \, p\cdot r) (\hat\tau_{p+r} \hat\tau_{q-r}-\hat\tau_p \hat\tau_q ) \langle a_{p+r}^* a_{q-r}^* a_q a_p\rangle_{\Gamma_{\mathrm{Bog}}}\\&\hspace{1cm} -\frac{N_0}{L^3}\sum_{r\in\Lambda^*}\hat{\eta}_rr^2(1-\hat{\tau}_r^2)\langle a^*_ra^*_{-r}+a_ra_{-r}\rangle_{\Gamma_{\mathrm{Bog}}} \\&=-\frac{2N_0}{L^3} \sum_{r\in P_{\text{Bog}}}\hat{\eta}_rr^2(1-\hat{\tau}_r^2)\alpha_r+\frac{1}{L^3}\sum_{\substack{p,r\in\Lambda^*}} \hat{\eta}_r ( r^2+2 \, p\cdot r) (\hat\tau_{p+r}^2-\hat\tau_p^2)\alpha_{p+r}\alpha_p
\end{split}
\end{equation*}
where we used that $\hat{\tau}_0=1$ and Wick's rules. The first term in the last line can be bounded as
\begin{equation}
|\frac{2N_0}{L^3} \sum_{r\in P_{\text{Bog}}}\hat{\eta}_rr^2(1-\hat{\tau}_r^2)\alpha_r|\leq CL^3 \rho^{13/6+(2m+1)\epsilon} ,
\end{equation}
having used \eqref{eq:norm_eta_p}, \eqref{eq:tau_p} and \eqref{eq:bound_alpha}.
Similarly, the second term is bounded as
\begin{equation*}
\begin{split}
|\frac{1}{L^3}\sum_{\substack{p,r\in\Lambda^*}}&\hat{\eta}_r ( r^2+2 \, p\cdot r) (\hat\tau_{p+r}^2-\hat\tau_p^2)\alpha_{p+r}\alpha_p|\\&\leq \frac{C\rho^{(2m+1)\epsilon}}{L^3}\|\alpha\|_1^2\sup_{r\in \Lambda^*} \bigl(|r|^2|\hat \eta_r|+ \rho^{1/3-\epsilon}|r||\hat \eta_r|\bigr)\\&\leq CL^3\rho^{7/3+(2m+1)\epsilon}.
\end{split}
\end{equation*}
\end{proof}

\begin{lemma}
\label{lemma:expectation_K,V}
We have
\begin{equation*}
\begin{split}
    & \langle \cV \rangle_{W_{N_0} \Gamma_{\mathrm{Bog}} W_{N_0}^*}\\
			&-\mathrm{Re}\int dxdydsdt    Vw (x-y) \tau (x-s) \tau (y-t) \langle a_x^* a_y^* a_s a_t\rangle_{W_{N_0} \Gamma_{\mathrm{Bog}} W_{N_0}^*}\\
			&+\frac{1}{2} \int dxdydsdtdudv    Vw (x-y) \tau (x-s) \tau (y-t) \tau (x-u) \tau (y-v) \langle a_u^* a_v^* a_s a_t \rangle_{W_{N_0} \Gamma_{\mathrm{Bog}} W_{N_0}^*}\\
	&=\frac{1}{2L^3} \sum_{p,q,r\in\Lambda^*} \widehat{Vf}(r) \langle a_{p+r}^* a_{q-r}^* a_q a_p\rangle_{ W_{N_0} \Gamma_{\mathrm{Bog}} W_{N_0}^*}+\cE
	\end{split}
\end{equation*}
where 
$\pm \cE \leq C\rho^{2+(4m+2)\epsilon}L^{3}$.
\end{lemma}

\begin{proof}
Recalling the expression of $\cV$ and that $w = 1-f$, we find that 
\be
\cE= \frac{1}{2L^3} \sum_{p,q,r\in\Lambda^*} \widehat{Vw}(r) (1-\hat\tau_{q-r} \hat\tau_{p+r}) (1-\hat\tau_p \hat\tau_q) \langle a_{p+r}^* a_{q-r}^* a_q a_p\rangle_{W_{N_0} \Gamma_{\mathrm{Bog}} W_{N_0}^*}.
\ee

We expand the action of the Weyl transformation and obtain
	\begin{equation}
\begin{split}
   &\frac{1}{2L^3} \sum_{p,q,r\in\Lambda^*} \widehat{Vw}(r) (1-\hat\tau_{q-r} \hat\tau_{p+r}) (1-\hat\tau_p \hat\tau_q) \langle a_{p+r}^* a_{q-r}^* a_q a_p\rangle_{ W_{N_0} \Gamma_{\mathrm{Bog}} W_{N_0}^*}\\
   &= \frac{N_0}{L^3} \sum_{r\in\Lambda^*} (\widehat{Vw}(0)+\widehat{Vw}(r)) (1-\hat{\tau}_r)^2 \langle a_{r}^* a_{r}\rangle_{\Gamma_{\mathrm{Bog}}} \\&
   +  \frac{1}{2L^3} \sum_{p,q,r\in\Lambda^*} \widehat{Vw}(r) (1-\hat\tau_{q-r} \hat\tau_{p+r}) (1-\hat\tau_p \hat\tau_q) \langle a_{p+r}^* a_{q-r}^* a_q a_p \rangle_{\Gamma_{\mathrm{Bog}}} \\&= \frac{N_0}{L^3} \sum_{r\in P_\mathrm{Bog}} (\widehat{Vw}(0)+\widehat{Vw}(r)) (1-\hat{\tau}_r)^2\gamma_r+\frac{\widehat{Vw}(0)}{2L^3} \sum_{p,q\in P_\mathrm{Bog}} (1-\hat{\tau}_p\hat{\tau}_q)^2\gamma_p \gamma_q\\&+\frac{1}{2L^3} \sum_{\substack{p,r\in \Lambda^*\\p,p+r\in P_\mathrm{Bog}}} \widehat{Vw}(r)(1-\hat{\tau}_p\hat{\tau}_{p+r})^2\gamma_p \gamma_{p+r} \\
   & +\frac{1}{2L^3} \sum_{\substack{p,r\in \Lambda^*\\p,p+r\in P_\mathrm{Bog}}}\widehat{Vw}(r) (1-\hat{\tau}_p^2) (1-\hat{\tau}_{p+r}^2)\alpha_p \alpha_{p+r},
\end{split}
\end{equation}
having used $\hat{\tau}_0=1$ and \eqref{eq:occupation_pairing}. By Lemma \ref{lemma_alpha_one} and \eqref{eq:tau_p}, we get 
\begin{equation*}
\pm \cE \leq C\rho^{(4m+2)\epsilon}L^{-3}\Big(N_0\|\gamma\|_1+\|\gamma\|_1^2+\|\alpha\|_1^2\Big)\leq C\rho^{2+(4m+2)\epsilon}L^{3}.
\end{equation*}

\end{proof}

\begin{remark}
    Observe that for $V\geq 0$ the error $\cE$ is a square; this is relevant for using the same unitary transformation for proving a corresponding lower bound.
\end{remark}

\begin{lemma}\label{lemma:evaluation_energy}
    \begin{equation*}
\begin{split}
	&\langle \cK\rangle_{\Gamma_{\mathrm{Bog}}} +  \frac{1}{2L^3} \sum_{p,q,r\in\Lambda^*} \widehat{Vf}(r) \langle a_{p+r}^* a_{q-r}^* a_q a_p\rangle_{\Gamma_0} - TS(\Gamma_{\mathrm{Bog}})\\
&= T \sum_{p\in P_\mathrm{Bog}} \ln \left(1- \exp(-\beta  \eps_p)\right) +4\pi \aa \left((\rho_0^\mathrm{id})^2  + 2\rho_c^2 + 2 \rho_0^\mathrm{id} \rho_c\right) L^3 +\cE 
	\end{split}
\end{equation*}
where 
$$
\pm \cE \leq CL^3\rho^{7/3-\epsilon}.
$$
\end{lemma}

\begin{proof}
	We first begin by expanding the action of the Weyl transformation in $\Gamma_0=W_{N_0}\Gamma_{\mathrm{Bog}} W_{N_0}^*$ on the potential energy (note that it leaves the kinetic energy invariant).
	We have
	\begin{equation}\label{eq:potential_comp_start}
\begin{split}
   & \frac{1}{2L^3} \sum_{p,q,r\in\Lambda^*} \widehat{Vf}(r) \langle a_{p+r}^* a_{q-r}^* a_q a_p\rangle_{W_{N_0} \Gamma_{\mathrm{Bog}} W_{N_0}^*}\\
  & = \frac{\widehat{Vf}(0) N_0^2}{2L^3}
  +  \frac{\widehat{Vf}(0)N_0}{2L^3} \sum_{r\in\Lambda^*}  2\langle a_{r}^* a_{r}\rangle_{\Gamma_{\mathrm{Bog}}}
   + \frac{N_0}{2L^3} \sum_{r\in\Lambda^*} \widehat{Vf}(r) \langle 2a_{r}^* a_{r} + a_{r}^* a_{-r}^* + a_{r} a_{-r}\rangle_{\Gamma_{\mathrm{Bog}}}\\
   &+   \frac{1}{2L^3} \sum_{p,q,r\in\Lambda^*} \widehat{Vf}(r) \langle a_{p+r}^* a_{q-r}^* a_q a_p\rangle_{\Gamma_{\mathrm{Bog}}} \\
     & = 4\pi\aa \rho N   + 4\pi\aa\rho_0^\mathrm{id} \sum_{r\in\Lambda^*} \langle 2a_{r}^* a_{r} + a_{r}^* a_{-r}^* + a_{r} a_{-r}\rangle_{\Gamma_{\mathrm{Bog}}}\\
     &+  \frac{N_0}{2L^3} \sum_{r\in\Lambda^*} ( \widehat{Vf}(r)-8\pi\aa) \langle 2a_{r}^* a_{r} + a_{r}^* a_{-r}^* + a_{r} a_{-r}\rangle_{\Gamma_{\mathrm{Bog}}}\\
     &+ 4\pi\aa \left(\frac{N_0}{L^3}-\rho_0^\mathrm{id} \right)\sum_{r\in\Lambda^*} \langle 2a_{r}^* a_{r} + a_{r}^* a_{-r}^* + a_{r} a_{-r}\rangle_{\Gamma_{\mathrm{Bog}}}\\
   &+  \frac{1}{2L^3} \sum_{p,q,r\in\Lambda^*} \widehat{Vf}(r) \langle a_{p+r}^* a_{q-r}^* a_q a_p\rangle_{\Gamma_{\mathrm{Bog}}}
    - \frac{4\pi\aa}{L^3}\langle \cN\rangle_{\Gamma_{\mathrm{Bog}}}^2
 \\
\end{split}
\end{equation}
where we used $\widehat{Vf}(0)=8 \pi\aa$ and $N= N_0 +\langle \cN\rangle_{\Gamma_{\mathrm{Bog}}}$ from \cref{eq:def_N0}.
From the definition \eqref{eq:defHbog}, the second term after the equal sign in \cref{eq:potential_comp_start} combined with $\langle \cK \rangle_{\Gamma_{\mathrm{Bog}}}$ is exactly $
\mathbb H(\rho_0^{\mathrm{id}})$ evaluated in this state. Combined with the entropy $TS(\Gamma_{\mathrm{Bog}})$, this leads to 
\begin{equation*}
\begin{split}
  &\langle \mathbb H(\rho_0^{\mathrm{id}}) \rangle_{\Gamma_{\mathrm{Bog}}} - T S\left(\Gamma_{\mathrm{Bog}}\right)
 = T \sum_{p\in P_\mathrm{Bog}} \ln \left(1- \exp(-\beta  \eps_p)\right)
 + \frac{1}{2} \sum_{p\in P_\mathrm{Bog}} \eps_p - p^2- 8 \pi\aa \rho_0^\mathrm{id}.
 \end{split}
\end{equation*}
Note that for the Bogoliubov term we have
$$
\abs{\sum_{p\in P_\mathrm{Bog}} \eps_p - p^2- 8 \pi\aa \rho_0^\mathrm{id}}
=  \sum_{p\in P_\mathrm{Bog}} \frac{[8 \pi\aa \rho_0^\mathrm{id}]^2}{\eps_p + p^2 + 8 \pi\aa \rho_0^\mathrm{id}}
\leq C [\rho_0^\mathrm{id}]^2 \rho^{1/3-\epsilon} L^3
\leq C \rho^{7/3-\epsilon} L^3.
$$
Using \cref{lemma_alpha_one}, we see that the term containing the difference $\widehat{Vf}(r)-8\pi\aa$ is of order $\rho^{8/3-2\epsilon} L^3$.
As $\rho = \rho_0^\mathrm{id} + \rho_c$, it remains to show that the terms in the last two lines of \cref{eq:potential_comp_start} combine to $4\pi \aa \rho_c^2 L^3$ up to errors. We first consider the last line. Since $\Gamma_{\mathrm{Bog}}$ is quasifree, we get via Wick's rule
	\begin{equation}
    \label{eq:lastline}
\begin{split}
   &  \frac{1}{2L^3} \sum_{p,q,r\in\Lambda^*} \widehat{Vf}(r) \langle a_{p+r}^* a_{q-r}^* a_q a_p\rangle_{\Gamma_{\mathrm{Bog}}} 
    - \frac{4\pi\aa}{L^3} \langle \cN\rangle_{\Gamma_{\mathrm{Bog}}}^2
 \\
    &=   \frac{\widehat{Vf}(0)}{2L^3} \sum_{p,q\in\Lambda^*}  \gamma_q \gamma_p 
    + \frac{1}{2L^3} \sum_{p,q\in\Lambda^*} \widehat{Vf}(p-q) \gamma_q \gamma_p 
    - \frac{4\pi\aa}{L^3} \langle \cN\rangle_{\Gamma_{\mathrm{Bog}}}^2\\
    & 
    + \frac{1}{2L^3} \sum_{p,q\in\Lambda^*} \widehat{Vf}(p-q) \alpha_q \alpha_p\\
    &=   \frac{1}{2L^3} \sum_{p,q\in\Lambda^*} \widehat{Vf}(p-q) (\gamma_q \gamma_p+ \alpha_q \alpha_p )= \frac{1}{2L^3} \sum_{p,q\in\Lambda^*} \widehat{Vf}(p-q) \gamma_q \gamma_p+L^3O(\rho^{7/3}) \\&= \frac{4\pi \aa}{L^3} \sum_{p,q\in\Lambda^*} \gamma_q \gamma_p+L^3O(\rho^{7/3})
\end{split}
\end{equation}
having used $\sum\gamma_p=\langle \cN\rangle_{\Gamma_{\mathrm{Bog}}}$ in the second equality, \cref{eq:bound_alpha} in the third one and \cref{eq:bound_gamma} as well as \cref{eq:Vf} to replace $\widehat{Vf}(p-q)$ by $8\pi \aa$ in the last one.
Next, for the term in the second to last line of \cref{eq:potential_comp_start}, we obtain
\begin{equation}
\label{eq:beforelastline}
\begin{split}
    	  	& 4\pi\aa \left(\frac{N_0}{L^3}-\rho_0^\mathrm{id} \right)\sum_{r\in\Lambda^*} \langle 2a_{r}^* a_{r} + a_{r}^* a_{-r}^* + a_{r} a_{-r}\rangle_{\Gamma_{\mathrm{Bog}}} \\
            &=8\pi\aa\left(\frac{N_0}{L^3}- \rho_0^\mathrm{id} \right)\sum_{r\in\Lambda^*} 
            \gamma_r+\alpha_r
            = 8\pi\aa\left(\frac{N_0}{L^3}- \rho_0^\mathrm{id} \right)\sum_{r\in\Lambda^*} \gamma_r+O(\rho^{7/3} L^3).
\end{split}
\end{equation} 
having used Lemma \ref{lemma_alpha_one} and Lemma \ref{lemma:shift_rho_0}.
Combining the two non-negligible terms coming from \cref{eq:lastline} and \cref{eq:beforelastline}
leads to
\begin{equation*}
\begin{split}
& \frac{4\pi\aa}{L^3} \sum_{p,q\in\Lambda^*}  \gamma_q \gamma_p 
+8 \pi\aa  \left(\frac{N_0}{L^3}- \rho_0^\mathrm{id} \right)\sum_{r\in\Lambda^*}  \gamma_r\\
&=\frac{4\pi\aa}{L^3} (N-N_0)^2 
+8 \pi\aa  \left(\frac{N_0}{L^3}- \rho_0^\mathrm{id} \right)(N-N_0)\\
&=4\pi\aa L^3 \left( 
\rho-\frac{N_0}{L^3} +2 \left(\frac{N_0}{L^3}- \rho_0^\mathrm{id} \right)
\right)
\left(\rho-\frac{N_0}{L^3}\right)\\
&=4\pi\aa  L^3 \left( 
\rho+\frac{N_0}{L^3} -2 \rho_0^\mathrm{id}
\right)
\left(\rho-\frac{N_0}{L^3}\right)\\
&=4\pi\aa  L^3 \left( 
\rho_c+\frac{N_0}{L^3} -\rho_0^\mathrm{id}
\right)
\left(\rho_c+ \rho_0^\mathrm{id}-\frac{N_0}{L^3}\right)\\
&=4\pi\aa  L^3 \left( 
\rho_c^2
-\left(\rho_0^\mathrm{id}-\frac{N_0}{L^3}\right)^2
\right)\\&=4\pi\aa  L^3 
\rho_c^2+L^3O(\rho^{7/3}).\\
\end{split}
\end{equation*}
where in the last equality we used Lemma \ref{lemma:shift_rho_0}. This concludes the proof.
\end{proof}

Now we can prove the main theorem.

\begin{proof}[Proof of \cref{theorem:main}]
Combining Lemmas \ref{Lem:potential_expansion}, \ref{Lem:kinetic_expansion},
\ref{lemma:unexpected_small-ness},
\ref{lemma:expectation_K,V} and
\ref{lemma:evaluation_energy} leads to 
\begin{equation}\label{eq:finalproof_start}
\langle \cK\rangle_{\Gamma}+\langle \cV\rangle_{\Gamma}- TS(\Gamma_{\mathrm{Bog}})
= T \sum_{p\in P_\mathrm{Bog}} \ln \left(1- \exp(-\beta  \eps_p)\right) +4\pi \aa \left((\rho_0^\mathrm{id})^2  + 2\rho_c^2 + 2 \rho_0^\mathrm{id} \rho_c\right) L^3 +\cE 
\end{equation}
with $\cE\leq CL^3 \rho^{7/3-5\epsilon}$, by our choice of $m$ sufficiently large.
We now write the sum in $p$ as
\begin{equation*}
 \frac{T}{L^3} \sum_{p\in P_\mathrm{Bog}} \ln \left(1- \exp(-\beta  \eps_p)\right)=A+B
\end{equation*}
where 
$$
A= \frac{T}{L^3} \sum_{p\in P_\mathrm{Bog}} \ln \left(1- \exp(-\beta  p^2)\right)
$$
and 
$$
B=\frac{T}{L^3} \int_0^1 ds \sum_{p\in P_\mathrm{Bog}} \partial_s \ln \left(1- \exp(-\beta  \eps_p(s))\right)
$$
for $\eps_p(s)$ introduced in \cref{eq:interpolation_coefficients}.
First, for the term $A$, we write, proceeding similarly as in the proof of \cref{lemma:shift_rho_0},
\begin{equation*}
\begin{split}
  A&=\frac{T}{8 \pi^3} \int_{p\in \mathbb{R}^3} dp
  \ln (1- e^{-\beta  p^2})
  - \frac{T}{L^3} \sum_{\substack{p\in \Lambda^*\\|p|>\rho^{1/3-\epsilon}}} \ln (1- e^{-\beta  p^2})
  \\&-\frac{T}{(2\pi)^3}\int_{[-\frac{\pi}{L},\frac{\pi}{L}]^3} \ln (1- e^{-\beta  p^2}) dp\\&+\frac{T}{(2\pi)^3}\sum_{p\in\Lambda^*_+}\int_{[p-\frac{\pi}{L},p+\frac{\pi}{L}]^3}\Big[\ln (1- e^{-\beta  p^2})-\ln (1- e^{-\beta  k^2})\Big]dk.  \
\end{split}
\end{equation*}
The last term can be bounded as 
\begin{equation*}
\begin{split}
&\frac{T}{(2\pi)^3}\sum_{p\in\Lambda^*_+}\int_{[p-\frac{\pi}{L},p+\frac{\pi}{L}]^3}\Big[\ln (1- e^{-\beta  p^2})-\ln (1- e^{-\beta  k^2})\Big]dk\\& \leq \frac{CT}{L^5}\sum_{p\in\Lambda^*_+} \sup_{k \in [p-\frac{\pi}{L},p+\frac{\pi}{L}]^3}{\text{D}^2\big(\ln (1- e^{-\beta  k^2})\big)}
\leq \frac{CT}{L^5}\sum_{p\in\Lambda^*_+} \frac{1}{\beta p^4}\leq \frac{C}{\beta^2 L}.
\end{split}
\end{equation*}
For the term in the second line, we get
$$
\pm\frac{T}{(2\pi)^3}\int_{[-\frac{\pi}{L},\frac{\pi}{L}]^3} dp \ln (1- e^{-\beta  p^2})
\leq  CT\int_{[-\frac{\pi}{L},\frac{\pi}{L}]^3} dp (1+ \abs{\ln(\beta p^2)})
\leq \frac{CT}{L^3}(1+|\ln(\beta L^{-2})|).
$$
Concerning the high-momentum part, for $\rho$ small enough, we have that $\beta  p^2 \geq \rho^{-2\epsilon}\geq 1$ and thus
\begin{equation*}
- \frac{T}{L^3} \sum_{\substack{p\in \Lambda^*\\|p|>\rho^{1/3-\epsilon}}} \ln (1- e^{-\beta  p^2})\leq \frac{CT}{L^3} \sum_{\substack{p\in \Lambda^*\\|p|>\rho^{1/3-\epsilon}}} e^{-\beta p^2}\leq C\rho^{5/3}e^{-c\rho^{-2\epsilon}},
\end{equation*}
where the last bound has been shown in the proof of \cref{lemma:shift_rho_0}.

Next, for term $B$ we compute with \cref{lemma:interpolating_coefficients}
\begin{equation*}
\begin{split}
  \frac{T}{L^3} \int_0^1 ds &\sum_{p\in P_\mathrm{Bog}} \partial_s \ln \left(1- \exp(-\beta  \eps_p(s))\right)
  =
   \frac{1}{L^3} \int_0^1 ds \sum_{p\in P_\mathrm{Bog}}  \frac{\exp(-\beta  \eps_p(s)) \partial_s  \eps_p(s)}{ 1- \exp(-\beta  \eps_p(s)) }\\
   &=\frac{1}{L^3} \int_0^1 ds \sum_{p\in P_\mathrm{Bog}}  \frac{1}{\exp(\beta  \eps_p(s)) -1} \frac{8\pi\aa \rho_0^\mathrm{id} p^2}{\eps_p(s)}\\
   &=\frac{1}{L^3}  \sum_{p\in P_\mathrm{Bog}}  \frac{8\pi\aa \rho_0^\mathrm{id}}{\exp(\beta  p^2) -1}   \\
   &+\frac{1}{L^3} \int_0^1 ds \int_0^s dt \sum_{p\in P_\mathrm{Bog}} \partial_t\left( \frac{1}{\exp(\beta  \eps_p(t)) -1} \frac{8\pi\aa \rho_0^\mathrm{id} p^2}{\eps_p(t)} \right)
\end{split}
\end{equation*}

By the same Riemann approximation as for the analogous term in \cref{lemma:shift_rho_0}
we get
\begin{equation*}
\lim_{L\to \infty}\frac{1}{L^3}  \sum_{p\in P_\mathrm{Bog}}  \frac{8 \pi \aa \rho_0^\mathrm{id}}{\exp(\beta  p^2) -1}  
\leq 8 \pi \aa \rho_0^\mathrm{id} \rho_c.
\end{equation*}
For the other term we compute further
\begin{equation*}
\begin{split}
 & \frac{1}{L^3} \int_0^1 ds \int_0^s dt \sum_{p\in P_\mathrm{Bog}} \partial_t\left( \frac{1}{\exp(\beta  \eps_p(t)) -1} \frac{8\pi\aa \rho_0^\mathrm{id} p^2}{\eps_p(t)} \right)\\
  & =-\frac{1}{L^3} \int_0^1 ds \int_0^s dt \sum_{p\in P_\mathrm{Bog}} \frac{\beta \exp (\beta \eps_p(t)) }{[\exp (\beta \eps_p(t))-1]^2} \left( \frac{8\pi\aa \rho_0^\mathrm{id} p^2}{\eps_p(t)} \right)^2 \\
   & -\frac{1}{L^3} \int_0^1 ds \int_0^s dt \sum_{p\in P_\mathrm{Bog}} \frac{1}{\exp(\beta  \eps_p(t)) -1} \frac{\left(8\pi\aa \rho_0^\mathrm{id} p^2 \right)^2}{\eps_p(t)^3}\\
     & =-\frac{2T}{L^3} \int_0^1 ds \int_0^s dt \sum_{p\in P_\mathrm{Bog}} \frac{\left(8\pi\aa \rho_0^\mathrm{id} p^2 \right)^2}{\eps_p(t)^4}\\
     &-\frac{1}{L^3} \int_0^1 ds \int_0^s dt \sum_{p\in P_\mathrm{Bog}} \left(  \frac{\beta \eps_p(t)\exp (\beta \eps_p(t)) }{[\exp (\beta \eps_p(t))-1]^2} - \frac{1}{\beta  \eps_p(t)} \right)\frac{\left(8\pi\aa \rho_0^\mathrm{id} p^2 \right)^2}{\eps_p(t)^3} \\
   & -\frac{1}{L^3} \int_0^1 ds \int_0^s dt \sum_{p\in P_\mathrm{Bog}} \left( \frac{1}{\exp(\beta  \eps_p(t)) -1} - \frac{1}{\beta  \eps_p(t)} \right) \frac{\left(8\pi\aa \rho_0^\mathrm{id} p^2 \right)^2}{\eps_p(t)^3}\\
\end{split}
\end{equation*}
The last two lines are bounded by
$$
\frac{C \left(\rho_0^\mathrm{id}\right)^2}{L^3}\sum_{p\in P_\mathrm{Bog}} \frac{1}{p^2} \leq C \rho^{7/3-\epsilon}
$$
as the differences in brackets in both lines are bounded by constants.
For the first we note that we can perform the $t$ integral explicitly resulting in
\begin{equation*}
\begin{split}
  &-\frac{2T}{L^3} \int_0^1 ds \int_0^s dt \sum_{p\in P_\mathrm{Bog}} \frac{\left(8\pi\aa \rho_0^\mathrm{id} p^2 \right)^2}{\eps_p(t)^4}\\
  &=\frac{T}{L^3} \int_0^1 dt (1-t) \sum_{p\in P_\mathrm{Bog}} \partial_t \frac{ 8\pi\aa \rho_0^\mathrm{id} p^2}{\abs{p}^4 + t16\pi\aa \rho_0^\mathrm{id}p^2}\\
    &=-\frac{T}{L^3}  \sum_{p\in P_\mathrm{Bog}} \frac{8\pi\aa \rho_0^\mathrm{id}}{\abs{p}^2}
      +\frac{T}{L^3} \int_0^1 dt \sum_{p\in P_\mathrm{Bog}}\frac{ 8\pi\aa \rho_0^\mathrm{id} p^2}{\abs{p}^4 + t16\pi\aa \rho_0^\mathrm{id}p^2}\\
    &=-\frac{T}{L^3}  \sum_{p\in P_\mathrm{Bog}} \frac{ 8\pi\aa \rho_0^\mathrm{id}}{\abs{p}^2}
      +\frac{T}{2L^3}  \sum_{p\in P_\mathrm{Bog}}\ln\left(\abs{p}^4 + 16\pi\aa \rho_0^\mathrm{id}p^2\right) - \ln\left(\abs{p}^4 \right)\\
      &=\frac{T}{2L^3}  \sum_{p\in P_\mathrm{Bog}}\ln\left(1+ \frac{16\pi\aa \rho_0^\mathrm{id}}{p^2}\right) - \frac{16\pi\aa \rho_0^\mathrm{id}}{\abs{p}^2}\\
\end{split}
\end{equation*}
Replacing the Riemann sum by the corresponding integral, we get similarly to before
\begin{equation*}
\begin{split}
  \frac{T}{16 \pi^3}  \int_{\abs{p}\leq \rho^{1/3-\epsilon}} dp
  \left[
  \ln\left(1+ \frac{16\pi\aa \rho_0^\mathrm{id}}{p^2}\right) - \frac{16\pi\aa\rho_0^\mathrm{id}}{\abs{p}^2}
  \right]
  + \mathcal{O} (T/L).
\end{split}
\end{equation*}
Note that 
\begin{equation*}
\begin{split}
  \frac{T}{16 \pi^3}  \int_{\abs{p} > \rho^{1/3-\epsilon}} dp
  \abs{\ln\left(1+ \frac{16\pi\aa \rho_0^\mathrm{id}}{p^2}\right) - \frac{16\pi\aa\rho_0^\mathrm{id}}{\abs{p}^2}}
  \leq CT  \int_{\abs{p} > \rho^{1/3-\epsilon}} dp
  \frac{(\rho_0^\mathrm{id})^2}{\abs{p}^4}
  \leq C \rho^{7/3+\epsilon}.
\end{split}
\end{equation*}
Thus, we obtain the full integral
\begin{equation*}
\begin{split}
  \frac{T}{16 \pi^3}  \int dp
  \ln\left(1+ \frac{16\pi\aa \rho_0^\mathrm{id}}{p^2}\right) - \frac{16\pi\aa\rho_0^\mathrm{id}}{\abs{p}^2}
 & =
  \frac{T(16\pi\aa\rho_0^\mathrm{id})^{3/2}}{4 \pi^2}  \int_0^\infty dr
  \left(
  r^2\ln\left(1+ \frac{1}{r^2}\right) - 1
  \right)\\
  & =
  -\frac{16\sqrt{\pi} T(\aa\rho_0^\mathrm{id})^{3/2}}{3}  
  \end{split}
\end{equation*}
where we used the explicit value of the integral which is $-\pi/3$

Inserting this term and the contribution $8 \pi \aa \rho_0^\mathrm{id} \rho_c$ from before into \eqref{eq:finalproof_start}, we obtain
\begin{equation*}
    \lim_{L\to\infty}\frac{1}{L^3}( \langle \cK+\cV\rangle_{\Gamma} -TS(\Gamma))
    \leq
    f_0(\rho,\beta)
    +4\pi \aa \left(2\rho^2-(\rho_0^\mathrm{id})^2\right)
    -\frac{16\sqrt{\pi} T(\aa\rho_0^\mathrm{id})^{3/2}}{3}
    +C \rho^{7/3-5\epsilon}.
\end{equation*}
Defining $h=5 \epsilon$, the theorem then follows immediately by equivalence of ensembles, see \cite{Rue} for details.
\end{proof}

\printbibliography

\appendix
\section*{Appendix}
\addcontentsline{toc}{section}{Appendix}
\label{appendix}
It is the content of the Appendix, to provide a construction of a suitable function $\tau_0$, that satisfies all the required properties listed above \eqref{eq:deftau}. Let $f$ be a smooth and radial function with support in $B_1(0)$ and $f(0)\neq 0$. Then, the functions $x_1^{\alpha_1}x_2^{\alpha_2} x_3^{\alpha_3} f(x)$ are linearly independent and in particular we have for the real finite-dimensional vector spaces
\begin{align*}
    V: & =\mathrm{span}\{x_1^{\alpha_1}x_2^{\alpha_2} x_3^{\alpha_3} f(x):0\leq \alpha_1+\alpha_2+\alpha_3\leq 2m,\alpha_i\in 2\mathbb N\},\\
    V_*: & =\mathrm{span}\{x_1^{\alpha_1}x_2^{\alpha_2} x_3^{\alpha_3} f(x):1\leq \alpha_1+\alpha_2+\alpha_3\leq 2m,\alpha_i\in 2\mathbb N\}
\end{align*}
that $V_*\subseteq V$ and $\mathrm{dim}(V)=\mathrm{dim}(V_*)+1$, i.e. we find a non-zero element $g\in V\cap V_*^\perp$, where the orthogonal complement is taken with respect to the $L^2(\mathbb R^3)$ inner-product. Clearly, $\int x_1^{\alpha_1}x_2^{\alpha_2} x_3^{\alpha_3} f(x)g(x)\mathrm{d}x=0$ for $1\leq \alpha_1+\alpha_2+\alpha_3\leq 2m$ and $\alpha_i\in 2\mathbb N$, and $\int  f(x)g(x)\mathrm{d}x\neq 0$ as otherwise $g\in V$ would be orthogonal to $V$, which is only possible for the zero element. Since $fg$ is even (in every coordinate), we furthermore have $\int x_1^{\alpha_1}x_2^{\alpha_2} x_3^{\alpha_3} f(x)g(x)\mathrm{d}x=0$ in case one of the $\alpha_i$ is an odd number. Hence the following function, which is smooth and supported in $B_1(0)$,
\begin{align*}
    \tau_0(x):=\frac{f(x)g(x)}{\int  f(y)g(y)\mathrm{d}y}
\end{align*}
satisfies $\widehat{\tau}_0(0)=1$ as well as $\nabla^{k}\widehat{\tau}_0(0)=0$ for $1\leq k\leq 2m$.

\end{document}